\PassOptionsToPackage{unicode}{hyperref}
\PassOptionsToPackage{hyphens}{url}
\PassOptionsToPackage{dvipsnames,svgnames,x11names}{xcolor}
\documentclass[
  12pt]{article}
\usepackage{xcolor}
\usepackage{amsmath,amssymb}
\usepackage{iftex}
\ifPDFTeX
  \usepackage[T1]{fontenc}
  \usepackage[utf8]{inputenc}
  \usepackage{textcomp} %
  \DeclareUnicodeCharacter{2212}{\textminus}
\else %
  \usepackage{unicode-math} %
  \defaultfontfeatures{Scale=MatchLowercase}
  \defaultfontfeatures[\rmfamily]{Ligatures=TeX,Scale=1}
\fi
\usepackage{lmodern}
\ifPDFTeX\else
\fi
\IfFileExists{upquote.sty}{\usepackage{upquote}}{}
\IfFileExists{microtype.sty}{%
  \usepackage[]{microtype}
  \UseMicrotypeSet[protrusion]{basicmath} %
}{}
\makeatletter
\ifx\paragraph\undefined\else
  \let\oldparagraph\paragraph
  \renewcommand{\paragraph}{
    \@ifstar
      \xxxParagraphStar
      \xxxParagraphNoStar
  }
  \newcommand{\xxxParagraphStar}[1]{\oldparagraph*{#1}\mbox{}}
  \newcommand{\xxxParagraphNoStar}[1]{\oldparagraph{#1}\mbox{}}
\fi
\ifx\subparagraph\undefined\else
  \let\oldsubparagraph\subparagraph
  \renewcommand{\subparagraph}{
    \@ifstar
      \xxxSubParagraphStar
      \xxxSubParagraphNoStar
  }
  \newcommand{\xxxSubParagraphStar}[1]{\oldsubparagraph*{#1}\mbox{}}
  \newcommand{\xxxSubParagraphNoStar}[1]{\oldsubparagraph{#1}\mbox{}}
\fi
\makeatother

\usepackage{longtable,booktabs,array}
\usepackage{calc} %
\usepackage{etoolbox}
\makeatletter
\patchcmd\longtable{\par}{\if@noskipsec\mbox{}\fi\par}{}{}
\makeatother
\IfFileExists{footnotehyper.sty}{\usepackage{footnotehyper}}{\usepackage{footnote}}
\makesavenoteenv{longtable}
\usepackage{graphicx}
\makeatletter
\newsavebox\pandoc@box
\newcommand*\pandocbounded[1]{%
  \sbox\pandoc@box{#1}%
  \Gscale@div\@tempa{\textheight}{\dimexpr\ht\pandoc@box+\dp\pandoc@box\relax}%
  \Gscale@div\@tempb{\linewidth}{\wd\pandoc@box}%
  \ifdim\@tempb\p@<\@tempa\p@\let\@tempa\@tempb\fi%
  \ifdim\@tempa\p@<\p@\scalebox{\@tempa}{\usebox\pandoc@box}%
  \else\usebox{\pandoc@box}%
  \fi%
}
\def\fps@figure{htbp}
\makeatother

\usepackage[]{natbib}
\usepackage{etoolbox}
\AtBeginEnvironment{tabular}{\spacingset{1}\small}
\AtBeginEnvironment{longtable}{\spacingset{1}\small}
\AtBeginEnvironment{table}{\spacingset{1}\small}

\usepackage{caption}
\AtBeginEnvironment{figure}{\spacingset{1}}
\AtBeginEnvironment{figure*}{\spacingset{1}}

\usepackage{algorithm}
\usepackage{algpseudocode}
\usepackage{enumitem}
\AtBeginEnvironment{algorithm}{\spacingset{1}\small}

\usepackage{booktabs}
\usepackage{longtable}
\usepackage{array}
\usepackage{multirow}
\usepackage{wrapfig}
\usepackage{float}
\usepackage{colortbl}
\usepackage{pdflscape}
\usepackage{tabu}
\usepackage{threeparttable}
\usepackage{threeparttablex}
\usepackage[normalem]{ulem}
\usepackage{makecell}
\usepackage{xcolor}
\usepackage{titlesec}
\titlespacing*{\section}{0pt}{8pt plus 2pt minus 2pt}{4pt plus 1pt}
\titlespacing*{\subsection}{0pt}{6pt plus 2pt minus 2pt}{3pt plus 1pt}
\titlespacing*{\subsubsection}{0pt}{4pt plus 1pt minus 1pt}{2pt plus 1pt}

\AtBeginDocument{\setlength{\bibsep}{3pt plus 1pt minus 1pt}}
\makeatletter
\@ifpackageloaded{caption}{}{\usepackage{caption}}
\AtBeginDocument{%
\ifdefined\contentsname
  \renewcommand*\contentsname{Table of contents}
\else
  \newcommand\contentsname{Table of contents}
\fi
\ifdefined\listfigurename
  \renewcommand*\listfigurename{List of Figures}
\else
  \newcommand\listfigurename{List of Figures}
\fi
\ifdefined\listtablename
  \renewcommand*\listtablename{List of Tables}
\else
  \newcommand\listtablename{List of Tables}
\fi
\ifdefined\figurename
  \renewcommand*\figurename{Figure}
\else
  \newcommand\figurename{Figure}
\fi
\ifdefined\tablename
  \renewcommand*\tablename{Table}
\else
  \newcommand\tablename{Table}
\fi
}
\@ifpackageloaded{float}{}{\usepackage{float}}
\floatstyle{ruled}
\@ifundefined{c@chapter}{\newfloat{codelisting}{h}{lop}}{\newfloat{codelisting}{h}{lop}[chapter]}
\floatname{codelisting}{Listing}

\makeatother
\makeatletter
\@ifpackageloaded{caption}{}{\usepackage{caption}}
\@ifpackageloaded{subcaption}{}{\usepackage{subcaption}}
\makeatother
\usepackage{bookmark}
\IfFileExists{xurl.sty}{\usepackage{xurl}}{} %
\hypersetup{
  pdftitle={BATON: Constrained Bayesian Optimization for Calibrating Adaptive Trials},
  pdfauthor={Amber M. Young; Didong Li; Susan G. Hilsenbeck; Nabihah Tayob; Ruizhe Chen; Ying Yuan; Stephen Bates; Erin Kelly; Robyn Burns; Komal Jhaveri; Sara M. Tolaney; Patricia A. Spears; Matthew P. Goetz; Nancy E. Davidson; Larry Norton; Charles M. Perou; Ian E. Krop; Antonio C. Wolff; Eric P. Winer; Lisa A. Carey; Naim U. Rashid},
  pdfkeywords={Gaussian process, operating characteristics, expected
sample size, Monte Carlo simulation, design trade-offs},
  colorlinks=true,
  linkcolor={blue},
  filecolor={Maroon},
  citecolor={Blue},
  urlcolor={Blue},
  pdfcreator={LaTeX via pandoc}}

\begin{document}

\def\spacingset#1{\renewcommand{\baselinestretch}%
{#1}\small\normalsize} \spacingset{1}

\date{December 16, 2026}
\begin{center}
{\LARGE\bf BATON: Constrained Bayesian Optimization for Calibrating
Adaptive Trials}
\bigskip

Amber M.\ Young$^{1}$,
Didong Li$^{1}$,
Susan G.\ Hilsenbeck$^{2}$,
Nabihah Tayob$^{3}$,
Ruizhe Chen$^{4}$,
Ying Yuan$^{5}$,
Stephen Bates$^{6}$,
Erin Kelly$^{7}$,
Robyn Burns$^{13}$,
Komal Jhaveri$^{10}$,
Sara M.\ Tolaney$^{14}$,
Patricia A. Spears$^{7}$,
Matthew P.\ Goetz$^{8}$,
Nancy E.\ Davidson$^{9}$,
Larry Norton$^{10}$,
Charles M.\ Perou$^{11}$,
Ian E.\ Krop$^{12}$,
Antonio C.\ Wolff$^{4}$,
Eric P.\ Winer$^{12}$,
Lisa A.\ Carey$^{7}$, and
Naim U.\ Rashid$^{1,7,\ast}$

\medskip
{\footnotesize
$^{1}$Department of Biostatistics, Gillings School of Global Public Health, University of North Carolina at Chapel Hill\quad
$^{2}$Dan L.\ Duncan Comprehensive Cancer Center, Baylor College of Medicine\quad
$^{3}$Department of Data Science, Dana-Farber Cancer Institute\quad
$^{4}$Sidney Kimmel Comprehensive Cancer Center, Johns Hopkins University\quad
$^{5}$Department of Biostatistics, University of Texas MD Anderson Cancer Center\quad
$^{6}$Department of Electrical Engineering and Computer Science, Massachusetts Institute of Technology\quad
$^{7}$Lineberger Comprehensive Cancer Center, University of North Carolina at Chapel Hill\quad
$^{8}$Department of Oncology, Mayo Clinic\quad
$^{9}$Fred Hutchinson Cancer Center\quad
$^{10}$Breast Medicine Service, Department of Medicine, Memorial Sloan Kettering Cancer Center\quad
$^{11}$Department of Genetics and Lineberger Comprehensive Cancer Center, University of North Carolina at Chapel Hill\quad
$^{12}$Yale Cancer Center, Yale School of Medicine\quad
$^{13}$The EMMES Company\quad
$^{14}$Department of Medical Oncology, Dana-Farber Cancer Institute\\[0.3em]
$^{\ast}$Corresponding author: naim@unc.edu
}
\end{center}

\bigskip
\bigskip
\begin{abstract}
Calibrating complex Bayesian adaptive trials often requires searching
over design parameters, with each candidate design evaluated through
computationally expensive Monte Carlo simulations that yield noisy
estimates of its operating characteristics. This challenge arose in
EVOLVE, a large metastatic breast cancer platform trial requiring
prelaunch calibration of multiple subtrials. Each subtrial required
calibrating 8--13 interacting design parameters to control type I error,
maintain power, and manage sample size, making manual tuning and grid
search burdensome. We propose BATON, a framework that formulates
adaptive-trial calibration as constrained Bayesian optimization using
simulation-estimated objective and constraint values. Prespecified
objective weights reflect classical Optimal, Minimax, and Admissible
criteria, enabling comparisons of sample-size trade-offs. Gaussian
process surrogates model the objective and constraints, accounting for
Monte Carlo variance in constraint estimates. A constraint-aware
acquisition function uses these surrogates to direct costly simulations
toward promising designs. Independent statistical verification certifies
designs only when simultaneous confidence limits satisfy the
constraints. In comparisons with alternative optimizers for single-arm
and randomized survival designs, BATON achieved the lowest observed mean
objective among certified designs at comparable simulation budgets. By
quantifying sample-size trade-offs, BATON supported timely steering
committee selection of the first EVOLVE subtrial design. BATON is
available as an R package.
\end{abstract}

\noindent%
\vfill

\newpage
\spacingset{1.8} %

\section{Introduction}\label{introduction}

An estimated 169,000 women in the United States are living with
metastatic breast cancer \citep{gallicchio2022prevalence}, yet treatment
selection beyond first-line therapy remains largely empirical. Standard
practice typically cycles patients through sequential regimens guided by
clinical judgment, while biomarker-driven selection remains concentrated
in a limited set of established alterations \citep{cardoso2020}. The
ARPA-H ADAPT program addresses this gap by integrating multimodal data,
interpretable AI, and an evolutionary clinical trial platform to
discover biomarkers predictive of response to common and experimental
therapies \citep{bild2026adapt}. Its breast cancer component, the EVOLVE
trial (Evolutionary Clinical Trial for Novel Biomarker-Driven Therapies;
NCT07340541), follows a Bayesian adaptive design enrolling approximately
700 patients across molecularly defined cohorts, with progression-free
survival (PFS) as the primary endpoint. Each cohort is evaluated as an
independent subtrial, and longitudinal data are fed back to the
program's biomarker discovery teams, whose findings can prompt the
addition of new cohorts.

This architecture enables continuous learning, but it also created an
immediate trial-activation calibration problem. EVOLVE required many
Bayesian adaptive subtrials to be calibrated on a compressed timeline
before launch, with each subtrial involving 8--13 interacting design
parameters and 10--15 subtrials expected across the platform's lifetime.
Here, calibration refers to selecting design parameter values that
satisfy preselected statistical requirements and optimize sample-size
objectives based on simulated operating characteristics, such as type I
error, power, and expected sample size. Although individual trial
decisions are based on Bayesian posterior probabilities, type I error
and power are evaluated as frequentist operating characteristics by
repeatedly simulating trials under the null and targeted alternative
hypotheses, respectively
\citep{thall1994, berryAdaptive2010, saville2014, ventz2015, FDA2026Bayesian}.
A design is defined as feasible if its operating characteristics satisfy
all preselected statistical requirements under the calibration
scenarios. Complex Bayesian adaptive trials generally lack closed-form
operating characteristics, requiring computationally expensive Monte
Carlo simulation to estimate these quantities for each candidate design,
and the resulting estimates are noisy. Simulation-based evaluation
alone, however, does not provide a search strategy for identifying and
optimizing feasible designs.

This search problem is challenging because the feasible region may be
narrow, irregular, and sensitive to interactions among design
parameters. Posterior-probability thresholds cannot generally be tuned
in isolation, since their effects on type I error, power, and expected
sample size depend on other design features, such as the maximum sample
size and timing of interim analyses \citep{granholm2025}. Consequently,
manual calibration can become trial-and-error, while fine grid searches
over multiple design parameters can become computationally burdensome.
Because trial budgets and accrual capacity are finite, minimizing
expected sample size and minimizing maximum sample size are important
but potentially competing objectives. For example, one design may
achieve lower expected sample size under the null by stopping early for
futility, but require a larger maximum sample size to preserve power.
Another may reduce the maximum sample size at the cost of higher
expected sample size under the null.

Weighted sample-size objectives provide a way to make these trade-offs
explicit and interpretable. Established criteria for frequentist
two-stage designs include \(H_0\)-Optimal and Minimax designs
\citep{simon1989}, \(H_1\)-Optimal designs \citep{mander2010}, and
Admissible designs \citep{jung2004}. Weighted combinations of expected
and maximum sample size unify these criteria \citep{mander2012}. In that
setting, the discrete design space and closed-form operating
characteristics make exhaustive enumeration possible, including for
larger stratified problems through parallel computation and pruning
\citep{parashar2016}. In contrast, complex Bayesian adaptive designs
such as those used in EVOLVE rely on simulation-based operating
characteristics, making it difficult to identify feasible designs that
optimize these sample-size criteria.

Existing methods address different parts of the calibration problem.
\citet{wilson2021} consider resource allocation under simulated power
and type I error constraints, noting that extensions to adaptive designs
would require surrogate models for the objective functions as well as
the constraints. For low-dimensional Bayesian optimal phase II (BOP2)
stopping-rule families, grid search
\citep{zhou2017bop2, zhouyuan2020, zhao2023bop2dc} or particle swarm
optimization \citep{gbop2} selects design parameters to control type I
error while maximizing power or minimizing sample size.
\citet{golchi2022} accelerates operating-characteristic estimation
without optimizing design parameters, and \citet{richter2022} apply
Bayesian optimization to maximize power in seamless designs with fixed
total sample size. Joint calibration of interacting design parameters
remains challenging when both the objective and statistical constraints
depend on simulation-estimated operating characteristics.

To address this problem, we propose BATON (Bayesian Adaptive Trial
OptimizatioN), a constrained Bayesian optimization framework for
simulation-based calibration of adaptive trial designs. BATON evaluates
each design using an investigator-supplied trial simulator and an
operating-characteristics evaluator that aggregates simulated outcomes
to estimate the objective and constraints. This modular architecture
accommodates different statistical analysis models and adaptive decision
rules. Gaussian process surrogates fitted to initial evaluations predict
objective and constraint values for unevaluated designs, accounting for
Monte Carlo variance in the constraint estimates \citep{wilson2021}. The
expected constrained-improvement criterion
\citep{gardner2014bayesopt, gelbart2014} guides subsequent evaluations
by scoring each candidate according to its expected improvement in the
weighted objective multiplied by its predicted probability of satisfying
the constraints. BATON updates the surrogates as new designs are
evaluated, focusing costly simulations on promising regions of the
design space. Using different prespecified objective weights across
searches, BATON enables reproducible comparisons of feasible designs
under analogues of classical sample-size optimality criteria, making
statistical and operational trade-offs explicit. Selected designs
undergo independent statistical verification and are certified when
simultaneous one-sided confidence limits accounting for Monte Carlo
uncertainty satisfy the statistical requirements
(Section~\ref{sec-algorithm}).

\looseness=-1We evaluate BATON against exact optima for Simon two-stage
designs and against established optimization methods in two adaptive
survival design applications. In both survival-design comparisons, BATON
achieves the lowest observed mean sample-size objective among certified
designs at comparable simulation budgets. An additional seamless design
application illustrates joint calibration of parameters governing
multiple stages and adaptive decision rules (Supplementary Appendix E).
In EVOLVE, the initial design comparisons informed the steering
committee's selection of the first subtrial design
(Section~\ref{sec-operational}). By separating trial simulation and
operating-characteristic evaluation from optimization, BATON is not
restricted to a prespecified family of adaptive designs.

\section{Motivating Case Study: The EVOLVE Trial}\label{sec-evolve}

\subsection{Trial Designs and Decision Rules}\label{sec-design}

EVOLVE enrolls approximately 700 patients with ER+/HER2− or
triple-negative (TNBC) metastatic breast cancer after progression on
first-line therapy. Over its six-year duration, the master protocol may
evaluate experimental therapies across 10--15 biomarker-defined cohorts.
Subtrials assess treatment efficacy against a historical benchmark, a
randomized reference arm, or both. Single-arm (SA) designs compare each
experimental arm independently with a prespecified historical-control
median PFS, whereas between-arm (BA) designs randomize patients between
experimental and reference arms and base inference on the posterior
distribution of the hazard ratio. Seamless (SA--BA) designs integrate
these approaches by transitioning from historical-control screening to
randomized between-arm evaluation. All three designs use a Bayesian
piecewise exponential survival model \citep{qing2023bayesian}, fitted to
the accumulated data at interim and final analyses. In the SA and BA
designs reported in the main text, posterior probabilities govern trial
decisions, with interim stopping permitted only for futility.

For SA designs, futility is assessed at interim analyses scheduled every
\(\Delta t\) months, provided the minimum event requirement \(e_{\min}\)
is met. An arm is stopped if the posterior probability that its median
PFS is no greater than the historical-control median, plus a futility
margin \(\delta\), is at least the futility threshold \(p_F\). At the
final analysis, efficacy is declared if the posterior probability that
the arm's median PFS is no less than the historical-control median is at
least the efficacy threshold \(p_E\). BA designs apply analogous
decision rules based on the posterior hazard ratio for the experimental
arm relative to the reference arm. The efficacy threshold \(p_E\),
futility threshold \(p_F\), and futility margin (\(\delta\) for SA
designs and \(\delta_{\mathrm{HR}}\) on the hazard-ratio scale for BA
designs) are among the design parameters calibrated by BATON
(Table~\ref{tbl-calibration-inputs} and Supplementary Appendix A). For
both SA and BA designs, the simulated final analysis occurs six months
after the last enrollment or at the 72-month cutoff, whichever comes
first (Supplementary Appendix A.2.4).

For SA designs, each of the \(K\) interval hazards in the piecewise
exponential model has an independent \(\text{Gamma}(\psi, \psi)\) prior,
parameterized by shape and rate, with mean 1 per month and variance
\(1/\psi\). The prior is not centered on the historical-control hazard.
BATON calibrates both the prior concentration \(\psi\) and the number of
intervals \(K\) (Table~\ref{tbl-calibration-inputs}). Interval-specific
event counts and exposure times yield conjugate Gamma posteriors, from
which posterior draws of median PFS are obtained (Supplementary Appendix
A.2). BA designs use the same Gamma priors for the reference-arm hazards
and a \(N(0, 1)\) prior on the log hazard ratio. After integrating out
the reference-arm hazards, we obtain the marginal posterior of the log
hazard ratio by a Laplace (normal) approximation at its mode
(Supplementary Appendix A.3.3).

The seamless design is inspired by the seamless single-arm-to-double-arm
transition approach of \citet{shiyin2018} and \citet{shiyin2020}.
Patients are randomized 1:1 at enrollment. The experimental arm is
initially screened against a historical benchmark, and a predictive
probability of success in the subsequent randomized comparison governs
the transition to between-arm evaluation. The calibration involves 13
design parameters governing decision thresholds, stage-specific
enrollment caps, the conversion rule, and the analysis model.
Supplementary Appendix A.4 provides the complete SA--BA design
specification, and Supplementary Appendix E presents its calibration.

\subsection{Calibration Problem}\label{sec-calibration}

Table~\ref{tbl-calibration-inputs} summarizes the eight SA design
parameters governing decision rules \((p_E, p_F, \delta)\), interim
analyses and enrollment \((e_{\min}, \Delta t, N_{\max})\), and the
statistical analysis model \((\psi, K)\). BA designs replace the
median-scale futility margin \(\delta\) with a hazard-ratio futility
margin \(\delta_{\mathrm{HR}}\), retaining eight calibrated parameters
(Supplementary Appendix A.3). For SA designs, \(N_{\max}\) denotes the
per-arm maximum sample size. For BA and SA--BA designs, sample-size
objectives are expressed in total enrollment under 1:1 randomization.
Any parameter may be fixed at a clinically specified value, reducing the
search dimension.

\begin{table}

\caption{\label{tbl-calibration-inputs}Design parameters and search
bounds for EVOLVE SA subtrials. Minimax calibrations used a lower search
bound of 8 for \(e_{\min}\). BA and SA--BA parameters and bounds are
provided in Supplementary Appendices A.3.5 and E.1, with fixed
simulation parameters in Supplementary Appendices B and E.1.}

\centering{

\centering
\begin{tabular}{l>{\raggedright\arraybackslash}p{9cm}c}
\toprule
Symbol & Description & Bounds\\
\midrule
$p_E$ & Posterior probability threshold for declaring efficacy at the final analysis & $[0.85, 0.99]$\\
$p_F$ & Posterior probability threshold for futility stopping & $[0.03, 0.65]$\\
$\delta$ & Futility margin above the historical-control median (months) & $[0.0, 1.0]$\\
$e_{\min}$ & Minimum events required for an interim decision & $[3, 50]$\\
$\Delta t$ & Time between scheduled interim analyses (months) & $[1.0, 16.0]$\\
$N_{\max}$ & Maximum sample size per arm & $[30, 120]$\\
$\psi$ & Gamma prior concentration for interval-specific hazards & $[0.15, 0.60]$\\
$K$ & Number of piecewise exponential intervals & $[3, 10]$\\
\bottomrule
\end{tabular}

}

\end{table}%

Given the Phase II screening context, the EVOLVE protocol specifies a
one-sided type I error rate of at most 0.10 and power of at least 0.80.
The calibration objective is to identify designs satisfying these
statistical constraints while minimizing a weighted combination of
expected and maximum sample size (Section~\ref{sec-optimality}). SA--BA
designs additionally impose constraints on between-arm type I error and
the probability of conversion to the randomized comparison. The
corresponding statistical requirements and decision rules are specified
in Supplementary Appendices A and B.

\subsection{Simulation Design and Calibration
Challenge}\label{sec-simulation}

Survival times are generated from a Weibull distribution with shape
\(\kappa = 1.3\) and scale \(m/(\log 2)^{1/\kappa}\), where \(m\) is the
assumed median PFS. The simulated data are analyzed using the Bayesian
piecewise exponential model described in Section~\ref{sec-design}, which
intentionally differs from the generating model. We consider two
calibration problems, denoted Scenarios A and B. Scenario A represents
TNBC, with null and alternative median PFS values of \(m_0 = 3.8\) and
\(m_1 = 9\) months, respectively. Scenario B represents ER+/HER2−
disease, with \(m_0 = 6\) and \(m_1 = 9\) months. Both scenarios assume
an overall accrual rate of two patients per month, a 72-month
administrative calendar cutoff, and a maximum per-patient follow-up of
120 months. Supplementary Appendix A describes design-specific
enrollment and allocation procedures. Complete simulation specifications
and their sources are provided in Supplementary Appendix B.

Type I error and power are estimated as the proportions of simulated
trials declaring efficacy under the null and targeted alternative
scenarios, respectively, with all interim and final decision rules
applied. Under the null, all arms have the null median PFS. Under the
targeted alternative, the experimental arm has the alternative median
PFS, while any reference arm keeps the null median. For SA--BA designs,
efficacy declarations from either stage contribute to these operating
characteristics (Supplementary Appendix A.4.5). The hazard prior
(Section~\ref{sec-design}) affects these operating characteristics only
through the posterior probabilities governing trial decisions.

Manual calibration of these designs is challenging because the design
parameters interact. For example, reducing the minimum event requirement
or shortening the time between interim analyses can increase
opportunities for early futility stopping, potentially reducing both
power and type I error. A futility threshold that preserves power under
one analysis schedule may therefore lead to excessive stopping under
another. Similarly, the efficacy threshold required to control type I
error depends on the probability of reaching the final analysis, which
is influenced by the maximum sample size and interim stopping rules.
These interactions motivate joint calibration of the design parameters.
Even a grid with five values for each of eight parameters would require
390,625 candidate design evaluations, each involving Monte Carlo
simulation (Section~\ref{sec-computational-cost}).

\section{Methods}\label{sec-methods}

This section formalizes BATON as a constrained Bayesian optimization
(BO) framework that pairs Gaussian process (GP) surrogate models with a
constraint-aware acquisition function to select candidate designs.
Supplementary Appendix C provides the full mathematical specification,
and Supplementary Figure S1 illustrates the calibration workflow.

\subsection{Problem Formulation}\label{sec-formulation}

Let \(\boldsymbol{\theta} \in \Theta \subset \mathbb{R}^{d}\) denote a
design vector of \(d\) searched coordinates, with design space
\(\Theta\) defined by their search bounds
(Table~\ref{tbl-calibration-inputs}). For each candidate design, let
\(\Psi_m(\boldsymbol{\theta})\) denote the true value of the \(m\)-th
operating characteristic under the specified simulation model, and let
\(\widehat{\Psi}_m(\boldsymbol{\theta}; R)\) denote its Monte Carlo
estimate from \(R\) simulated trials. The operating-characteristics
evaluator \[
\widehat{\Psi}(\boldsymbol{\theta}; R) =
\left(\widehat{\Psi}_1(\boldsymbol{\theta}; R), \ldots, \widehat{\Psi}_M(\boldsymbol{\theta}; R)\right)^\top
\in \mathbb{R}^M
\] maps a design vector \(\boldsymbol{\theta}\) and replication count
\(R\) to \(M\) Monte Carlo estimates. The investigator-supplied trial
simulator implements the simulation model, comprising the
data-generating process, statistical analysis model, and adaptive
decision rules, and the evaluator aggregates outcomes across simulated
trials to estimate the operating characteristics (Supplementary Appendix
C.4). BATON interacts with the evaluator only through its inputs and
outputs. The evaluator may also return estimated Monte Carlo variances
for use in fitting the GP surrogates (Section~\ref{sec-surrogate}).
Replication counts are specified per calibration scenario. For the SA
and BA designs, the calibration scenarios correspond to the null
hypothesis \(H_0\) and the targeted alternative \(H_1\), whereas SA--BA
designs include an additional null scenario for evaluating the
between-arm type I error (Supplementary Appendix A.4.5). In the present
work, \(\Psi_1(\boldsymbol{\theta})\) and
\(\Psi_2(\boldsymbol{\theta})\) are power and type I error, while
\(\Psi_3(\boldsymbol{\theta}) = E_0[N(\boldsymbol{\theta})]\) and
\(\Psi_4(\boldsymbol{\theta}) = E_1[N(\boldsymbol{\theta})]\) are the
expectations under \(H_0\) and \(H_1\) of the realized sample size
\(N(\boldsymbol{\theta})\), abbreviated \(E_0[N]\) and \(E_1[N]\). For
the SA and BA applications, the calibration task is \[
\begin{aligned}
\min_{\boldsymbol{\theta} \in \Theta} \quad & L(\mathbf{w};\, \boldsymbol{\theta}) \\
\text{subject to} \quad & c_1(\boldsymbol{\theta}) = (1 - \beta) - \Psi_1(\boldsymbol{\theta}) \le 0 \quad \text{(power)} \\
& c_2(\boldsymbol{\theta}) = \Psi_2(\boldsymbol{\theta}) - \alpha \le 0 \quad \text{(type I error)}
\end{aligned}
\]

The weighted sample-size objective \(L\) combines the maximum sample
size \(N_{\max}\) with the expected sample sizes
\(\Psi_3(\boldsymbol{\theta})\) and \(\Psi_4(\boldsymbol{\theta})\),
while investigator-specified weights \(\mathbf{w}=(w_0,w_1,w_N)\)
determine their relative importance (Section~\ref{sec-optimality}). The
constraints \(c_1\) and \(c_2\) require power of at least \(1 - \beta\)
and type I error of at most the one-sided significance level \(\alpha\).
The constraints and the expected-sample-size components of the objective
are defined in terms of the true operating characteristics
\(\Psi_m(\boldsymbol{\theta})\). However, BATON observes only their
Monte Carlo estimates, \[
\widehat{\Psi}_m(\boldsymbol{\theta}; R) = \Psi_m(\boldsymbol{\theta}) + \varepsilon_m(\boldsymbol{\theta}; R),
\] where \(\varepsilon_m(\boldsymbol{\theta}; R)\) denotes the Monte
Carlo estimation error. For the operating characteristics considered
here, each Monte Carlo estimate is an average over \(R\) independent
simulated trials and is unbiased for \(\Psi_m(\boldsymbol{\theta})\)
\citep{morrisSS2019}. Its Monte Carlo variance depends on the design
parameters \(\boldsymbol{\theta}\) and decreases with the replication
count \(R\). Constraints on additional operating characteristics, such
as expected trial duration or probability of early stopping, can be
incorporated without modifying the optimization framework.

\subsection{Sample-Size Optimality Criteria}\label{sec-optimality}

The objective \(L\) builds on classical sample-size optimality criteria
(hereafter, sample-size criteria) for two-stage binary designs
\citep{simon1989, jung2004}, such as minimizing the maximum sample size
(Minimax) or the expected sample size under the null hypothesis
(\(H_0\)-Optimal). The two represent competing operational priorities in
EVOLVE (Section~\ref{sec-operational}). \citet{mander2010} extended
these criteria to include alternative-optimal designs,
\citet{kwakjung2014} extended them to time-to-event endpoints, and
\citet{mander2012} generalized them through a weighted loss function
over \(E_0[N]\), \(E_1[N]\), and \(N_{\max}\). We also consider a
balanced criterion, constructed by analogy with \citet{fleming1982},
that gives equal weight to expected sample size under the null and
alternative hypotheses. We use the weighted loss function as the
objective in~Equation~\ref{eq-weighted-en},
\begin{equation}\phantomsection\label{eq-weighted-en}{
L(\mathbf{w};\, \boldsymbol{\theta}) =
w_N\, N_{\max}(\boldsymbol{\theta})
+ (1 - w_N)\big\{w_0\,E_0[N(\boldsymbol{\theta})] + w_1\,E_1[N(\boldsymbol{\theta})]\big\},
}\end{equation} where \(N_{\max}(\boldsymbol{\theta})\) is the
design-specified maximum sample size. The weights satisfy
\(w_N, w_0, w_1 \in [0,1]\) and \(w_0 + w_1 = 1\) when \(w_N < 1\).
Table~\ref{tbl-philosophy-weights} summarizes the weight configurations
corresponding to the classical sample-size criteria. Each weight
configuration defines a separate constrained optimization problem.
Different weight configurations may yield the same selected design.

For the SA and BA designs, setting \(w_N\) to 0 or 1 leaves maximum or
expected sample size unpenalized, respectively. For these designs,
\(w_N\) is therefore restricted to \([0.01, 0.99]\) to distinguish
designs with similar values of the primary criterion. The two terms of
Equation~\ref{eq-weighted-en} are normalized to account for their
different scales and clipped to \([0, 1]\) before weighting. The
weighted sum is then rescaled to patient units, yielding the implemented
objective \(L_{\mathrm{impl}}(\mathbf{w};\, \boldsymbol{\theta})\) that
BATON minimizes (Supplementary Appendix C.2). The criterion names
identify the objectives used during calibration and do not imply
optimality, which can be assessed directly when the exact optimum is
known, as in Section~\ref{sec-validation}. Section~\ref{sec-results}
reports three primary criteria (\(H_0\)-Optimal, Admissible with
\(w_N = 0.5\), Minimax), and designs under the balanced
(\(w_0 = w_1 = 0.5\)) and Admissible-N (\(w_N = 0.75\)) weight
configurations appear in Supplementary Appendix D.4, with
\(H_1\)-Optimal seamless designs in Supplementary Appendix E.

\begin{table}

\caption{\label{tbl-philosophy-weights}Weight configurations and
sample-size criteria for the objective function in
Equation~\ref{eq-weighted-en}.}

\centering{

\centering
\begin{tabular}{lll}
\toprule
Criterion & Weights & Objective\\
\midrule
$H_0$-Optimal & $w_N = 0,\ w_0 = 1,\ w_1 = 0$ & Minimize $E_0[N]$\\
$H_1$-Optimal & $w_N = 0,\ w_0 = 0,\ w_1 = 1$ & Minimize $E_1[N]$\\
Minimax & $w_N = 1$ & Minimize $N_{\max}$\\
Admissible & $w_N \in (0,1),\ w_0 = 1,\ w_1 = 0$ & Balance $E_0[N]$ and $N_{\max}$\\
Fleming-style balanced & $w_N = 0,\ w_0 = w_1 = 0.5$ & Minimize $(E_0[N] + E_1[N])/2$\\
\bottomrule
\end{tabular}

}

\end{table}%

\subsection{Surrogate-Guided Constrained Search}\label{sec-surrogate}

BATON uses independent GP surrogates for the \(J\) constraint functions
\(c_j\), \(j = 1, \ldots, J\), and the implemented objective
\(L_{\mathrm{impl}}(\mathbf{w};\, \boldsymbol{\theta})\) (Supplementary
Appendices C.1 and C.2). BATON initializes the search with a
space-filling Latin-hypercube sample \citep{mckay1979} or previously
evaluated designs, such as those from a search under another sample-size
criterion. At iteration \(t = 1, \ldots, T\), where \(T\) is the
iteration at which the search stops, the surrogates are fitted to the
accumulated evaluations \[
\mathcal{D}_t = \{(\boldsymbol{\theta}_i, \widehat{\Psi}(\boldsymbol{\theta}_i; R_i), R_i)\}_{i=1}^{n_t},
\] where \(n_t\) is the number of designs evaluated before iteration
\(t\), including the initial designs, and \(R_i\) is the replication
count used to evaluate design \(\boldsymbol{\theta}_i\). The estimated
objective values
\(\widehat{L}_{\mathrm{impl}}(\mathbf{w};\, \boldsymbol{\theta}_i; R_i)\)
and the estimated constraint values
\(\widehat{c}_j(\boldsymbol{\theta}_i; R_i)\) are computed from the
estimated operating characteristics
\(\widehat{\Psi}(\boldsymbol{\theta}_i; R_i)\) (Supplementary Appendix
C.3). BATON then approximates acquisition-function optimization by
scoring a newly sampled Latin-hypercube candidate pool, evaluates the
proposed batch of designs, and appends these evaluations
\(\mathcal{B}_t\) to form
\(\mathcal{D}_{t+1} = \mathcal{D}_t \cup \mathcal{B}_t\), to which the
surrogates are refitted (Supplementary Appendix C.4). As discussed in
Section~\ref{sec-formulation}, the Monte Carlo variance of
\(\widehat{\Psi}_m(\boldsymbol{\theta}; R)\) depends on the design
parameters and replication count, \[
\operatorname{Var}\{\widehat{\Psi}_m(\boldsymbol{\theta}; R)\} = \frac{\tau_m^2(\boldsymbol{\theta})}{R},
\] \looseness=-1where \(\tau_m^2(\boldsymbol{\theta})\) is the unknown
variance of the trial-level quantity averaged to obtain
\(\widehat{\Psi}_m(\boldsymbol{\theta}; R)\). Assuming that the Monte
Carlo variance of \(\widehat{\Psi}_m(\boldsymbol{\theta}_i; R_i)\) is
constant across the evaluated designs in \(\mathcal{D}_t\) can therefore
misrepresent uncertainty near feasibility boundaries. For the SA and BA
calibrations, BATON fits the GP surrogates for power and type I error
using the estimated Monte Carlo variances
\(\widehat{\Psi}_m(\boldsymbol{\theta}_i; R_i)\{1-\widehat{\Psi}_m(\boldsymbol{\theta}_i; R_i)\}/R_i\),
\(m = 1, 2\), bounded below by \(10^{-6}\). These variance estimates are
held fixed during each GP fit. The objective GP uses a fixed nugget of
\(10^{-6}\), yielding near-interpolation of the estimated objective
values (Supplementary Appendix C.1).

During search, BATON replaces each original statistical constraint
\(c_j(\boldsymbol{\theta}) \leq 0\) (Section~\ref{sec-formulation}) with
the tightened search constraint \(c_j(\boldsymbol{\theta}) \leq -b_j\),
where the buffer \(b_j\) reduces the likelihood of selecting designs
that appear to satisfy the original constraints due to Monte Carlo error
(Section~\ref{sec-algorithm}). An evaluated design
\(\boldsymbol{\theta}_i\) meets the tightened search constraints when
its estimated constraint values satisfy
\(\widehat{c}_j(\boldsymbol{\theta}_i; R_i) \leq -b_j\) for every \(j\).
When the index set \(\mathcal{I}_t\) defined below is nonempty, BATON
scores candidate designs using the expected constrained-improvement
(ECI) acquisition function
\citep{schonlau1998, gardner2014bayesopt, gelbart2014}, \[
\alpha_{\mathrm{ECI}}(\boldsymbol{\theta}) = EI(\boldsymbol{\theta}) \times \Pi(\boldsymbol{\theta}),
\] where \(EI(\boldsymbol{\theta})\) is the expected improvement
\citep{jones1998} and \(\Pi(\boldsymbol{\theta})\) is the probability of
satisfying the tightened search constraints, both computed under the GP
posterior distributions given \(\mathcal{D}_t\) with the candidate
design \(\boldsymbol{\theta}\) and the weights \(\mathbf{w}\) held
fixed. This probability is approximated by \[
\Pi(\boldsymbol{\theta}) = \prod_{j=1}^{J} \Pr\{c_j(\boldsymbol{\theta}) \leq -b_j \mid \mathcal{D}_t\},
\] which assumes conditional independence of the constraint GP
predictions. The expected improvement is \[
EI(\boldsymbol{\theta}) = \mathbb{E}[\max\{0, L^{*} - L_{\mathrm{impl}}(\mathbf{w};\, \boldsymbol{\theta})\} \mid \mathcal{D}_t],
\qquad
L^{*} = \min_{i \in \mathcal{I}_t} \mathbb{E}\{L_{\mathrm{impl}}(\mathbf{w};\, \boldsymbol{\theta}_i) \mid \mathcal{D}_t\},
\] where the expectation is taken over the posterior distribution of the
unknown objective value
\(L_{\mathrm{impl}}(\mathbf{w};\, \boldsymbol{\theta})\) at the
candidate design, and \(\mathcal{I}_t\) indexes the evaluated designs
that meet the tightened search constraints, restricted to those
evaluated at the highest configured replication count when any are
present (Supplementary Appendix C.5). Defining the reference value
\(L^{*}\) from posterior means, not from the estimated objective values,
is the plug-in formulation of \citet{picheny2013benchmark} and is
closely related to the Monte Carlo noisy-EI formulation of
\citet{letham2019}. For the SA and BA designs, separate null and
alternative simulations yield independent Monte Carlo errors in the
power and type I error estimates for a fixed design, although the
underlying constraint surfaces may be dependent. Prior work finds that
explicit modeling of constraint dependence is most useful when the
feasible region is very small or the optimum lies on its boundary
\citep{zhang2024dependence}. The independence approximation affects only
the search and does not affect the statistical guarantee provided by
certification (Section~\ref{sec-algorithm}). When \(\mathcal{I}_t\) is
empty, BATON scores candidate designs using a pre-feasibility
acquisition score (Supplementary Appendix C.4).

In the SA and BA calibrations, three design parameters are integers
(\(N_{\max}\), \(e_{\min}\), \(K\)). BATON 0.4.0 uses a continuous
relaxation of these parameters, evaluates the acquisition function at
continuous parameter values, and rounds them before each design
evaluation (Supplementary Appendix C.4). Consequently, the operating
characteristics are piecewise constant with respect to the relaxed
integer-valued parameters, and the GP surrogates smooth over the
resulting discontinuities \citep{jung2004}.

\subsection{Search, Selection, and Verification}\label{sec-algorithm}

\looseness=-1Calibration proceeds in three stages, namely \emph{search},
\emph{candidate selection}, and \emph{independent statistical
verification}, whose final step is \emph{certification} (Supplementary
Figure S1). Selection based on noisy Monte Carlo estimates can favor
designs with underestimated objective values or overly favorable
constraint estimates, a manifestation of the winner's curse
\citep{smith2006optimizer, andrews2024inference}. We therefore use
higher replication counts for candidate selection and independent
simulations for verification. During search, each newly proposed design
is evaluated using a configurable replication count \(R_i\), set to
\(R_{\text{low}} = 3{,}000\) simulated trials per calibration scenario
in the reported calibrations. The SA and BA calibrations use a common
buffer \(b_j = b = 0.0115\), computed at \(R_{\text{low}}\) and held
fixed throughout search, which increases the power requirement to
\(1-\beta+b\) and reduces the type I error limit to \(\alpha-b\). To
reduce computational burden, BATON employs convergence criteria based on
negligible improvement in the best objective value or persistently small
maximum acquisition function values among sampled candidate designs. The
search terminates when either convergence criterion is satisfied or the
evaluation cap (the maximum number of design evaluations) is reached
(Supplementary Appendix C.5).

To improve the precision of the estimates for promising designs,
candidate selection begins with the \emph{validation gate}. Up to ten
designs with the smallest estimated objective values among those meeting
the tightened search constraints during search are re-evaluated using
\(R_{\text{high}} = 10{,}000\) simulated trials per calibration
scenario. The validation gate passes if the Monte Carlo estimates for at
least 30\% of the re-evaluated designs satisfy the original statistical
constraints (Supplementary Appendix C.3). If the gate passes, we select
the re-evaluated design with the smallest estimated objective value
among those meeting the original statistical constraints
\citep{boesel2003}, subject to a tie-breaking rule (Supplementary
Appendix C.3). To avoid basing selection on small differences in
estimated objective values, designs with estimates within 0.2 patient
units of the smallest are treated as tied. For the SA and BA designs,
the tie is resolved in favor of the smallest \(N_{\max}\). If the gate
fails, or if no evaluated design meets the tightened search constraints,
the workflow can continue the search at higher replication counts.
Neither case occurred in the searches for the reported designs.

For the SA and BA calibrations, the \emph{selected design} then
undergoes a five-seed \emph{acceptance check} to assess whether its
estimated operating characteristics consistently satisfy the original
statistical constraints across independent simulations. We evaluate the
selected design at five additional independent random-number seeds,
using \(R_{\text{high}}\) simulated trials per calibration scenario at
each seed, and require its estimated operating characteristics to
satisfy the original statistical constraints at each seed separately.
For the primary SA and BA calibrations, only designs passing the
acceptance check were eligible for final design selection across
searches (Supplementary Appendix C.3). The validation gate and the
acceptance check compare Monte Carlo point estimates of the operating
characteristics with the original statistical constraints, without
constructing confidence limits.

Independent statistical verification mitigates selection bias by
re-evaluating selected designs at random-number seeds withheld from
search and candidate selection. Each design's parameter values are fixed
before its own verification simulations are conducted. To account for
Monte Carlo uncertainty in the resulting estimates, we construct exact
one-sided Clopper--Pearson confidence limits for probability-valued
operating characteristics, such as power \(\Psi_1(\boldsymbol{\theta})\)
and type I error \(\Psi_2(\boldsymbol{\theta})\). A certification family
comprises the confidence statements used to assess constraint
satisfaction for a specified collection of designs. For example,
evaluating three designs against the power and type I error constraints
produces six confidence statements, each at level \(1 - 0.05/6\) under
equal allocation. The confidence levels are chosen so that the
noncoverage probabilities of the statements in a family sum to at most
0.05. By the Bonferroni inequality, the statements then hold
simultaneously with probability at least 0.95. When verification results
inform selection among multiple designs, the certification family must
account for all designs evaluated for that selection (Supplementary
Appendix D.5).

Certification uses the verification estimates and their Monte Carlo
uncertainty to determine whether there is sufficient statistical
evidence that a selected design satisfies the original statistical
constraints. A design is certified when all of its simultaneous
confidence limits satisfy the original statistical constraints, which
for the SA and BA designs requires a lower confidence limit for power of
at least \(1-\beta\) and an upper confidence limit for type I error of
at most \(\alpha\). The certification procedure bounds by 0.05 the
probability of falsely certifying any design within a certification
family (Supplementary Appendix D.5). Certification guarantees apply
under the specified simulation model and scenarios. Extending these
guarantees to unsimulated parameter values requires additional methods
\citep{sklar2021thesis, yang2022guarantees}. Tables 3 and 4 report the
estimates from independent statistical verification rather than the
candidate-selection estimates.

BATON is implemented as an R package \citep{R-base}, with version 0.4.0
used for the primary calibrations and optimizer comparisons,
\texttt{DiceKriging} \citep{DiceKriging} for GP fitting, and a separate
R package for the EVOLVE trial simulator. Supplementary Appendix C.4
provides implementation details and Algorithm S1, Supplementary Appendix
D.2 describes the exact Simon benchmark using \texttt{clinfun}
\citep{clinfun}, and Supplementary Appendix F provides software
provenance and code.

\section{Results}\label{sec-results}

We applied BATON to representative SA and BA subtrial designs motivated
by EVOLVE. All designs in Tables 3 and 4 were certified
(Section~\ref{sec-algorithm}), and their design parameters are reported
in Supplementary Appendix D.5. All four SA--BA designs were also
certified, with calibration results reported in Supplementary Appendix
E.

\subsection{Single-Arm Design
Calibration}\label{single-arm-design-calibration}

\looseness=-1For Scenario A, the searches that produced the three
reported designs used 124 to 193 design evaluations in total, including
the validation gate. Among the reported designs, \(H_0\)-Optimal
achieves the smallest \(E_0[N] = 11.2\) at the largest
\(N_{\max} = 32\). Admissible and Minimax both have \(N_{\max} = 30\),
but \(E_0[N]\) is approximately eight patients lower for Admissible
(Table~\ref{tbl-singlearm-philosophy}, Figure~\ref{fig-case-study}(A),
and Supplementary Appendix D.4). Estimated power ranged from 0.821 to
0.961, with type I error of at most 0.015. Power and type I error are
statistical constraints, so neither must equal its specified limit. Both
the Admissible and Minimax designs attained the smallest permitted
maximum sample size of 30 patients, while the \(H_0\)-Optimal design
attained the lowest permitted minimum event requirement
(Table~\ref{tbl-calibration-inputs}). Wider bounds may admit designs
with smaller sample sizes. Under the assumed null scenario, the reported
\(H_0\)-Optimal and Admissible designs for EVOLVE would enroll, on
average, fewer than half their respective maximum sample sizes.

\begin{table}

\caption{\label{tbl-singlearm-philosophy}Operating characteristics for
Scenario A (TNBC) SA designs by sample-size criterion (\(m_0 = 3.8\)
months, \(m_1 = 9\) months). \(E_0[N]\) and \(E_1[N]\) denote expected
sample size under the null and alternative hypotheses, respectively.
Estimates are from independent statistical verification (50,000
simulated trials per hypothesis, pooled over five withheld seeds).
Values in parentheses are Monte Carlo standard errors (MCSE). Efficiency
is defined as \(1 - E_0[N]/N_{\max}\).}

\centering{

\centering
\begin{tabular}{lcccccc}
\toprule
Criterion & $N_{\max}$ & $E_0[N]$ & $E_1[N]$ & Power (MCSE) & Type I error (MCSE) & Efficiency\\
\midrule
$H_0$-Optimal & 32 & 11.2 & 28.2 & 0.821 (0.002) & 0.014 (0.001) & 0.65\\
Admissible & 30 & 13.3 & 27.7 & 0.861 (0.002) & 0.015 (0.001) & 0.56\\
Minimax & 30 & 21.4 & 29.9 & 0.961 (0.001) & 0.012 (<0.001) & 0.29\\
\bottomrule
\end{tabular}

}

\end{table}%

\subsection{Between-Arm Design
Calibration}\label{between-arm-design-calibration}

\begin{figure}[htb]

\centering{

\includegraphics[width=1\linewidth,height=\textheight,keepaspectratio]{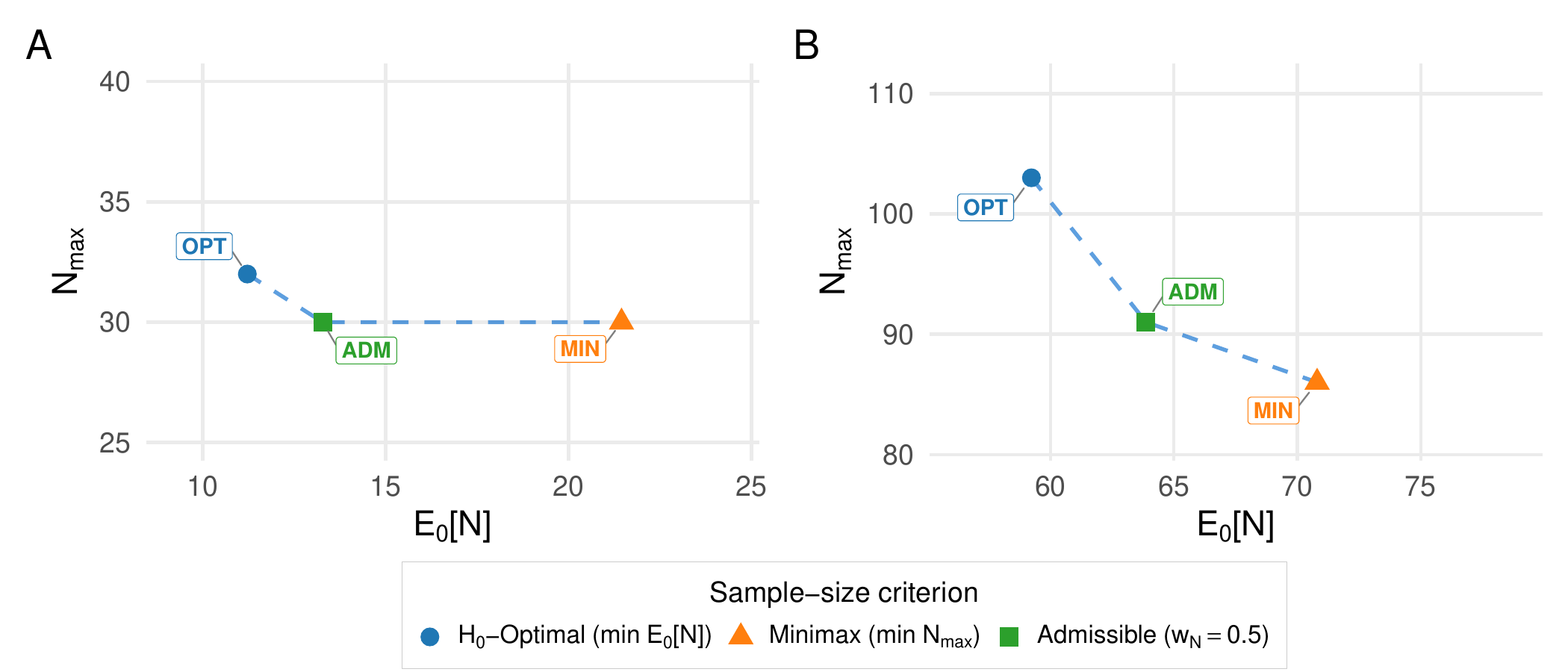}

}

\caption{\label{fig-case-study}Sample-size trade-offs for representative
EVOLVE designs. \textbf{(A)} SA Scenario A (TNBC), expected sample size
under the null versus maximum sample size
(Table~\ref{tbl-singlearm-philosophy}). \textbf{(B)} BA Scenario B
(ER+/HER2−), corresponding total sample sizes across both arms
(Table~\ref{tbl-multiarm-philosophy}). Dashed lines are visual guides
connecting the reported designs.}

\end{figure}

For the BA comparison in Scenario B, the assumed median PFS values
correspond to a data-generating hazard ratio of
\((m_0/m_1)^\kappa \approx 0.59\) under the common Weibull shape. In
contrast to Scenario A, the three calibrated designs for Scenario B had
distinct values of both \(E_0[N]\) and \(N_{\max}\)
(Figure~\ref{fig-case-study}(B)). \(H_0\)-Optimal achieves the smallest
\(E_0[N]\) (59.2 patients) at the largest \(N_{\max}\) (103 patients),
whereas Minimax limits \(N_{\max}\) to 86 patients at the cost of a
higher \(E_0[N]\) (70.8 patients). The Admissible design has
intermediate values of \(N_{\max}\) (91 patients) and \(E_0[N]\) (63.9
patients). This ordering is consistent with the sample-size priorities
of the three criteria and parallels the relation among optimal, minimax,
and admissible two-stage designs \citep{simon1989, jung2004}. Relative
to Minimax, the \(H_0\)-Optimal design reduces \(E_0[N]\) by
approximately 12 patients at the cost of increasing \(N_{\max}\) by 17
patients (Table~\ref{tbl-multiarm-philosophy}). Across the five
independent searches from which each reported design was chosen
(Supplementary Appendix C.3), the standard deviations of \(N_{\max}\)
were 9.7, 4.1, and 1.6 patients for the \(H_0\)-Optimal, Admissible, and
Minimax criteria, respectively, with corresponding standard deviations
of \(E_0[N]\) of 1.5, 3.1, and 3.0 patients. The \(H_0\)-Optimal
searches had the smallest variability in \(E_0[N]\), whereas the Minimax
searches had the smallest variability in \(N_{\max}\), consistent with
the respective sample-size priorities of these criteria. Six of the 15
primary Scenario B searches were ineligible at the acceptance check
(Supplementary Appendix C.3). Supplementary Appendix D.4 provides
additional results across searches and designs calibrated under the
balanced and Admissible-N criteria. For EVOLVE, the choice among the
three reported designs therefore depends on whether lower expected
enrollment under the null justifies reserving additional enrollment
capacity.

\begin{table}

\caption{\label{tbl-multiarm-philosophy}Operating characteristics for
Scenario B (ER+/HER2\(-\)) BA designs by sample-size criterion
(\(m_0 = 6\) months, \(m_1 = 9\) months). \(N_{\max}\), \(E_0[N]\), and
\(E_1[N]\) denote total sample size (both arms combined, 1:1
randomization). Efficiency is defined as \(1 - E_0[N]/N_{\max}\).
Estimates are from independent statistical verification (100,000
simulated trials per hypothesis, pooled over ten withheld seeds). Values
in parentheses are Monte Carlo standard errors (MCSE).}

\centering{

\centering
\begin{tabular}{lcccccc}
\toprule
Criterion & $N_{\max}$ & $E_0[N]$ & $E_1[N]$ & Power (MCSE) & Type I error (MCSE) & Efficiency\\
\midrule
$H_0$-Optimal & 103 & 59.2 & 91.1 & 0.804 (0.001) & 0.082 (0.001) & 0.42\\
Admissible & 91 & 63.9 & 83.8 & 0.810 (0.001) & 0.086 (0.001) & 0.30\\
Minimax & 86 & 70.8 & 81.5 & 0.817 (0.001) & 0.094 (0.001) & 0.18\\
\bottomrule
\end{tabular}

}

\end{table}%

\subsection{Comparative Evaluation}\label{sec-validation}

To assess BATON's optimization performance relative to known optima, we
benchmarked it on 12 binary Phase II trial scenarios with null response
rates \(p_0 \in [0.05, 0.30]\) and absolute response-rate differences of
0.15 and 0.20. Ten scenarios specified type I error and power
requirements of 0.10 and 0.80, respectively, and two specified 0.05 and
0.90 (Supplementary Table S5). BATON achieved a mean \(E_0[N]\) ratio
(BATON/Simon) of 1.036 (SD: 0.041, maximum: 1.135), recovering the
Simon-optimal design exactly in four scenarios. All 12 designs satisfied
their respective power and type I error requirements by exact binomial
calculation. Differences from the Simon optima reflect the optimization
search rather than the statistical model, as BATON optimizes a
continuous reparameterization of the same frequentist Simon two-stage
design (Supplementary Appendix D.2).

To assess variability across independent searches, we additionally
conducted 10 searches under one Simon benchmark scenario with search
bounds containing the known optimum \citep[Supplementary Appendices D.2
and D.3]{simon1989}. The searches stopped after 232--300 design
evaluations. All 10 searches identified designs with \(E_0[N]\) within
1\% of the enumerated optimum, with eight attaining the optimum exactly.
The operating characteristics of every Simon design are computed
exactly, so the reported values have no Monte Carlo estimation error.
Simulation is used during these benchmark searches to supply Monte Carlo
variance estimates to the GP surrogates (Supplementary Appendix D.2).
When the design space is small and discrete and the operating
characteristics can be calculated exactly, exhaustive enumeration
identifies the optimum and should be preferred. BATON is intended for
applications such as the EVOLVE subtrials, where evaluating each
candidate design requires Monte Carlo simulation and enumeration at
sufficient resolution is computationally burdensome
(Section~\ref{sec-computational-cost}).

We compared BATON 0.4.0 with particle swarm optimization (PSO)
\citep{kennedy1995pso}, a genetic algorithm (GA) \citep{holland1975},
simulated annealing (SANN) \citep{kirkpatrick1983}, and random search,
as well as grid search for Scenario B
(Table~\ref{tbl-optimizer-comparison}). Within each comparison problem,
all methods used the same objective, parameter bounds, and statistical
constraints, with comparable simulation budgets for the survival-design
comparisons. We adapted PSO, GA, and SANN using feasibility rules based
on \citet{deb2000} that prioritize designs satisfying the constraints.
Simulated annealing used GenSA \citep{xiang2013gensa} for the Simon
benchmarks and the SANN method of \texttt{optim}
\citep{R-base, belisle1992} for the survival-design comparisons. On the
Simon benchmark with exact operating characteristics, BATON identified
designs within 0.01 patients of the enumerated minimum expected sample
size under the null in 6 of 15 independent searches, more frequently
than any competing method, and had the smallest median ratio of
\(E_0[N]\) to the enumerated optimum
(Table~\ref{tbl-optimizer-comparison}).

For both survival-design problems, we applied the same
candidate-selection procedure to every method. From each search, we
re-evaluated up to ten designs with the smallest estimated objective
values among those satisfying the tightened search constraints, using
\(R_{\text{high}}\) simulated trials per hypothesis. We selected the
design with the smallest re-estimated objective value among those
satisfying the original constraints, subject to a tie rule
(Supplementary Appendix D.1), and independently verified its operating
characteristics (Section~\ref{sec-algorithm}). This primary
candidate-selection procedure was specified before verification results
were available. Supplementary Appendices D.1 and D.6 describe the
selection procedure and optimizer configurations.

For Scenario A, BATON, PSO, GA, and random search each produced
certified designs in all five independent searches, whereas SANN did so
in four. All 25 selected designs satisfied the constraints under the
pointwise one-sided 95\% normal-approximation confidence limits
specified before these runs. Certification applies exact simultaneous
confidence limits across all 25 designs to the same verification results
(Supplementary Appendices D.5 and D.6.2). BATON attained the lowest
observed mean objective value among certified designs (11.16), compared
with SANN (13.06), PSO (14.09), random search (16.77), and GA (17.20).
SANN selected designs with lower objective values than BATON at four of
the five search seeds, although one of these designs did not attain
certification. Its remaining search yielded an objective value of 19.46.

For Scenario B, BATON, PSO, GA, and grid search each produced certified
designs in all five independent searches, whereas SANN did so in three.
BATON attained the lowest observed mean objective value among certified
designs at comparable simulation budgets, 51.28 compared with 53.04 for
SANN, 54.72 for PSO, and 57.35 for GA. Grid search yielded a mean
objective value of 101.25 (Table~\ref{tbl-optimizer-comparison}). The
mean objective-value differences favoring BATON over PSO, GA, and SANN
were 3.44, 6.07, and 1.76, with bootstrap standard errors across search
seeds of 1.17, 1.81, and 1.85, respectively. The difference between
BATON and SANN was smaller than its bootstrap standard error. Across
both survival-design problems, BATON, PSO, and GA produced certified
designs in every search under the primary candidate-selection procedure.
BATON's mean objective values were approximately 3 lower than those of
PSO and 6 lower than those of GA in each scenario. SANN achieved mean
objective values closer to BATON's among certified designs, although
three of its ten searches did not yield a certified design.

We also applied PSO, GA, and SANN to Scenario B without constraints in
optimization or candidate selection. Although unconstrained optimization
attained substantially lower objective values, none of the 15 selected
designs met the power requirement, illustrating the importance of
incorporating statistical constraints into the search. Estimated power
ranged from 0.12 to 0.53 (Supplementary Appendix D.6.3).

\begin{table}

\caption{\label{tbl-optimizer-comparison}BATON 0.4.0 and alternative
optimizers on Scenario B (BA Admissible problem, five search seeds per
method) and on the exact Simon benchmark (three scenarios, five seeds).
Certification outcomes are the numbers of certified/unresolved/not
certified runs, where unresolved means both point estimates meet the
constraints but at least one simultaneous confidence limit does not.
Objective value is the mean {[}range{]} over the n certified runs of the
implemented objective (Supplementary Appendix C.2, lower is better),
after up to ten leading designs from each run whose estimates satisfy
the tightened search constraints were re-evaluated at
\(R_{\text{high}} = 10{,}000\) simulated trials per hypothesis
(Section~\ref{sec-validation}). The grid-search designs were added after
the Scenario B certification family of 160 statements was specified, and
their certification holds under the expanded families that include them
(Supplementary Appendix D.6.3). Cost per run counts millions of
simulated trials per hypothesis for search, candidate selection and
verification. Simulated annealing used the SANN method of \texttt{optim}
for Scenario B and GenSA for the Simon benchmark (Supplementary Appendix
D.6.4). Simon columns give the number of searches within 0.01 of the
enumerated minimum \(E_0[N]\) and the median ratio to it. A dash means
not run or not applicable.}

\centering{

\centering\begingroup\fontsize{10}{12}\selectfont

\resizebox{\ifdim\width>\linewidth\linewidth\else\width\fi}{!}{
\begin{tabular}{lccccc}
\toprule
\multicolumn{1}{c}{ } & \multicolumn{3}{c}{Scenario B} & \multicolumn{2}{c}{Simon, exact} \\
\cmidrule(l{3pt}r{3pt}){2-4} \cmidrule(l{3pt}r{3pt}){5-6}
Method & \makecell[c]{Certification\\outcomes} & Objective value (n) & Cost per run & \makecell[c]{Within 0.01\\of optimum} & Median ratio\\
\midrule
BATON & 5/0/0 & 51.28 [48.17, 53.98] (5) & 0.858--1.047 & 6/15 & 1.035\\
PSO & 5/0/0 & 54.72 [52.68, 56.14] (5) & 1.046 & 2/15 & 1.045\\
GA & 5/0/0 & 57.35 [52.96, 63.52] (5) & 1.046 & 0/15 & 1.067\\
Simulated annealing & 3/1/1 & 53.04 [49.65, 56.34] (3) & 1.046 & 0/15 & 1.103\\
Random search & -- & -- & -- & 1/15 & 1.164\\
Grid search & 5/0/0 & 101.25 [99.68, 107.55] (5) & 0.968 & -- & --\\
\bottomrule
\end{tabular}}
\endgroup{}

}

\end{table}%

\subsection{Computational Cost}\label{sec-computational-cost}

\looseness=-1For the EVOLVE calibrations reported here, SA searches
completed in 35 to 66 minutes and BA searches in 2.7 to 4.5 hours on a
16-core node with 32 GB of memory. For each primary Scenario B
criterion, the wall-clock times of the five independent search jobs
totaled 15.4 to 21.9 hours. The searches, acceptance checks, and
independent verification of the eight evaluated SA and BA designs used
1,203 allocated core-hours (Supplementary Appendix C.3).

Supplementary Appendices D.6.1 and D.6.4 provide the optimizer
configurations and computational cost accounting for the comparative
evaluation. The grid search at comparable simulation budgets evaluated
two values for each of the eight calibrated design parameters, yielding
256 candidate designs per search. A finer grid for Scenario B with three
values per parameter yielded 6,561 attempted design evaluations, with 18
failed evaluations excluded from candidate selection. The selected
design was certified with an objective value of 70.45, compared with
BATON's mean of 51.28. The finer grid search required 3,593.9 allocated
core-hours, approximately 47 times the median of 76.3 core-hours per
BATON comparison run (Supplementary Appendices D.6.3 and D.6.4). These
results illustrate how increasing grid resolution can rapidly increase
computational cost when each design requires simulation.

\section{Operational Impact in EVOLVE}\label{sec-operational}

BATON was applied during the development of EVOLVE, where its
calibration outputs informed four aspects of trial design and
operational planning, including decisions that had to be made well
before first patient enrollment. These outputs address practical
barriers that commonly arise in launching master-protocol trials
\citep{masterprotocols2018}. First, the maximum sample size for each
design had to be finalized approximately three months before first
patient enrollment. The steering committee considered BATON-generated
candidate designs and their sample-size trade-offs when selecting the
design for the first subtrial. Figure~\ref{fig-case-study}(B)
illustrates the types of comparisons presented to the committee,
highlighting the trade-off between a lower \(N_{\max}\) of 86 total
patients under Minimax and a lower \(E_0[N]\) under the \(H_0\)-Optimal
criterion, which required a higher \(N_{\max}\) of 103 patients. These
comparisons quantified a trade-off that had previously been considered
informally. The operating characteristics reported here are for
representative designs calibrated after the~committee's decision.

Second, the calibrated design parameters specify the timing of interim
analyses and the requirements for making interim decisions. For example,
the simulated \(H_0\)-Optimal BA design in Scenario B requires at least
11 events in each arm before an interim decision, together with a fixed
requirement of at least three months of median follow-up in each arm
(Supplementary Appendix A.3.4). These parameters inform monitoring plans
under which the reported operating characteristics hold. We have not
evaluated sensitivity to departures from the calibrated schedule, and
material deviations warrant re-evaluation. Third, with 10--15 subtrials
launching sequentially, scenario-specific expected sample sizes and
timeline projections helped the program office anticipate resource
conflicts and plan site capacity. Finally, when a program partner
requested an SA--BA design during EVOLVE's development, BATON
accommodated the new design within the same calibration workflow,
allowing its operational implications to be evaluated (Supplementary
Appendix E).

\section{Discussion}\label{sec-discussion}

BATON addresses the challenge of jointly calibrating interacting design
parameters in complex adaptive trials when the objective and statistical
constraints require Monte Carlo simulation. In the SA and BA calibration
problems motivated by EVOLVE, BATON attained the lowest observed mean
objective value among certified designs at comparable simulation budgets
and produced a certified design in every search under the primary
candidate-selection procedure (Section~\ref{sec-validation}). BATON also
applies established sample-size optimality criteria
\citep{simon1989, jung2004, mander2012} from frequentist two-stage
designs to multi-parameter Bayesian adaptive designs with
simulation-based operating characteristics \citep[see
also][]{wathen2008}, allowing investigators to compare clinically and
operationally meaningful trade-offs among feasible designs. Independent
statistical verification addresses the winner's curse arising from
optimization of noisy Monte Carlo estimates. Certification using
simultaneous confidence limits bounds the probability of falsely
certifying designs within specified certification families without
relying on the accuracy of the GP surrogates. Unlike the PSO, GA, and
SANN implementations in the survival-design comparisons, BATON uses
surrogate predictions of the objective and statistical constraints,
together with their uncertainty, to guide the selection of designs to
evaluate. This may be advantageous when evaluations are expensive and
design parameters interact.

Beyond EVOLVE, this calibration challenge arises across Bayesian
adaptive designs, including basket, umbrella, response-adaptive, and
enrichment designs \citep{berryAdaptive2010, masterprotocols2018}.
Existing simulation frameworks facilitate operating-characteristic
estimation for complex adaptive designs
\citep{hagar2025platform, batss2024}, and Bayesian optimization has
guided within-trial dose allocation \citep{takahashi2021a, willard2025}.
BATON complements this work by automating the search for feasible
designs under competing objectives. For designs with analytically
tractable operating characteristics, software such as \texttt{gsDesign}
\citep{anderson2022} and \texttt{rpact} \citep{wassmer2024} provides
alternative approaches to calibration. BATON targets designs requiring
simulation-based calibration, for which investigators must specify a
valid trial simulator, clinically meaningful design parameter bounds,
and statistical requirements.

The EVOLVE application suggests two practical lessons for similar
calibration problems. First, when clinical and operational priorities
compete, calibrate designs under multiple sample-size criteria and
present their estimated trade-offs rather than prespecifying a single
criterion. Second, separate search from candidate selection and
independent statistical verification, and document these procedures to
support reproducible calibration.

Several limitations warrant consideration. First, the EVOLVE designs
depend on clinical and simulation assumptions that require domain
expertise. Delayed treatment effects, such as those observed with some
immunotherapy combinations, may increase the risk of premature futility
stopping. Operating characteristics may also be sensitive to assumed
accrual rates and departures from the planned timing of interim
analyses. For SA cohorts, type I error may inflate if the
historical-control median PFS becomes unrepresentative because of
changes in standards of care or patient mix. We have not systematically
evaluated sensitivity to departures from these assumptions in the
present applications.

Second, BATON inherits the limitations of surrogate-guided constrained
optimization. The ECI criterion approximates joint feasibility using
marginal feasibility probabilities, which may be inaccurate when
constraints are dependent. BATON does not guarantee global optimality
and may leave feasible regions unexplored in high-dimensional design
spaces. In Scenario B, the certified balanced-weight design had smaller
values of both \(N_{\max}\) and \(E_0[N]\) than the reported Minimax
design (Supplementary Appendix D.4). Sensitivity analyses indicate that
GP lengthscale initialization and covariance kernel specification can
influence optimization performance. Matérn-3/2 attained a lower mean
objective value than BATON's default Matérn-5/2 kernel in all three
calibration problems, although relative kernel performance varied across
individual searches. All selected survival designs were certified
(Supplementary Appendix D.3). Monte Carlo error and the conservative
search buffer can exclude feasible designs near constraint boundaries.
We have not systematically evaluated how often the buffer excludes
feasible designs with more favorable objective values. GP surrogate
accuracy further depends on the smoothness of the relationship between
design parameters and operating characteristics, and pronounced
non-smoothness near constraint boundaries may require local refinement.
The comparative results support BATON's utility in the settings
evaluated but do not establish superiority across all calibration
problems.

BATON's modular architecture allows alternative trial assumptions to be
incorporated into the trial simulator to assess sensitivity or calibrate
designs subject to statistical constraints across multiple scenarios.
Additional adaptations, including sample-size re-estimation, arm
dropping, and response-adaptive allocation, could also be incorporated
into the simulator, with their associated design parameters calibrated
by BATON.

\looseness=-1In EVOLVE, cohorts are evaluated independently because they
are defined by different biomarkers and therapies. Borrowing information
across cohorts could improve precision in small cohorts but may inflate
cohort-specific type I error when treatment effects differ across
cohorts. A hierarchical analysis model could be incorporated into the
trial simulator, with the evaluator estimating cohort-level and
platform-level operating characteristics under different patterns of
treatment-effect heterogeneity. BATON could then calibrate designs
subject to constraints on these quantities, including familywise error
rate or false discovery rate. Similarly, alternative survival estimands,
such as landmark survival rates or restricted mean survival time, could
be accommodated by modifying the simulator's analysis model and decision
rules. Although our applications focus on the testing properties of
adaptive decision rules, estimation bias and interval coverage could
also be incorporated as statistical constraints, either unconditionally
or conditional on selection events such as declaring efficacy. We have
not evaluated these extensions.

Future methodological developments include calibration of Phase I
dose-finding designs under joint safety and efficacy requirements and
acquisition functions that account for dependence among statistical
constraints. More broadly, BATON enables investigators to jointly
calibrate interacting design parameters, compare designs under competing
clinical and operational objectives, and independently assess whether
the selected designs satisfy preselected statistical requirements.

\section*{Funding}\label{funding}
\addcontentsline{toc}{section}{Funding}

This work was supported by U.S. Department of Health and Human Services
Advanced Research Projects Agency for Health, Adaptive Platform Trials
for Therapeutics (ADAPT) (ARPA-H-MAI-24-01-03); U.S. National Institutes
of Health (NIH) U01 CA274298, NIH P50 CA257911, NIH T32 CA106209; UNC
Lineberger Comprehensive Cancer Center and its University Cancer
Research Fund and National Cancer Institute award (NCI P30CA016086);
National Cancer Institute Specialized Program of Research Excellence
(SPORE) in Breast Cancer (NIH/NCI P50-CA058223); and Department of
Defense HT9425241103100121.

\section*{Disclosure Statement}\label{disclosure-statement}
\addcontentsline{toc}{section}{Disclosure Statement}

The authors report there are no competing interests to declare. During
the preparation of this work, the authors used Anthropic Claude (via
Claude Code) for coding assistance with the simulation and analysis
software and for language editing of author-written text; the authors
reviewed and verified all code outputs, numerical results, and text, and
take full responsibility for the content of the manuscript.

\section*{Data Availability
Statement}\label{data-availability-statement}
\addcontentsline{toc}{section}{Data Availability Statement}

No patient-level data were used in this study. All results are based on
simulated trial data generated under the design scenarios and
operating-characteristic targets specified in Section~\ref{sec-evolve}.
The BATON R package is available at https://github.com/rashidlab/BATON,
with the companion evolveTrial package providing the simulation
infrastructure. Simulation code and scenario configurations for
regenerating the reported summaries, figures and tables from archived
records, and for rerunning the analyses with the computational resources
described in Supplementary Appendix F.3 are available at
https://github.com/rashidlab/baton-jasa-repro. Supplementary Appendix F
documents full reproducibility details.

\phantomsection\label{supplementary-material}
\bigskip

\begin{center}

{\large\bf SUPPLEMENTARY MATERIAL}

\end{center}

\begin{description}
\item[Supplementary Materials:]
Supplementary Appendices A--F. (PDF file)
\end{description}

\bibliography{references.bib}

\end{document}


\maketitle

\renewcommand*\contentsname{Table of contents}
{
\hypersetup{linkcolor=}
\setcounter{tocdepth}{2}
\tableofcontents
}

\section{Supplementary Appendix A: EVOLVE Trial Design
Specifications}\label{sec-appendix-A}

This appendix provides the formal statistical models, priors, and
stopping rules for each design type calibrated in the manuscript and
supplement. The simulation specifications are provided in Supplementary
Appendix B, and the calibrated design parameters are reported in
Supplementary Appendices D.5 (single-arm and between-arm) and E
(seamless two-stage).

\subsection{A.1 Overview}\label{a.1-overview}

The EVOLVE trial employs three Bayesian adaptive designs, each sharing a
piecewise exponential survival model but differing in the comparison
structure. The single-arm (SA) and between-arm (BA) designs build on the
Bayesian piecewise exponential framework of Qing, Thall, and Yuan
(2023), with their design parameters jointly calibrated under competing
sample-size optimality criteria using BATON. The seamless two-stage
(SA--BA) design combines single-arm screening with a randomized
between-arm comparison (Section A.4). EVOLVE, which we refer to as a
platform trial, is classified as an umbrella trial (Hirakawa et al.
2018), with subtrials using historical or subtrial-specific reference
arms rather than a common concurrent control.

All designs use progression-free survival (PFS) as the primary endpoint,
defined as the time from treatment initiation (SA, seamless) or
randomization (BA) to disease progression per RECIST 1.1 or death,
whichever occurs first.

\subsection{A.2 Single-Arm Design (SA)}\label{a.2-single-arm-design-sa}

\subsubsection{A.2.1 Primary Endpoint and
Hypotheses}\label{a.2.1-primary-endpoint-and-hypotheses}

Each arm is evaluated independently against a prespecified historical
control median \(M_{\text{ctrl}}\):

\begin{itemize}
\tightlist
\item
  \(H_0\): true median PFS \(= M_{\text{ctrl}}\)
\item
  \(H_1\): true median PFS \(> M_{\text{ctrl}}\)
\end{itemize}

\subsubsection{A.2.2 Piecewise Exponential
Model}\label{a.2.2-piecewise-exponential-model}

Partition the time axis into \(K\) intervals with cutpoints
\(0 = \tau_0 < \tau_1 < \cdots < \tau_K\), and let \(\lambda_j\) denote
the constant hazard rate in interval \(j\). The likelihood contribution
from \(d_j\) events and \(Y_j\) total person-time in interval \(j\) is
\[
L(\lambda_j \mid d_j, Y_j) \propto \lambda_j^{d_j} \exp(-\lambda_j Y_j).
\] Aggregating across intervals: \[
L(\lambda_1, \ldots, \lambda_K \mid \text{data}) \propto \prod_{j=1}^{K} \lambda_j^{d_j} \exp(-\lambda_j Y_j).
\] The survival function at time \(t\) is \[
S(t) = \exp\!\left(-\sum_{j=1}^{K} \lambda_j \Delta_j(t)\right),
\] where \(\Delta_j(t) = \max[0, \min(t, \tau_j) - \tau_{j-1}]\) denotes
the exposure time in interval \(j\), with \(\tau_K\) set to \(\infty\)
in this sum so that the last interval is open-ended and its hazard
extends beyond the modeling horizon (Section A.2.5). The median PFS
\(\tilde{m}\) solves \(S(\tilde{m}) = 0.5\).

\subsubsection{A.2.3 Prior and Posterior
Specification}\label{a.2.3-prior-and-posterior-specification}

Independent Gamma priors, parameterized by shape and rate, are placed on
the interval hazards: \[
\lambda_j \sim \text{Gamma}(\psi, \psi), \quad j = 1, \ldots, K,
\] where the prior concentration \(\psi > 0\) yields prior mean 1 and
variance \(1/\psi\); smaller \(\psi\) produces more diffuse priors.
Conjugacy gives the closed-form posterior: \[
\lambda_j \mid \text{data} \sim \text{Gamma}(\psi + d_j,\; \psi + Y_j).
\] Posterior draws of \((\lambda_1, \ldots, \lambda_K)\) yield the
posterior distribution for \(S(t)\) and hence for \(\tilde{m}\). The
simulator draws each \(\lambda_j\) independently from this posterior,
using 5,000 posterior draws at each standalone single-arm analysis and
2,000 at each Stage 1 analysis of the seamless design (Supplementary
Appendix B.1), and estimates each posterior probability by the fraction
of draws satisfying the corresponding decision criterion.

\subsubsection{A.2.4 Stopping Rules}\label{a.2.4-stopping-rules}

At each interim analysis, provided the cumulative event count meets the
minimum threshold \(e_{\min}\), stop for futility if \[
\Pr(\tilde{m} \leq M_{\text{ctrl}} + \delta \mid \text{data}) \geq p_F.
\] Otherwise, the trial continues. Interim analyses do not stop for
efficacy. At the final analysis, declare efficacy if \[
\Pr(\tilde{m} \geq M_{\text{ctrl}} \mid \text{data}) \geq p_E.
\] Here \(p_E\) and \(p_F\) are the efficacy and futility posterior
probability thresholds, respectively, and \(\delta \geq 0\) is the
median-scale futility margin, which enters only the futility rule and is
calibrated with the other design parameters. In the reported runs,
interim futility monitoring continued after enrollment reached
\(N_{\max}\), until the final analysis (see the analysis timing below).

The futility rule is binding. The reported type I error assumes that
every futility stop is followed, and the BA designs share this
assumption.

\textbf{Analysis timing.} The simulator output
\texttt{Pr\_Reach\_Max\_N} is the probability of reaching the final
analysis (one minus the probability of an interim stop), not the
probability of enrolling \(N_{\max}\), because interim futility stopping
may occur after enrollment is complete.

Under the protocol, the final analysis is planned to occur when
\(N_{\max}\) is reached and every enrolled patient has at least 6 months
of follow-up or a PFS event, before the administrative calendar cutoff
\(T_{\text{study}}\) of 72 months. Interim futility analyses continue
after full enrollment until the final analysis.

The standalone simulator implements the final analysis at
\(T^* = \min(T_{\text{enroll}} + 6, T_{\text{study}})\) months, where
\(T_{\text{enroll}}\) is the calendar time of the last enrollment, with
futility analyses only before \(T^*\) and no enrollment after the
analysis dataset closes. The between-arm designs share the same
simulator implementation. The timing of analyses for the seamless design
is described separately in Supplementary Appendix A.4.4.

\subsubsection{A.2.5 Timing of Interim Analyses and Interval
Placement}\label{a.2.5-timing-of-interim-analyses-and-interval-placement}

In the standalone SA and BA designs, interim analyses are scheduled
every \(\Delta t\) months. The seamless design uses fixed 3-month
analyses (Section A.4.4). The \(K\) intervals are initialized as a
uniform grid over a fixed modeling horizon \(T_{\text{horizon}}\), which
is 24 months in the single-arm and between-arm simulator and 120 months
in the seamless simulator. Survival beyond \(T_{\text{horizon}}\) is
captured by extrapolating the final interval's constant hazard.

\textbf{Interval rebalancing.} In the standalone SA and BA simulator,
the cutpoints are rebalanced once per trial to quantiles of the observed
event times, at the first patient arrival during accrual at which 50
events have accrued in total across arms, and the last rebalanced
cutpoint is set to the 120-month per-patient follow-up limit. In
contrast, the EVOLVE protocol counts events in each arm at interim
analyses and rebalances at most once per arm. The two rules produce no
rebalancing in the reported single-arm designs because their enrollment
caps are below 50. They differ for the between-arm designs of Scenario
B. Under the protocol rebalancing rule a design with a per-arm cap below
50 never rebalances, whereas the simulator rebalances such a design once
50 events have accrued across both arms. Every between-arm operating
characteristic in this paper, including main-text Table 4, is computed
under the simulator's rule. The seamless simulator never rebalances.

\textbf{Follow-up beyond the modeling horizon.} Under the model of
Section A.2.2 the last interval is open-ended, so \(d_K\) counts the
events at or after \(\tau_{K-1}\) and \(Y_K\) is the person-time
accumulated after \(\tau_{K-1}\). No follow-up exceeds the 120-month
horizon of the seamless simulator. In the standalone simulator, before
rebalancing, an event occurring after \(T_{\text{horizon}}\) of
follow-up is counted in \(d_K\), whereas \(Y_K\) accumulates person-time
only up to \(T_{\text{horizon}}\). After rebalancing the last cutpoint
is the 120-month follow-up limit, and \(d_K\) and \(Y_K\) cover the same
period. The single-arm decisions do not depend on \(\lambda_K\), because
\(M_{\text{ctrl}}\) and \(M_{\text{ctrl}} + \delta\) lie in earlier
intervals. In the between-arm designs \(Y_K\) enters the posterior
distribution of the hazard ratio, and the truncation applies to analyses
conducted more than 24 months after the first enrollment and before
rebalancing, including the final analysis of a trial that is not
rebalanced. The reported between-arm operating characteristics are those
of this implemented rule.

\textbf{Accrual.} In the standalone single-arm and between-arm designs,
patients arrive as a Poisson process at 2 per month overall. Single-arm
designs enroll every arrival in the experimental arm, and the allocation
of between-arm arrivals is described in Section A.3.4.

\textbf{Timing of interim analyses.} During accrual the single-arm and
between-arm simulator conducts each interim analysis at the first
patient arrival on or after its scheduled time and uses the data at that
arrival, rather than analyzing on the scheduled date. The seamless
simulator analyzes exactly at multiples of 3 months. The reported
operating characteristics correspond to these simulated decision rules.
After enrollment ends, interim analyses occur every \(\Delta t\) months
from the last enrollment and only before the final analysis at \(T^*\),
as the protocol specifies.

The number of intervals \(K\) is itself a calibrated design parameter.
Integer-valued design parameters, including \(K\), \(N_{\max}\), and
\(e_{\min}\), are handled using the continuous relaxation described in
Section 3.3 of the main text.

\subsection{A.3 Between-Arm Comparative Design
(BA)}\label{a.3-between-arm-comparative-design-ba}

\subsubsection{A.3.1 Hypotheses}\label{a.3.1-hypotheses}

Two arms (experimental, \(a = 1\); control, \(a = 0\)) are compared via
the hazard ratio \(\text{HR} = \exp(\beta)\):

\begin{itemize}
\tightlist
\item
  \(H_0\): \(\text{HR} = 1\) (no difference)
\item
  \(H_1\): \(\text{HR} < 1\) (experimental arm superior)
\end{itemize}

\subsubsection{A.3.2 Proportional Hazards
Model}\label{a.3.2-proportional-hazards-model}

The piecewise exponential baseline hazard from Section A.2.2 is extended
with an arm indicator: \[
\lambda_j^{(a)} = \lambda_j^{(0)} \exp(\beta \cdot a),
\] where \(\lambda_j^{(0)}\) is the baseline (control) hazard in
interval \(j\) and \(\beta = \log(\text{HR})\). Under \(H_0\),
\(\beta = 0\); under \(H_1\), \(\beta < 0\).

The joint likelihood is \[
L(\boldsymbol{\lambda}^{(0)}, \beta \mid \text{data}) \propto \prod_{j=1}^{K} \prod_{a \in \{0,1\}} \bigl(\lambda_j^{(0)} e^{\beta a}\bigr)^{d_j^{(a)}} \exp\!\bigl(-\lambda_j^{(0)} e^{\beta a} Y_j^{(a)}\bigr),
\] where \(d_j^{(a)}\) and \(Y_j^{(a)}\) are the number of events and
the total person-time in interval \(j\) for arm \(a\).

\subsubsection{A.3.3 Prior Specification and Posterior
Inference}\label{a.3.3-prior-specification-and-posterior-inference}

\begin{itemize}
\tightlist
\item
  \textbf{Baseline hazards:}
  \(\lambda_j^{(0)} \sim \text{Gamma}(\psi, \psi)\),
  \(j = 1, \ldots, K\).
\item
  \textbf{Log hazard ratio:} \(\beta \sim N(0, 1)\), so the prior for
  the hazard ratio \(\exp(\beta)\) has median 1 (no effect) and central
  95\% interval \([0.14, 7.1]\), reflecting substantial prior
  uncertainty about the treatment effect.
\end{itemize}

Conditional on \(\beta\), the baseline hazards have conjugate Gamma
posteriors. The simulator integrates out these hazards analytically,
which gives the marginal posterior \[
\pi(\beta \mid \text{data}) \propto \exp\!\Bigl(-\frac{\beta^2}{2} + \beta \sum_{j=1}^{K} d_j^{(1)}\Bigr) \prod_{j=1}^{K} \bigl(\psi + Y_j^{(0)} + e^{\beta}\, Y_j^{(1)}\bigr)^{-(\psi + d_j^{(0)} + d_j^{(1)})},
\] and approximates it by a normal distribution centered at its mode,
with variance equal to the negative inverse of the second derivative of
the log posterior there (a Laplace approximation).

The mode is found by Newton-Raphson iteration started at the crude log
rate ratio. The standalone between-arm design estimates each posterior
probability from 800 draws of this normal approximation. Stage 2 of the
seamless design and the scoring step of its posterior predictive
simulation (Section A.4.3) use the closed-form normal tail probability
instead.

\subsubsection{A.3.4 Enrollment and Decision
Rules}\label{a.3.4-enrollment-and-decision-rules}

\textbf{Enrollment and randomization.} The maximum total sample size
\(N_{\max}\) is allocated equally between the two arms using
largest-remainder rounding, with the additional patient assigned to the
reference arm when \(N_{\max}\) is odd. Patients are randomized with
equal probability among arms that have not reached their enrollment
caps. If the reference arm reaches its cap first, subsequent patients
are assigned to the experimental arm. Enrollment ends when the
experimental arm reaches its cap, so the reference arm may enroll fewer
patients than its allocated maximum. Total enrollment cannot exceed
\(N_{\max}\).

At each interim analysis, provided each arm has accrued at least
\(e_{\min}\) events and has a median follow-up of at least 3 months,
stop for futility if \[
\Pr(\text{HR} \geq 1 - \delta_{\text{HR}} \mid \text{data}) \geq p_F.
\] Interim analyses do not stop for efficacy. At the final analysis,
declare efficacy if \[
\Pr(\text{HR} < 1 \mid \text{data}) \geq p_E.
\] Here \(\delta_{\text{HR}} \geq 0\) is the hazard-ratio futility
margin, with zero denoting no margin. The event requirement determines
eligibility for a decision at a scheduled interim analysis rather than
triggering an analysis. The minimum median follow-up requirement is an
additional condition in the simulator that is not specified in the
EVOLVE protocol.

The timing of interim analyses and interval placement follow Section
A.2.5, and the final-analysis timing follows Section A.2.4.

\subsubsection{A.3.5 Search Bounds}\label{a.3.5-search-bounds}

The between-arm searches of main-text Table 4 and Supplementary Appendix
D.4 used the bounds below. The median-scale margin \(\delta\) of
main-text Table 1 does not enter the between-arm decision rule. Although
included as a ninth coordinate during search, it does not affect the
between-arm operating characteristics (Supplementary Appendix D.6.3).
The three comparison optimizers in that appendix searched the same nine
coordinates, and the grids varied the eight calibrated parameters and
held the margin fixed. Every reported between-arm design (Supplementary
Table~\ref{tbl-headline-params}) lies inside these bounds. The seamless
search bounds are given in Supplementary Appendix E.1.

\begin{table}[H]
\centering
\caption*{Search bounds for the between-arm designs in Scenario B. Maximum sample size ($N_{\max}$) denotes total enrollment across both arms, and the minimum event requirement ($e_{\min}$) applies to each arm separately.}

\begin{tabular}{llc}
\toprule
Symbol & Parameter & Bounds\\
\midrule
$p_E$ & Posterior probability threshold for efficacy & $[0.95, 0.99]$\\
$p_F$ & Posterior probability threshold for futility & $[0.20, 0.80]$\\
$\delta_{HR}$ & Futility margin on the hazard ratio scale & $[0.00, 0.25]$\\
$e_{\min}$ & Minimum events per arm & $[5, 25]$\\
$\Delta t$ & Calendar time between scheduled interim analyses (months) & $[1.0, 16.0]$\\
\addlinespace
$N_{\max}$ & Maximum total sample size & $[80, 170]$\\
$\psi$ & Gamma prior concentration for interval-specific hazards & $[0.05, 0.50]$\\
$K$ & Number of piecewise exponential intervals & $[6, 16]$\\
\bottomrule
\end{tabular}
\end{table}

\subsection{A.4 Seamless Two-Stage Design
(SA--BA)}\label{sec-appendix-A4}

\subsubsection{A.4.1 Design Structure}\label{a.4.1-design-structure}

The seamless design proceeds in two stages. Patients are randomized 1:1
at enrollment. Data collected during Stage 1 are retained for the Stage
2 analysis if the trial converts to a between-arm comparison. In Stage
1, the experimental arm is screened against a historical control using
the SA survival model of Section A.2 and the Stage 1 decision rules
described below. In Stage 2, the experimental and reference arms are
compared using the BA model (Section A.3). Conversion to Stage 2
requires the experimental arm to satisfy the SA efficacy criterion and
subsequently meet a predictive probability threshold for success in the
randomized comparison (Section A.4.3). Both stages use the seamless
analysis timing of Section A.4.4 rather than the standalone SA schedule.

\subsubsection{A.4.2 Stage 1: Single-Arm
Screening}\label{a.4.2-stage-1-single-arm-screening}

During Stage 1 the experimental arm is screened against the historical
control using the SA efficacy and futility thresholds
(\(p_E^{\text{SA}}\), \(p_F^{\text{SA}}\)), maximum per-arm enrollment
\(N_{\max}^{\text{SA}}\), and minimum events \(e_{\min}^{\text{SA}}\).
The concurrently enrolled reference arm contributes data to the
predictive probability calculation and Stage 2 analysis but is not
itself screened against the historical control. The experimental arm
reaches one of three SA outcomes: efficacy (which triggers the
conversion decision of Section A.4.3), futility, or maximum enrollment.
If the experimental arm is declared futile during Stage 1, the trial
stops before the conversion decision.

\subsubsection{A.4.3 Conversion Rule}\label{a.4.3-conversion-rule}

\textbf{Single-arm efficacy criterion.} Stage 1 screens the experimental
arm against the historical control using the posterior probability that
its median PFS \(\tilde{m}\) exceeds
\(M_{\text{ctrl}}/c_{\text{HR}}^{\text{SA}}\)
(\texttt{compute\_p\_single\_arm} in \texttt{evolveTrial}). The
comparator parameter \(c_{\text{HR}}^{\text{SA}}\) is fixed at 1.0 for
the reported seamless designs, so the experimental arm is evaluated
against the historical-control median PFS of 6 months in Scenario B,
without a futility margin. At an analysis meeting the minimum event
requirement \(e_{\min}^{\text{SA}}\), the experimental arm is declared
efficacious if \[
\Pr(\tilde{m} > M_{\text{ctrl}} \mid \text{data}) \geq p_E^{\text{SA}}.
\] Crossing the SA efficacy threshold triggers the conversion decision
described below.

The companion SA futility threshold \(p_F^{\text{SA}}\) stops the trial
when the same posterior probability falls below \(p_F^{\text{SA}}\)
(Section A.4.2) and is not part of the conversion decision. Crossing SA
efficacy does not by itself convert the trial.

\textbf{Timing of the conversion decision.} The conversion decision is
made once, at the next scheduled 3-month analysis after the SA efficacy
criterion is met, using the data then available. A trial that does not
convert has therefore enrolled up to 3 more patients per arm by that
analysis.

\textbf{Posterior predictive simulation.} At that analysis, the trial
estimates the predictive probability of success \(\text{PP}\) at a
projected final between-arm analysis by Monte Carlo simulation
conditional on the observed data, which are held fixed, so that patients
of either arm who are event-free at that analysis remain censored there
in every replicate. For each posterior predictive replicate, the
per-interval hazards of each arm are drawn from that arm's current Gamma
posterior, and the patients that remain per arm up to the between-arm
cap
\(N_{\max}^{\text{BA}} = N_{\max}^{\text{SA}} + \lfloor n_{\text{add}}^{\text{BA}} \rfloor\)
(the cap minus the experimental arm's enrollment at that analysis) are
simulated, where \(n_{\text{add}}^{\text{BA}}\) is the Stage 2 increment
in the per-arm enrollment cap (Section A.4.4).

\textbf{Calculation of predictive probability.} Each posterior
predictive replicate scores the would-be final Stage 2 efficacy decision
with the closed-form Laplace posterior that the Stage 2 analysis uses
(Section A.3.3). Let \(\mathcal{D}_r\) denote the observed data combined
with the simulated future data of replicate \(r\), and let
\(I_r = \mathbb{1}\{\Pr(\text{HR} < 1 \mid \mathcal{D}_r) \geq p_E^{\text{BA}}\}\)
indicate that the projected final analysis of replicate \(r\) declares
efficacy, where \(p_E^{\text{BA}}\) is the between-arm efficacy
threshold. After \(n\) replicates, \(\text{PP}\) is estimated by
\(\widehat{\mathrm{PP}}_n = n^{-1}\sum_{r=1}^{n} I_r\). The futility
margin \(\delta_{\text{HR}}\) does not enter the predictive calculation.
The calculation uses up to 1,000 posterior predictive replicates, drawn
as 500 antithetic pairs. Within a pair, the interval hazards of each arm
are obtained from the uniform random numbers \(u\) and \(1-u\) through
the inverse Gamma distribution function, whereas the entry and event
times of the future patients are drawn independently for each replicate.
After 100 replicates, and after every further 50, the calculation stops
early if \(\widehat{\mathrm{PP}}_n - 2s_n > p_{\text{go}}\) or
\(\widehat{\mathrm{PP}}_n + 2s_n < p_{\text{nogo}}\), where
\(p_{\text{go}}\) and \(p_{\text{nogo}}\) are the two thresholds of the
conversion decision rule below and
\(s_n = \{\widehat{\mathrm{PP}}_n(1-\widehat{\mathrm{PP}}_n)/n\}^{1/2}\)
is the binomial standard error that would apply to \(n\) independent
replicates. This is a Monte Carlo stopping heuristic rather than a
confidence statement, because \(s_n\) ignores the dependence within
antithetic pairs, the conditions are checked repeatedly, and \(s_n = 0\)
when \(\widehat{\mathrm{PP}}_n\) is 0 or 1. With 1,000 independent
replicates the binomial standard error would be at most 0.016. The Monte
Carlo error of the predictive probability, including its early stopping,
is part of the simulated conversion rule, so the operating
characteristics in Supplementary Appendix E, estimated over the
simulated trials, include its effect.

\textbf{Predictive simulation assumptions.} The predictive simulation
accrues future simulated patients at 2 per month in each arm. This rate
applies only to the predictive simulation. The trial itself enrolls 6
patients per 3-month window split equally between the arms, that is 2
per month in total and 1 per month in each arm (Section A.4.4). The
predictive simulation scores a single projected final analysis at the
end of its accrual plus 120 months, with no 72-month cutoff, so its
timing differs from the Stage 2 analyses of Section A.4.4. Each future
simulated patient is therefore followed to an event or to 120 months,
whatever the accrual rate, and has longer potential follow-up at the
projected final analysis than trial patients would. The predictive
simulation therefore provides an approximate predictive probability of
success that serves as an input to the conversion decision. BATON
calibrates the corresponding decision thresholds using operating
characteristics estimated under the complete simulated trial pathway.

\textbf{Conversion decision rule.} The conversion decision compares
\(\widehat{\mathrm{PP}}\), the estimate \(\widehat{\mathrm{PP}}_n\) at
the last completed replicate, against two thresholds, with
\(p_{\text{nogo}} < p_{\text{go}}\) ensured by their search bounds
(Supplementary Appendix E.1): \[
\text{Decision} =
\begin{cases}
\text{GO (convert to Stage 2)} & \text{if } \widehat{\mathrm{PP}} \geq p_{\text{go}}, \\
\text{NO-GO (stop)} & \text{if } \widehat{\mathrm{PP}} < p_{\text{nogo}}, \\
\text{AMBIGUOUS (stop)} & \text{if } p_{\text{nogo}} \leq \widehat{\mathrm{PP}} < p_{\text{go}}.
\end{cases}
\] In the intervening ambiguous band the trial stops, defaulting to
no-go. Neither NO-GO nor AMBIGUOUS implies a lack of efficacy, because a
trial stopping under either outcome after SA efficacy declares efficacy
against the historical control through route R2 (Section A.4.5).
Conversion is triggered by the experimental arm meeting the SA efficacy
criterion and is determined by the predictive probability of success in
the subsequent randomized comparison. The reference arm is not
independently screened against the historical control. Conversion, the
event written \(\text{convert}\) below, therefore occurs when
\(\widehat{\mathrm{PP}} \geq p_{\text{go}}\) at the conversion decision.
Because NO-GO and AMBIGUOUS lead to the same trial outcome,
\(p_{\text{nogo}}\) affects the operating characteristics only through
the early stopping of the predictive calculation.

\subsubsection{A.4.4 Stage 2: Between-Arm
Comparison}\label{a.4.4-stage-2-between-arm-comparison}

Upon conversion, enrollment continues into Stage 2 up to an absolute
per-arm cap of \(N_{\max}^{\text{BA}}\) patients counting both stages.
The parameter \(n_{\text{add}}^{\text{BA}}\) specifies the increment in
the per-arm enrollment cap from Stage 1 to Stage 2, so that
\(N_{\max}^{\text{BA}} = N_{\max}^{\text{SA}} + \lfloor n_{\text{add}}^{\text{BA}} \rfloor\).
Because conversion can occur before Stage 1 enrollment reaches
\(N_{\max}^{\text{SA}}\), the actual enrollment after conversion can
exceed this increment. The BA model of Section A.3 is fit to data from
both stages.

Every seamless design in this paper was produced by the seamless
simulator. In it, every analysis of either stage occurs at a look every
3 months (a simulator setting, not a calibrated parameter) and uses the
data at that look. Enrollment is deterministic, 6 patients per 3-month
window split 3 and 3 between the arms (2 per month in total and 1 per
month in each arm), with entry times uniform within the window. An
analysis is a between-arm decision look once the two arms together have
accrued at least \(2\,e_{\min}^{\text{BA}}\) events, where
\(e_{\min}^{\text{BA}}\) is the between-arm event parameter (a pooled
gate, unlike the per-arm gate of the standalone between-arm design in
Section A.3.4). At each decision look the trial stops for efficacy if
\(\Pr(\text{HR} < 1 \mid \text{data}) \geq p_E^{\text{BA}}\), otherwise
it stops for futility if
\(\Pr(\text{HR} \geq 1 - \delta_{\text{HR}} \mid \text{data}) \geq p_F^{\text{BA}}\),
and otherwise it continues, where \(p_F^{\text{BA}}\) is the between-arm
futility threshold. The look at which enrollment reaches
\(N_{\max}^{\text{BA}}\) is the last analysis, and if the pooled event
gate is not met there the trial stops without a between-arm decision.
Stage 1 ends in the same way at the look that reaches
\(N_{\max}^{\text{SA}}\) without an SA decision. There is no separate
final analysis and no follow-up after enrollment ends, so the last
analysis falls 0 to 3 months after the last enrollment, and the
standalone final-analysis timing of Section A.2.4 is not implemented.
Because enrollment stops at the 72-month calendar cutoff, a seamless
trial can enroll at most 144 patients in total. Because the futility
check is reached only after the efficacy check fails,
\(\Pr(\text{HR} \geq 1 - \delta_{\text{HR}} \mid \text{data}) \geq \Pr(\text{HR} \geq 1 \mid \text{data}) > 1 - p_E^{\text{BA}}\)
at that point for a nonnegative margin, so whenever
\(p_E^{\text{BA}} + p_F^{\text{BA}} \leq 1\) the first between-arm
decision look always stops the trial, and \(p_F^{\text{BA}}\) and
\(\delta_{\text{HR}}\) affect no decision. This condition holds for all
four reported seamless designs, as discussed in Supplementary Appendix
E.3.

\subsubsection{A.4.5 Operating Characteristic
Definitions}\label{a.4.5-operating-characteristic-definitions}

Because Stage 2 is conditional on Stage 1 outcomes, operating
characteristics are defined unconditionally over the entire trial
pathway. A seamless trial declares efficacy via either of two terminal
routes:

\begin{itemize}
\tightlist
\item
  \textbf{Route R1 (randomized Stage 2 confirmation):} the experimental
  arm crosses SA efficacy, the conversion gate returns GO
  (\(\widehat{\mathrm{PP}} \geq p_{\text{go}}\)), and the between-arm
  Stage 2 comparison declares efficacy.
\item
  \textbf{Route R2 (Stage 1 declaration without conversion):} the
  experimental arm crosses SA efficacy and the conversion gate returns
  NO-GO (\(\widehat{\mathrm{PP}} < p_{\text{nogo}}\)) or AMBIGUOUS
  (\(p_{\text{nogo}} \leq \widehat{\mathrm{PP}} < p_{\text{go}}\)). The
  trial stops at Stage 1 and declares efficacy on the basis of the Stage
  1 SA-efficacy posterior alone; under the simulated rule this outcome
  counts as efficacy without randomized confirmation, and its evidential
  weight differs from that of a randomized Stage 2 comparison.
\end{itemize}

Power and type I error decompose across the two efficacy routes:

\begin{itemize}
\tightlist
\item
  \textbf{Power:}
  \(\Pr(\text{efficacy declared} \mid H_1) = \Pr(\text{R1} \mid H_1) + \Pr(\text{R2} \mid H_1)\).
\item
  \textbf{Type I error:}
  \(\Pr(\text{efficacy declared} \mid H_0) = \Pr(\text{R1} \mid H_0) + \Pr(\text{R2} \mid H_0)\).
\end{itemize}

Expected sample size across both arms is given by \[
E[N] = E[N_{\text{SA}}] + \Pr(\text{convert})\, E[N_{\text{BA}} \mid \text{convert}],
\] where \(N\) is the total across both arms, \(N_{\text{SA}}\) is the
enrollment up to the conversion decision (or the end of a trial that
does not convert), and \(N_{\text{BA}}\) is the additional enrollment
after conversion, so that Stage 1 patients are not counted twice.

The probabilities of these two routes can be expressed in terms of their
constituent decision events, with
\(\Pr(\text{R1}) = \Pr(\text{convert}) \times \Pr(\text{BA efficacy} \mid \text{convert})\)
and \(\Pr(\text{R2}) = \Pr(\text{SA efficacy}) - \Pr(\text{convert})\).
\(\Pr(\text{convert})\) is the probability of advancing to the
randomized between-arm comparison. It is constrained from below under
\(H_1\) to promote randomized evaluation of effective treatments and
from above under \(H_0\) to limit advancement of ineffective treatments.
Conversion does not guarantee a between-arm decision or confirmation of
efficacy, because a converted trial can stop for futility or reach its
enrollment cap without an eligible between-arm decision (Section A.4.4).

\textbf{Between-arm type I error.} The simulator additionally reports
the between-arm type I error (software identifier
\texttt{type1\_between}), the \emph{unconditional} rate of a between-arm
efficacy declaration in a separate simulation in which both arms have
the same median PFS, 1.25 times the historical control median (7.5
months in Scenario B), so that \(\text{HR} = 1\) while both arms beat
the historical control. Non-converting replicates contribute zero, so it
equals \(\Pr(\text{convert} \cap \text{BA efficacy})\) under that
scenario. BATON constrains it to at most 0.10 as a check on the
between-arm decision rule (Supplementary Appendix B.1), but it is
distinct from the overall trial type I error and does not represent the
conditional type I error among trials that convert. Because the
experimental-arm median exceeds the historical-control median in this
scenario, the probability of crossing SA efficacy can be higher than
under the global null. Consequently, the between-arm type I error can
exceed \(\Pr(\text{convert} \mid H_0)\). It is estimated with the same
replication count \(R\) as the null and alternative scenarios at each
stage (\(R_{\text{low}}\) during search and \(R_{\text{high}}\) per seed
in the validation gate and verification), with the binomial variance of
a proportion estimated from \(R\) simulated trials. The trial's reported
type I error is the unconditional two-route quantity above, estimated
directly under the global null. We do not report the conditional rate
\(\Pr(\text{BA efficacy} \mid \text{convert}, H_0)\). Such a rate would
characterize the selected subset of trials that convert and would
require retaining the corresponding trial-level conversion and efficacy
outcomes.

Every seamless result (Supplementary Appendix E) uses this unconditional
decomposition. BATON calibrates designs subject to the unconditional
type I error constraint \(\leq 0.10\) and the unconditional power
constraint \(\geq 0.80\) across both routes jointly. Three auxiliary
calibration constraints apply (Supplementary Appendix B.1). The
between-arm type I error defined above is at most 0.10, and two
constraints bound conversion. The ceiling
\(\Pr(\text{convert} \mid H_0) \leq 0.10\) limits advancement of
ineffective treatments to the randomized comparison, and the floor
\(\Pr(\text{convert} \mid H_1) \geq 0.50\) promotes randomized
between-arm evaluation of effective treatments. Conversion is not itself
randomized confirmation of efficacy (Section A.4.4).

\subsubsection{A.4.6 Joint Parameter
Space}\label{a.4.6-joint-parameter-space}

The seamless design has 13 design parameters spanning both stages.
Supplementary Appendix E.1 provides the design parameters and their
search bounds. As described in Section A.4.4, two between-arm decision
parameters affect no decision in the four reported seamless designs.
Because \(p_F^{\text{BA}}\) and \(\delta_{\text{HR}}\) affect no
decision when \(p_E^{\text{BA}} + p_F^{\text{BA}} \leq 1\), at most 11
design parameters affected decisions in these designs.

The design vector \(\boldsymbol{\theta}\) comprises the 13 parameters of
Supplementary Appendix E.1 and is jointly calibrated subject to the five
statistical constraints defined in Section A.4.5. The sample-size
criteria apply to total expected sample size across both arms and the
maximum total sample size \(2N_{\max}^{\text{BA}}\). The objective
functions used for the reported seamless designs are described in
Supplementary Appendices C.2 and E.2.

\section{Supplementary Appendix B: Trial and Simulation
Specifications}\label{supplementary-appendix-b-trial-and-simulation-specifications}

\subsection{B.1 Statistical Requirements and Fixed Trial
Parameters}\label{b.1-statistical-requirements-and-fixed-trial-parameters}

\subsubsection{Operating-Characteristic
Targets}\label{operating-characteristic-targets}

The constraints and optimization criteria summarized in Section 2.2 of
the main text are listed in full below. Type I error and power are
constraints that the calibrated design must satisfy. \(N_{\max}\),
\(E_0[N]\), and \(E_1[N]\) are components of the objective function
defining the different sample-size criteria (Section 3.2 of the main
text).

\setcounter{table}{0}
\renewcommand{\arraystretch}{1.3}

\begin{longtable}[]{@{}
  >{\raggedright\arraybackslash}p{(\linewidth - 6\tabcolsep) * \real{0.1600}}
  >{\raggedright\arraybackslash}p{(\linewidth - 6\tabcolsep) * \real{0.2000}}
  >{\raggedright\arraybackslash}p{(\linewidth - 6\tabcolsep) * \real{0.1000}}
  >{\raggedright\arraybackslash}p{(\linewidth - 6\tabcolsep) * \real{0.5400}}@{}}
\caption{EVOLVE trial calibration constraints and objective-function
components.}\label{tbl-calibration-targets-supp}\tabularnewline
\toprule\noalign{}
\begin{minipage}[b]{\linewidth}\raggedright
Quantity
\end{minipage} & \begin{minipage}[b]{\linewidth}\raggedright
Target or role
\end{minipage} & \begin{minipage}[b]{\linewidth}\raggedright
Applies to
\end{minipage} & \begin{minipage}[b]{\linewidth}\raggedright
Interpretation
\end{minipage} \\
\midrule\noalign{}
\endfirsthead
\toprule\noalign{}
\begin{minipage}[b]{\linewidth}\raggedright
Quantity
\end{minipage} & \begin{minipage}[b]{\linewidth}\raggedright
Target or role
\end{minipage} & \begin{minipage}[b]{\linewidth}\raggedright
Applies to
\end{minipage} & \begin{minipage}[b]{\linewidth}\raggedright
Interpretation
\end{minipage} \\
\midrule\noalign{}
\endhead
\bottomrule\noalign{}
\endlastfoot
Type I error & \(\leq 0.10\) & All & Control false efficacy
declarations \\
Power & \(\geq 0.80\) & All & Detect clinically meaningful PFS
improvement \\
\(N_{\max}\) & Objective component & All & Maximum enrollment the trial
must accommodate \\
\(E_0[N]\) & Objective component & All & Expected sample size under the
null hypothesis \\
\(E_1[N]\) & Objective component & All & Expected sample size under the
targeted alternative hypothesis \\
BA Type I error & \(\leq 0.10\) & Seamless & Limit the unconditional
probability of between-arm efficacy declarations under the additional
null scenario (Supplementary Appendix A.4.5) \\
\(\Pr(\text{convert} \mid H_1)\) & \(\geq 0.50\) & Seamless & Promote
randomized evaluation of effective treatments \\
\(\Pr(\text{convert} \mid H_0)\) & \(\leq 0.10\) & Seamless & Limit
advancement of ineffective treatments \\
\end{longtable}

\subsubsection{Fixed Trial Parameters}\label{fixed-trial-parameters}

Main-text Table 1 lists the eight parameters that BATON calibrates for
single-arm designs. The remaining trial and simulation parameters,
below, are fixed in the reported calibrations and set in the project
configuration file (\texttt{globals.yml}). Settings that differ between
the standalone SA and BA designs and the seamless SA--BA design are
identified in the table.

\begin{longtable}[]{@{}
  >{\raggedright\arraybackslash}p{(\linewidth - 4\tabcolsep) * \real{0.1600}}
  >{\raggedright\arraybackslash}p{(\linewidth - 4\tabcolsep) * \real{0.3400}}
  >{\raggedright\arraybackslash}p{(\linewidth - 4\tabcolsep) * \real{0.5000}}@{}}
\caption{Fixed trial and simulation parameters for the reported
calibration problems. Application-specific settings are identified where
they differ.}\label{tbl-fixed-params-supp}\tabularnewline
\toprule\noalign{}
\begin{minipage}[b]{\linewidth}\raggedright
Parameter
\end{minipage} & \begin{minipage}[b]{\linewidth}\raggedright
Value
\end{minipage} & \begin{minipage}[b]{\linewidth}\raggedright
Description
\end{minipage} \\
\midrule\noalign{}
\endfirsthead
\toprule\noalign{}
\begin{minipage}[b]{\linewidth}\raggedright
Parameter
\end{minipage} & \begin{minipage}[b]{\linewidth}\raggedright
Value
\end{minipage} & \begin{minipage}[b]{\linewidth}\raggedright
Description
\end{minipage} \\
\midrule\noalign{}
\endhead
\bottomrule\noalign{}
\endlastfoot
\(\kappa\) & 1.3 & Weibull shape parameter \\
\(M_{\text{ctrl}}\) & 3.8 mo (Scenario A), 6.0 mo (Scenario B) &
Historical control median PFS, equal to the null median \(m_0\) of
main-text Section 2.3 \\
\(m_1\) & 9.0 mo (both scenarios) & Target alternative median PFS \\
Accrual rate & 2 patients/month (overall) & Overall enrollment rate.
Design-specific accrual in Supplementary Appendices A.2.5, A.3.4 and
A.4.4 \\
\(\rho\) & 0.5 & Between-arm allocation proportion. Allocation
procedures in Supplementary Appendices A.3.4 (randomized) and A.4.4
(deterministic) \\
Random dropout & None & Not simulated \\
\(T_{\text{fu}}\) & 120 mo & Maximum per-patient follow-up
(Supplementary Table~\ref{tbl-input-sources-supp}) \\
\(T_{\text{study}}\) & 72 mo & Administrative calendar cutoff \\
\(T_{\text{horizon}}\) & 24 mo (standalone), 120 mo (seamless) & Initial
piecewise-exponential modeling horizon (Supplementary Appendix A.2.5) \\
Posterior computation & 5,000 draws (single-arm), 800 draws
(between-arm), 2,000 draws (seamless Stage 1), closed-form normal tail
probability (seamless Stage 2) & Design-specific posterior probability
calculations (Supplementary Appendices A.2.3 and A.3.3) \\
Rebalancing threshold & 50 events & Pooled event threshold for interval
rebalancing in standalone designs (Supplementary Appendix A.2.5) \\
\end{longtable}

The model has no random dropout, and all trial simulations draw Weibull
event times with shape \(\kappa = 1.3\) and the stated medians.

\textbf{Source of each input.} We distinguish protocol commitments,
investigator-specified assumptions, and modeling choices. We have not
systematically evaluated the sensitivity of the reported operating
characteristics to departures from these assumptions.

\begin{longtable}[]{@{}
  >{\raggedright\arraybackslash}p{(\linewidth - 6\tabcolsep) * \real{0.1600}}
  >{\raggedright\arraybackslash}p{(\linewidth - 6\tabcolsep) * \real{0.2100}}
  >{\raggedright\arraybackslash}p{(\linewidth - 6\tabcolsep) * \real{0.2200}}
  >{\raggedright\arraybackslash}p{(\linewidth - 6\tabcolsep) * \real{0.4100}}@{}}
\caption{Source and class of each input (protocol commitment,
investigator-specified assumption, or modeling
choice).}\label{tbl-input-sources-supp}\tabularnewline
\toprule\noalign{}
\begin{minipage}[b]{\linewidth}\raggedright
Input
\end{minipage} & \begin{minipage}[b]{\linewidth}\raggedright
Value
\end{minipage} & \begin{minipage}[b]{\linewidth}\raggedright
Class
\end{minipage} & \begin{minipage}[b]{\linewidth}\raggedright
Source or status
\end{minipage} \\
\midrule\noalign{}
\endfirsthead
\toprule\noalign{}
\begin{minipage}[b]{\linewidth}\raggedright
Input
\end{minipage} & \begin{minipage}[b]{\linewidth}\raggedright
Value
\end{minipage} & \begin{minipage}[b]{\linewidth}\raggedright
Class
\end{minipage} & \begin{minipage}[b]{\linewidth}\raggedright
Source or status
\end{minipage} \\
\midrule\noalign{}
\endhead
\bottomrule\noalign{}
\endlastfoot
Type I error cap, power floor & 0.10, 0.80 & Protocol commitment &
EVOLVE subprotocol operating-characteristic targets \\
Scenario B medians & 6.0 and 9.0 mo & Protocol commitment (values) &
EVOLVE subprotocol ER+ medians, used for a representative between-arm
comparison \\
Accrual rate & 2 patients/month & Protocol-specified planning assumption
& EVOLVE subprotocol planning assumption \\
Scenario A medians & 3.8 and 9.0 mo & Investigator-specified assumption
& Investigator-specified TNBC scenario. Differs from the subprotocol
medians of 3 and 6 mo \\
Weibull shape \(\kappa\) & 1.3 & Protocol-based modeling assumption &
The protocol specifies a Weibull model with shape estimated from prior
data. Its illustrative simulations use 1.3 \\
Interim stopping & Futility only (standalone SA and BA) & Modeling
choice & The protocol permits interim efficacy stopping. The reported
standalone designs use futility-only monitoring (Section 2.1) \\
Final analysis & \(\min(T_{\text{enroll}} + 6, 72)\) mo & Protocol-based
simulation rule & Protocol rule and its implementation in Supplementary
Appendix A.2.4. Seamless timing in Supplementary Appendix A.4.4 \\
Maximum follow-up \(T_{\text{fu}}\) & 120 mo & Simulation setting &
Nonbinding for observed follow-up, since no analysis occurs after 72
months. Used in interval placement and posterior predictive simulation
(Supplementary Appendices A.2.5 and A.4.3). The subprotocol gives 24 mo
(ER+) and 12 mo (TNBC) \\
Search bounds (\(\delta\), \(\delta_{HR}\), \(e_{\min}\), \(N_{\max}\))
& main-text Table 1 for single-arm searches and Supplementary Appendix
A.3.5 for between-arm searches, except \(e_{\min} \geq 8\) for the
single-arm Minimax search & Modeling choice & Set for search coverage,
not elicited clinically. The Minimax \(e_{\min}\) floor is the only
criterion-dependent bound and excludes the Scenario A Admissible design
(\(e_{\min} = 4\)) (Supplementary Appendix D.4) \\
\end{longtable}

Between-arm designs use the same data-generating model with arm-specific
median PFS values and are analyzed using the proportional hazards model
of Supplementary Appendix A.3. Seamless designs share the
data-generating model, overall accrual rate, and calendar cutoff.
Design-specific analysis models and decision rules are described in
Supplementary Appendix A.

\setcounter{table}{3}
\renewcommand{\arraystretch}{1}

\section{Supplementary Appendix C: Surrogate Modeling and
Optimization}\label{supplementary-appendix-c-surrogate-modeling-and-optimization}

\subsection{C.1 Gaussian Process
Specification}\label{c.1-gaussian-process-specification}

We fit independent Gaussian process (GP) surrogates to the objective and
to each operating characteristic that enters a constraint. For
single-arm and between-arm designs, these comprise the weighted
sample-size objective, power, and type I error. Seamless designs add the
between-arm type I error and conversion constraints described in
Supplementary Appendix B.1. The objective functions used in the reported
calibrations are described in Supplementary Appendix C.2. All GP
surrogates were fitted using DiceKriging (Roustant, Ginsbourger, and
Deville 2012). Let \(k\) index the modeled quantities, namely the
objective and the operating characteristics that enter the constraints,
and let \(i\) index the evaluated designs, with \(R_i\) the replication
count per calibration scenario used to evaluate
\(\boldsymbol{\theta}_i\) (main-text Section 3.1). For a constraint on
\(\Psi_m\),
\(y_k(\boldsymbol{\theta}_i) = \widehat{\Psi}_m(\boldsymbol{\theta}_i; R_i)\).
For each modeled quantity \(k\) and each evaluated design
\(\boldsymbol{\theta}_i\) in the accumulated evaluations
\(\mathcal{D}_t\) (main-text Section 3.3), the observed Monte Carlo
estimate \(y_k(\boldsymbol{\theta}_i)\), a component of
\(\widehat{\Psi}(\boldsymbol{\theta}_i; R_i)\) or the objective computed
from it, is modeled as

\[
y_k(\boldsymbol{\theta}_i) = f_k(\boldsymbol{\theta}_i) + \varepsilon_{ki}, \quad \varepsilon_{ki} \sim \mathcal{N}(0, s_{ki}^2),
\]

where \(f_k(\boldsymbol{\theta}_i)\) is the latent value of the
quantity, namely the objective or an operating characteristic
\(\Psi_m(\boldsymbol{\theta}_i)\) defining a constraint \(c_j\), and
\(f_k\) has a GP prior with a constant mean and the covariance kernel
below. The noise variance \(s^2_{ki}\) is supplied to the GP fit and is
not estimated by it. Its value depends on the modeled quantity, as
described next.

\subsubsection{Observation-Noise Model}\label{observation-noise-model}

For the EVOLVE designs, the error \(\varepsilon_{ki}\) in a surrogate of
an operating characteristic \(\Psi_m\) is the Monte Carlo estimation
error \(\varepsilon_m(\boldsymbol{\theta}_i; R_i)\) of main-text Section
3.1, and \(s_{ki}^2\) takes the place of its variance
\(\tau_m^2(\boldsymbol{\theta}_i)/R_i\) (main-text Section 3.3). The
Gaussian form of the noise model is an approximation. Each estimate is
an average over \(R_i\) independent simulated trials (Supplementary
Appendix C.4), so an estimated probability is a binomial proportion, and
the central limit theorem motivates the Gaussian approximation at the
replication counts used during search. The Gaussian noise model is used
only in the surrogates that guide the search. Candidate selection uses
the Monte Carlo estimates directly, and certification uses exact
Clopper--Pearson confidence limits (Supplementary Appendix C.3).

For the probability-valued constraints (power and type I error, and the
between-arm type I error of the seamless designs), the noise variance is
the binomial Monte Carlo variance of the simulated estimate, bounded
below by \(10^{-6}\), that is,
\(s^2_{ki} = \max\{\widehat{\tau}^2_m(\boldsymbol{\theta}_i)/R_i,\ 10^{-6}\}\)
with
\(\widehat{\tau}^2_m(\boldsymbol{\theta}_i) = \widehat{\Psi}_m(\boldsymbol{\theta}_i; R_i)\{1 - \widehat{\Psi}_m(\boldsymbol{\theta}_i; R_i)\}\),
where \(\widehat{\Psi}_m(\boldsymbol{\theta}_i; R_i)\) is the estimated
probability. For the single-arm and between-arm designs, the objective
GP uses a fixed numerical nugget of \(10^{-6}\)
(\texttt{DiceKriging::km} with the nugget not estimated). This value is
small relative to the Monte Carlo variation of the objective estimates,
so the objective GP effectively interpolates noisy evaluations, and for
these designs the search accounts for Monte Carlo noise in the
constraints but not in the objective. In the seamless searches, the
Gaussian processes for the expected-sample-size objectives used a
constant variance of \(10^{-4}\) for the 300 initial evaluations and
estimated Monte Carlo variances for evaluations made during the search.
The Minimax objective used the constant \(10^{-4}\) throughout. The
conversion-probability constraints used binomial variances for the
initial evaluations and the smallest of those variances for evaluations
made during the search. No separate GP was fitted to the noise variance,
and the noise was not estimated jointly with the mean. BATON 0.4.0 also
includes a heteroskedastic option (Binois, Gramacy, and Ludkovski 2018),
activated when the search history contains repeated evaluations of the
same design with supplied variances. It was not used in the reported
calibrations, because no search history contained a repeated design.
Higher-replication selection and independent verification re-evaluate
designs, but those evaluations do not update the search surrogates.

\subsubsection{Kernel Specification}\label{kernel-specification}

We use the Matérn-5/2 kernel, the default in DiceKriging and BATON,
which allows less smooth functions than the squared-exponential kernel
and uses dimension-specific lengthscales to accommodate differences in
how the modeled quantity varies across design parameters. Supplementary
Appendix D.3 assesses sensitivity to this choice. As implemented in
\texttt{DiceKriging}, the multivariate kernel over the \(d\) design
coordinates \(\boldsymbol{\theta} = (\theta_1, \ldots, \theta_d)\) is
constructed as the \textbf{product of univariate Matérn-5/2 kernels},
one per input dimension:

\[
k(\boldsymbol{\theta}, \boldsymbol{\theta}') = \sigma_f^2 \prod_{h=1}^{d} k_{M_{5/2}}(\theta_h,\, \theta_h';\, \ell_h)
\]

where \(\sigma_f^2\) is the process (signal) variance and the univariate
kernel for dimension \(h\) is

\[
k_{M_{5/2}}(\theta_h, \theta_h';\, \ell_h) = \left(1 + \frac{\sqrt{5}\,|\theta_h - \theta_h'|}{\ell_h} + \frac{5(\theta_h - \theta_h')^2}{3\ell_h^2}\right) \exp\!\left(-\frac{\sqrt{5}\,|\theta_h - \theta_h'|}{\ell_h}\right)
\]

and \(\ell_h > 0\) is the lengthscale for dimension \(h\). This product
form differs from a Matérn-5/2 kernel evaluated on a single scaled
Euclidean distance with dimension-specific lengthscales. The two
constructions coincide for the squared-exponential kernel but differ for
the Matérn kernel.

\subsubsection{Hyperparameter
Estimation}\label{hyperparameter-estimation}

Hyperparameters
\(\boldsymbol{\phi} = \{\sigma_{f}^{2}, \ell_{1},\ldots,\ell_{d}\}\) and
the constant mean are estimated by maximum likelihood in
\texttt{DiceKriging::km}, with the observation-noise variances held
fixed as above. The estimation uses the default initialization and
optimization settings of the package rather than EVOLVE-specific tuning.
The surrogates are refitted at every search iteration using the
accumulated evaluations \(\mathcal{D}_t\) (Algorithm S1, Supplementary
Appendix C.4). Supplementary Appendix D.3 compares the default
lengthscale initialization with initialization from the preceding fit.

\subsection{C.2 Sample-Size Criteria and Acquisition
Functions}\label{c.2-sample-size-criteria-and-acquisition-functions}

\subsubsection{Weighted Sample-Size
Objective}\label{weighted-sample-size-objective}

Following Mander et al. (2012) (main-text Section 3.2), the weighted
sample-size objective is
\(L = w_N \cdot N_{\max} + (1 - w_N)(w_0 \cdot E_0[N] + w_1 \cdot E_1[N])\),
with \(w_0 + w_1 = 1\) whenever \(w_N < 1\). Under the theoretical
Minimax criterion (\(w_N = 1\)), the expected-sample-size term is
absent, and \(w_0\) and \(w_1\) play no role.

\subsubsection{Implemented Objective
Functions}\label{implemented-objective-functions}

\textbf{Single-arm and between-arm designs.} The searches did not
minimize \(L\) directly. Our evaluator returns the normalized objective
\[
\tilde{L}(\boldsymbol{\theta}) = (1 - w_N)\,\frac{\bar{E}(\boldsymbol{\theta}) - E_{\text{lo}}}{E_{\text{hi}} - E_{\text{lo}}} + w_N\,\frac{N_{\max}(\boldsymbol{\theta}) - N_{\text{lo}}}{N_{\text{hi}} - N_{\text{lo}}}, \qquad \bar{E}(\boldsymbol{\theta}) = w_0 E_0[N(\boldsymbol{\theta})] + w_1 E_1[N(\boldsymbol{\theta})],
\] with each ratio clipped to \([0, 1]\), after the restriction of
\(w_N\) described under Numerical Regularization below. Here
\([N_{\text{lo}}, N_{\text{hi}}]\) are the search bounds on
\(N_{\max}\), which denotes per-arm maximum enrollment for SA designs
and total maximum enrollment for BA designs, and
\([E_{\text{lo}}, E_{\text{hi}}] = [0.3\,N_{\text{lo}},\ 0.8\,N_{\text{hi}}]\)
is a fixed rule of the evaluator. BATON minimized the implemented
objective \(L_{\text{impl}}\) of main-text Section 3.2, which is
\(\tilde{L}\) after an increasing affine rescaling to patient units
(onto \([E_{\text{lo}}, E_{\text{hi}}]\) when \(w_N \leq 0.5\) and onto
\([N_{\text{lo}}, N_{\text{hi}}]\) otherwise). The rescaling leaves the
ranking of designs under \(\tilde{L}\) unchanged but determines the
units of the expected constrained improvement defined below and of its
stopping threshold (Supplementary Appendix C.5). The normalization
itself need not preserve the rankings under the theoretical objective
\(L\). Where no ratio is clipped, and after the endpoint regularization
below, minimizing \(\tilde{L}\) is equivalent to minimizing \(L\) with
the effective weight \[
w_N^{\text{eff}} = \frac{w_N/(N_{\text{hi}} - N_{\text{lo}})}{w_N/(N_{\text{hi}} - N_{\text{lo}}) + (1 - w_N)/(E_{\text{hi}} - E_{\text{lo}})},
\] which, for an interior weight, equals \(w_N\) if and only if the two
ranges have equal width. For the Scenario A Admissible calibration
(\(w_N = 0.5\), \(N_{\max} \in [30, 120]\), expected-sample-size range
\([9, 96]\)) the minimized objective is
\(0.5\,E_0[N] + 0.48333\,N_{\max} - 10\), so
\(w_N^{\text{eff}} = 0.4915\) rather than 0.5. For the Scenario B
calibrations (\(N_{\max} \in [80, 170]\)), the Admissible weight
\(w_N = 0.5\) becomes 0.554 and the Admissible-N weight \(w_N = 0.75\)
becomes 0.789. The largest change across the reported standalone weight
configurations is 0.054.

\textbf{Seamless designs.} The seamless \(H_0\)-Optimal, balanced and
\(H_1\)-Optimal searches minimized the raw expected total sample size,
namely \(E_0[N]\), \((E_0[N] + E_1[N])/2\) and \(E_1[N]\), respectively,
with no normalization, clipping, rescaling or numerical regularization.
The seamless Minimax search minimized \[
40 + 160\left[0.99\,\operatorname{clip}\!\left\{\frac{N_{\max} - 40}{160}\right\} + 0.01\,\operatorname{clip}\!\left\{\frac{0.5\,E_0[N] + 0.5\,E_1[N] - 12}{148}\right\}\right],
\] where
\(N_{\max} = 2\big(N_{\max}^{\text{SA}} + \lfloor n_{\text{add}}^{\text{BA}} \rfloor\big)\)
is the design-specified maximum total sample size (Supplementary
Appendix A.4) and \(\operatorname{clip}\) truncates its argument to
\([0, 1]\).

\subsubsection{Numerical Regularization}\label{numerical-regularization}

At the endpoints of \(w_N\) one component of the objective is
unweighted, so designs with equal values of the weighted component may
differ in the unweighted component. For the single-arm and between-arm
designs, the evaluator therefore restricts \(w_N\) to
\([\epsilon, 1 - \epsilon]\) with \(\epsilon = 0.01\). Nominal
\(w_N = 0\) places weight 0.01 on \(N_{\max}\), and nominal \(w_N = 1\)
places weight 0.01 on \(w_0 E_0[N] + w_1 E_1[N]\), with
\(w_0 = w_1 = 0.5\) assigned to Minimax rows that do not specify them.
Tables and figures report the theoretical endpoint weights
(\(w_N \in \{0, 1\}\)). We use \(\epsilon = 0.01\) as a small numerical
regularization weight intended to help distinguish designs with similar
values of the primary objective component. Although this weight is small
relative to the intermediate weights used for the Admissible criteria,
it can affect the ranking of candidate designs. The specified endpoint
values of \(w_0\) and \(w_1\) (\(w_0 = 1\) for \(H_0\)-Optimal and
\(w_1 = 1\) for \(H_1\)-Optimal) are used without regularization.

\subsubsection{Comparison Across Sample-Size
Criteria}\label{comparison-across-sample-size-criteria}

\textbf{Admissible designs} use intermediate \(w_N \in (0,1)\) to trade
\(E_0[N]\) against \(N_{\max}\). Let \(\mathcal{C}\) denote the feasible
set, the designs satisfying all statistical constraints. The
nondominated set is \[
\begin{aligned}
\mathcal{P} = \big\{\boldsymbol{\theta}\in\mathcal{C} : {}&\nexists \boldsymbol{\theta}' \in \mathcal{C} \text{ s.t. } N_{\max}(\boldsymbol{\theta}') \le N_{\max}(\boldsymbol{\theta}),\\
& E_0[N(\boldsymbol{\theta}')] \le E_0[N(\boldsymbol{\theta})],\\
& \text{with at least one inequality strict}\big\}.
\end{aligned}
\] With \(w_0 = 1\), varying \(w_N\) in the theoretical weighted sum can
identify supported nondominated designs, but it need not recover all
nondominated designs when the attainable set of objective values is
nonconvex. We use two Admissible configurations, \(w_N = 0.75\)
(Admissible-N, prioritizing \(N_{\max}\)) and \(w_N = 0.50\)
(Admissible, the equal-weight Admissible criterion). Each configuration,
when used, is calibrated through separate searches and subjected to
independent statistical verification. The reported Admissible designs
use \(w_N = 0.50\), and Admissible-N is reported for Scenario B. No
Admissible seamless design was reported (Supplementary Appendix E.2).
These configurations do not trace a complete nondominated frontier.
Supplementary Appendix D.4 compares the calibrated designs across
criteria.

\subsubsection{Expected Constrained
Improvement}\label{expected-constrained-improvement}

Ordinary expected improvement (EI) does not account for the statistical
constraints. Expected constrained improvement (ECI) weights the
improvement by the probability of constraint satisfaction. Constrained
expected improvement originated with Schonlau, Welch, and Jones (1998)
and was developed by Gelbart, Snoek, and Adams (2014) and Gardner et al.
(2014). The multi-constraint product form we use is most explicit in
Gelbart, Snoek, and Adams (2014).

Given GP posteriors for the implemented objective \(L_{\text{impl}}\)
and the \(J\) constraints \(c_j\) (main-text Section 3.3), the
probability that design \(\boldsymbol{\theta}\) satisfies constraint
\(j\) is:

\[\pi_j(\boldsymbol{\theta}) = P\big(c_j(\boldsymbol{\theta}) \le -b_j \mid \mathcal{D}_t\big) = \Phi\left(\frac{-b_j-\mu_{c_j}(\boldsymbol{\theta})}{\sigma_{c_j}(\boldsymbol{\theta})}\right)\]

where \(\Phi\) is the standard normal CDF, \(\mu_{c_j}, \sigma_{c_j}\)
are the posterior mean and standard deviation of
\(c_j(\boldsymbol{\theta})\) given \(\mathcal{D}_t\), and \(b_j\) is the
search buffer of Supplementary Appendix C.3. These probabilities are
therefore evaluated against the tightened constraint thresholds rather
than the original statistical requirements, as in main-text Section 3.3.
The constraint responses are modeled on their natural scale, with the
observation-noise variances of Supplementary Appendix C.1.

The joint probability of constraint satisfaction is approximated by the
product

\[\Pi(\boldsymbol{\theta}) = \prod_{j=1}^J \pi_j(\boldsymbol{\theta}).\]

This product-form approximation treats the constraint surrogates as
independent. Simulations under the null and alternative scenarios are
independent, so their Monte Carlo errors are independent, but the latent
constraint surfaces share the design parameters and need not be
independent. In the seamless designs, several constraints are estimated
from the same simulated trials. This approximation can influence search
performance and the resulting selected designs, but the statistical
certification procedure does not rely on the independence of the
constraint surrogates (main-text Section 3.4).

The ECI acquisition function combines expected improvement with
feasibility:

\[\alpha_{\text{ECI}}(\boldsymbol{\theta}) = EI(\boldsymbol{\theta}) \times \Pi(\boldsymbol{\theta})\]

where
\(EI(\boldsymbol{\theta}) = \mathbb{E}[\max\{0, L^{*} - L_{\text{impl}}(\boldsymbol{\theta})\} \mid \mathcal{D}_t]\),
\(L_{\text{impl}}\) denotes the objective minimized in the search
(described above for each design family), and \(L^{*}\) is the smallest
posterior mean
\(\mathbb{E}\{L_{\text{impl}}(\boldsymbol{\theta}_i) \mid \mathcal{D}_t\}\)
over the index set \(\mathcal{I}_t\) of evaluated designs defined in
main-text Section 3.3 (see also Supplementary Appendix C.5), following
the plug-in approach of Picheny, Wagner, and Ginsbourger (2013). The
product-form ECI treats the objective and constraint GP predictions as
mutually independent conditional on the accumulated evaluations. The
acquisition combines exploration of uncertain regions, exploitation of
promising regions, and the probability of constraint satisfaction. In
BATON 0.4.0, \(\alpha_{\text{ECI}}\) is evaluated on a finite random
candidate pool rather than maximized over \(\Theta\) (Candidate
Generation, Supplementary Appendix C.4).

\needspace{0.34\textheight}

\subsection{C.3 Search, Candidate Selection, Verification, and
Computational
Cost}\label{c.3-search-candidate-selection-verification-and-computational-cost}

\subsubsection{Replication Counts by Calibration
Step}\label{replication-counts-by-calibration-step}

\begin{table}[H]
\centering\linespread{1}\selectfont\small\renewcommand{\arraystretch}{1.3}
\caption*{Replication counts per calibration scenario for each step of the EVOLVE calibration workflow.}

\begin{tabular}{>{\raggedright\arraybackslash}p{0.27\linewidth}>{\raggedright\arraybackslash}p{0.36\linewidth}>{\raggedright\arraybackslash}p{0.29\linewidth}}
\toprule
Step & Replication count per calibration scenario & Purpose\\
\midrule
Search & $R_{\text{low}} = 3,000$ & Constrained Bayesian optimization\\
Recovery search & $R_{\text{med}} = 5,000$ or $R_{\text{high}} = 10,000$ & Continue search after validation-gate failure\\
Validation gate & 10,000 per candidate & Re-evaluate leading candidates\\
Acceptance check (SA and BA) & 10,000 per seed, five seeds & Determine eligibility for selection\\
Independent verification & 10,000 per seed, pooled over five seeds (single-arm and seamless designs) or ten seeds (between-arm designs) & Determine certification status\\
\bottomrule
\end{tabular}
\par\smallskip\parbox{\linewidth}{\footnotesize Replication counts are per calibration scenario and per simulation seed unless stated otherwise. The seamless designs use three calibration scenarios (Supplementary Appendix A.4.5). All new search evaluations used a fixed replication count of 3,000, while previously evaluated warm-start designs retained their existing higher-replication evaluations. No recovery search or adaptive escalation of the replication count occurred in the reported calibrations.}
\end{table}

\subsubsection{Search, Candidate Selection, and
Verification}\label{search-candidate-selection-and-verification}

\begin{figure}[H]

\centering{

\includegraphics[width=1\linewidth,height=\textheight,keepaspectratio]{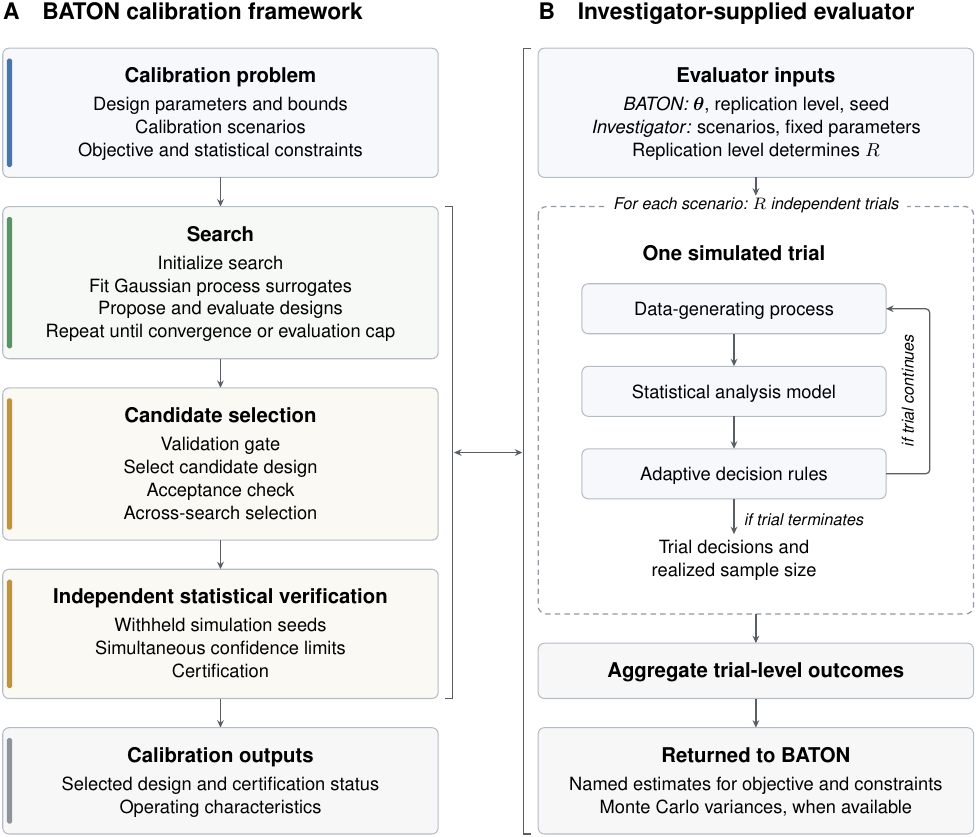}

}

\caption{\label{fig-workflow}Modular architecture of BATON. (A)
Calibration workflow comprising constrained Bayesian optimization,
candidate selection, and independent statistical verification. The
candidate-selection procedures illustrated are those used in the primary
single-arm and between-arm calibrations. (B) Investigator-supplied
evaluator. BATON passes a candidate design, replication level, and seed
to the evaluator, while the investigator specifies the calibration
scenarios and fixed trial parameters. The evaluator runs \(R\)
independent simulated trials per scenario and aggregates trial-level
outcomes into named estimates returned to BATON, with Monte Carlo
variances when available. Within each trial, data generation,
statistical analysis, and adaptive decisions repeat until termination.
These components represent conceptual functions and need not be separate
software modules. The connector indicates that the same evaluator is
used throughout the calibration workflow for a given calibration
problem. Different evaluators can be supplied without modifying the
optimization framework. Implementation details, replication counts, and
design-specific calibration procedures are provided in Supplementary
Appendices C and E.}

\end{figure}

Supplementary Figure~\ref{fig-workflow} shows the three stages in order.
Search proposes designs, candidate selection, which begins with the
validation gate, uses higher-replication Monte Carlo estimates to choose
a design, and independent verification re-estimates the chosen design at
withheld seeds to determine its certification status.

\textbf{Search (Algorithm S1, steps 1 to 12).} The number of initial
designs is set by the user (the BATON default is 90). The reported
searches used 90 initial designs for the five independent searches of
each primary Scenario B criterion and 60 for the other Latin-hypercube
initializations. BATON accepts evaluated designs supplied by the user in
place of a Latin hypercube. Because a search under one criterion can
find designs with favorable objective values under another, the Scenario
A \(H_0\)-Optimal and Admissible criteria each also ran two searches
initialized with the three leading feasible designs from the validation
gate of another criterion's search, each re-evaluated at
\(R_{\text{high}}\) under the target criterion. The 24 standalone
searches used 75 to 249 design evaluations of a 700-evaluation cap,
counting the initial Latin-hypercube designs and excluding the
warm-start designs and the validation gate. The seamless searches shared
300 initial design evaluations (Supplementary Appendix E.2). We included
designs that met all five tightened search constraints and designs that
failed at least one, to give the constraint surrogates information about
both groups. Each search terminated under the computational convergence
criteria or the evaluation cap of Supplementary Appendix C.5.

\textbf{Validation gate (Algorithm S1, steps 13 to 22).} The candidates
satisfying the tightened search constraints are ranked by estimated
objective, and up to 10 of these candidates, those with the smallest
estimated objective values, are re-evaluated at
\(R_{\text{high}} = 10{,}000\) per hypothesis against the original
constraints, without the search buffer. The gate passes when at least
30\% of the re-evaluated candidates satisfy the original constraints (3
of 10 when ten are re-evaluated), and the selected design is the passing
candidate with the smallest higher-replication estimated objective,
subject to a tie rule. Candidates whose estimates lie within
\(20/\sqrt{R_{\text{high}}} = 0.2\) patients of the smallest (the
implemented objective is on the scale of patients, Supplementary
Appendix C.2) are treated as tied, and the tie is resolved in favor of
the smallest maximum sample size (for the seamless designs, the smallest
single-arm stage cap). For every design reported in main-text Tables 3
and 4 and every seamless design, the design selected in its search was
the passing candidate with the smallest estimate. Each reported gate
application re-evaluated 10 candidates for the single-arm and
between-arm calibrations and 10 for each seamless design (Supplementary
Appendix E.2 gives the seamless gate constraints). If the gate fails,
the workflow may continue the search at \(R_{\text{med}}\) and then at
\(R_{\text{high}}\) (recovery). It checks for convergence before
starting each recovery stage and may skip a stage. Each stage that runs
ends when either computational convergence criterion of Supplementary
Appendix C.5 is met or the stage reaches its user-specified evaluation
cap. The workflow then re-evaluates the resulting best design at
\(R_{\text{high}}\) and substitutes the best candidate that passed the
gate if that design fails the original constraints. If no candidate
passed the gate, the re-evaluated design is returned even if it fails
the original constraints. If no evaluated design meets the tightened
search constraints, the gate is skipped, the search continues at
\(R_{\text{med}}\) and then at \(R_{\text{high}}\), and a design is
returned only if one meeting the tightened search constraints is found.
The BATON 0.4.0 search routine itself returns its lowest-objective
evaluated design in this case, flagged as not meeting the constraints,
and the workflow does not use it. Every reported calibration found
designs meeting the tightened search constraints and passed its gate, so
no recovery search ran and no design was evaluated at
\(R_{\text{med}}\).

\textbf{Acceptance check (Algorithm S1, step 23).} Each gate-selected
single-arm or between-arm design was re-evaluated at five further seeds,
with \(R_{\text{high}}\) trials per seed and hypothesis. The seeds lie
within 1480001--1480075, in one block of five consecutive seeds per
criterion, with blocks starting ten seeds apart, and each block is
shared by all searches of its criterion. A design is eligible for
selection across searches only if it satisfies both original constraints
at each of the five seeds separately, without pooling, and six of the 15
primary Scenario B searches were ineligible. If no search of a criterion
yields an eligible design, no design is returned for that criterion. The
acceptance-check seeds are separate from those of the search and the
gate. Because the acceptance check determines eligibility, it belongs to
candidate selection, and its simulations are not used for verification.
The five-seed acceptance check is part of the application workflow for
the single-arm and between-arm designs and is not part of the BATON
package. The seamless designs proceeded directly from the validation
gate to independent verification.

\textbf{Selection across searches (Algorithm S1, step 24).} In Scenario
A, each criterion's design is the eligible design with the smallest gate
estimate of the objective among that criterion's searches. For each
primary Scenario B criterion, let \(N_{\max,u}\) and
\(\widehat{E}_{0,u}[N]\) be the maximum sample size and the gate
estimate of \(E_0[N]\) of the design from search \(u = 1, \dots, 5\),
and let
\[D_u = \left[\left\{\frac{N_{\max,u} - \operatorname{mean}(N_{\max})}{\operatorname{SD}(N_{\max})}\right\}^2 + \left\{\frac{\widehat{E}_{0,u}[N] - \operatorname{mean}(\widehat{E}_{0}[N])}{\operatorname{SD}(\widehat{E}_{0}[N])}\right\}^2\right]^{1/2},\]
where the means and sample standard deviations are taken across all five
searches, including searches whose design failed the acceptance check. A
coordinate with zero sample standard deviation contributes zero to
\(D_u\). Among the eligible designs, we selected the one with the
smallest \(D_u\). The selected Scenario B design is therefore not
necessarily the search result with the lowest objective. Supplementary
Appendices D.4 and D.5 describe the selection of the reported Scenario B
Admissible design.

\textbf{Independent verification (Algorithm S1, step 25).} The parameter
values of each selected design are set before its verification
simulations are run. The selected designs are re-evaluated at simulation
seeds withheld from search and candidate selection. We simulated 10,000
trials per calibration scenario at each withheld seed, using five seeds
for the Scenario A single-arm designs and the Scenario B seamless
designs and ten for the Scenario B between-arm designs. For each
probability-valued constraint, we summed the corresponding event counts
across seeds within its calibration scenario. Each pooled count is
binomial, because the simulated trials are independent with a common
event probability for that design and scenario. For probability-valued
statistical constraints, exact one-sided Clopper--Pearson confidence
limits are constructed using the resulting simulation counts, with
Bonferroni adjustment across the confidence statements of the specified
certification family. Certification is the final step of verification. A
design is certified when all corresponding confidence limits satisfy the
original statistical constraints. The verification replication counts,
certification families, and results for individual analyses are provided
in Supplementary Appendices D and E.

\subsubsection{Constraint Buffer}\label{constraint-buffer}

\textbf{Search buffer.} The search uses a conservative screen. It treats
a candidate as satisfying the constraints only if its estimated power is
\(\geq 0.80 + b\) and its estimated type I error is \(\leq 0.10 - b\),
where \(b = \min\{b_0\sqrt{1,000 / R},\ 0.05\}\) with \(b_0 = 0.02\).
The buffer is a search heuristic. Below its cap of 0.05 it is
proportional to \(R^{-1/2}\) and equals \(b_0\) at 1,000 trials. At
\(R_{\text{low}}\), \(b = 0.0115\) to four decimals, and the search used
the unrounded value. The reported searches used this value for every
evaluated design, including warm-start designs evaluated at
\(R_{\text{high}}\). This buffer applied to power, type I error and both
seamless conversion constraints, and the seamless between-arm type I
constraint was tightened by \(b/2\) instead, to 0.0942. At the
constraint targets, the buffer is about 2.1 Monte Carlo standard errors
of a type I error estimate at 0.10 and 1.6 of a power estimate at 0.80
(the binomial standard error \(\sqrt{p(1-p)/R}\) is 0.0055 at
\(p = 0.10\) and 0.0073 at \(p = 0.80\) with \(R = 3{,}000\)). The
validation gate evaluates candidates against the original statistical
constraints without the search buffer. The screen can exclude designs
that satisfy the constraints but lie near a constraint boundary. Under
each hypothesis, the number of simulated trials that declare efficacy is
binomial, with success probability equal to the design's true power
under the alternative and its true type I error under the null. With
\(R_{\text{low}} = 3{,}000\) trials per hypothesis, the screen requires
at least 2,435 efficacy declarations under the alternative and at most
265 under the null, and the two counts are independent because the null
and alternative simulations are separate. A design with true power 0.80
and true type I error 0.10 passes both with probability 0.001, a design
with \((0.81, 0.09)\) with probability 0.163, and a design with
\((0.82, 0.08)\) with probability 0.847. Re-evaluating the retained
designs at \(R_{\text{high}}\) improves the precision of their
estimates. We apply the original constraints at this stage. Independent
verification formally assesses constraint satisfaction. The buffer does
not control the probability of false certification. Supplementary
Appendix D.5 describes the certification families and the adoption of
the Scenario B Admissible design.

\subsubsection{Computational Cost}\label{computational-cost}

Supplementary Appendix D.6.4 reports the cost of the optimizer and
grid-search comparisons, including the 4,632.6 allocated core-hours of
the Scenario B grid comparison.

\textbf{Cost of the reported standalone designs.} Supplementary
Table~\ref{tbl-d3-cost} gives the measured cost of the searches,
five-seed acceptance checks and independent statistical verification
behind the eight single-arm and between-arm designs, in allocated
core-hours from the cluster accounting records and the acceptance-check
rows. A search job is charged its wall-clock time times its 16 workers,
and an acceptance-check or verification job its allocated core time. The
components sum to 1,203.2 core-hours. The accounting records give
1,213.3 core-hours over 117 jobs, a total that also includes two
preliminary software-testing jobs and scheduler allocation overhead.
Verification took 37.1 core-hours over 65 seeds. The seven additional
cross-criterion warm-start searches did not contribute reported designs
and are listed separately (332.1 core-hours of search and 33.7 of
acceptance checks). Historical tuning and development time is not
included.

\begin{longtable}[]{@{}
  >{\raggedright\arraybackslash}p{(\linewidth - 6\tabcolsep) * \real{0.5769}}
  >{\raggedleft\arraybackslash}p{(\linewidth - 6\tabcolsep) * \real{0.0846}}
  >{\raggedleft\arraybackslash}p{(\linewidth - 6\tabcolsep) * \real{0.1231}}
  >{\raggedleft\arraybackslash}p{(\linewidth - 6\tabcolsep) * \real{0.2154}}@{}}

\caption{\label{tbl-d3-cost}Measured cost of the single-arm and
between-arm designs (searches, five-seed acceptance checks and
independent statistical verification). The additional warm-start
searches did not contribute reported designs and are listed separately.}

\tabularnewline

\toprule\noalign{}
\begin{minipage}[b]{\linewidth}\raggedright
Item
\end{minipage} & \begin{minipage}[b]{\linewidth}\raggedleft
Core-hours
\end{minipage} & \begin{minipage}[b]{\linewidth}\raggedleft
Total job hours
\end{minipage} & \begin{minipage}[b]{\linewidth}\raggedleft
Elapsed hours, longest path
\end{minipage} \\
\midrule\noalign{}
\endhead
\bottomrule\noalign{}
\endlastfoot
Scenario A, three designs & 99.9 & 6.2 & 2.2 \\
Scenario B \(H_0\)-Optimal, five searches & 360.9 & 22.4 & 6.4 \\
Scenario B Admissible, five searches & 274.4 & 17.1 & 3.8 \\
Scenario B Minimax, five searches & 366.7 & 22.9 & 9.5 \\
Scenario B balanced-weight design (Supplementary Appendix D.4), one
search & 64.7 & 4.0 & 3.8 \\
Scenario B Admissible-N, one search & 36.7 & 2.3 & -- \\
Sum over the eight designs & 1,203.2 & -- & -- \\
Accounting-record total, 117 jobs & 1,213.3 & -- & -- \\
Additional warm-start searches, 7 searches & 332.1 & 20.8 & 4.7 \\
Additional warm-start searches, acceptance checks & 33.7 & 2.1 & -- \\

\end{longtable}

\emph{Note:} Core-hours are allocated core-hours from the cluster
accounting records and the acceptance-check rows. Total job hours are
the sum of the wall-clock times of all jobs. The longest path is the
longest search with its acceptance check (16 cores) followed by the
longest verification seed (19 cores), not necessarily the exact critical
path. A dash denotes not applicable.

\subsection{C.4 Implementation
Details}\label{c.4-implementation-details}

\subsubsection{Trial Simulator and Evaluator
Structure}\label{trial-simulator-and-evaluator-structure}

The trial simulator \(\mathcal{S}\) implements the simulation model,
which comprises the data-generating process, the statistical analysis
model, and the adaptive decision rules. For simulated trial \(r\) in
calibration scenario \(s\), it returns the trial-level outcomes \[
\mathbf{Z}_{sr} = \mathcal{S}(\boldsymbol{\theta}, \boldsymbol{\eta_s}, \boldsymbol{\xi};\, \mathbf{U}_{sr}), \qquad r = 1, \ldots, R,
\] where \(\boldsymbol{\theta}\) is the design vector,
\(\boldsymbol{\eta_s}\) contains the data-generating parameters of
scenario \(s\), \(\boldsymbol{\xi}\) contains the fixed trial
parameters, and \(\mathbf{U}_{sr}\) denotes the random inputs for trial
\(r\). We use \(s = 0\) and \(s = 1\) for the scenarios under \(H_0\)
and \(H_1\). Seamless designs also require a third calibration scenario
for the between-arm type I error (Supplementary Appendix A.4.5). The
random inputs generate arrival times, event times and posterior draws,
among other quantities. Their distribution is determined by the
simulation model, and within each scenario they are independent and
identically distributed across simulated trials.

In the single-arm and between-arm simulators, patients enter one at a
time in continuous time. The simulator draws each patient's event time
at entry, and each analysis uses only the events and follow-up
observable at its calendar time. At each analysis, the statistical
analysis model provides the posterior probabilities and other quantities
that the adaptive decision rules use to continue enrollment, stop for
futility, transition between stages, or declare efficacy. The outcomes
\(\mathbf{Z}_{sr}\) include the decision indicators and the realized
sample size.

BATON passes the investigator-supplied evaluator a candidate design, a
replication-level identifier and a random-number seed. The evaluator
maps the identifier to the replication count \(R\), simulates \(R\)
independent trials per calibration scenario, and aggregates their
outcomes into the estimates \(\widehat{\Psi}(\boldsymbol{\theta}; R)\)
and, when available, Monte Carlo variance estimates. The investigator
specifies which returned estimate serves as the objective and which
estimates are subject to statistical constraints, together with their
directions and thresholds.

Each operating characteristic of the EVOLVE designs is the expectation
of a trial-level quantity under one calibration scenario. Let
\(g_m(\mathbf{Z}_{sr})\) denote the trial-level quantity for the
\(m\)-th operating characteristic and \(s\) its calibration scenario.
Then \[
\Psi_m(\boldsymbol{\theta}) = E_s[g_m(\mathbf{Z}_{sr})], \qquad
\widehat{\Psi}_m(\boldsymbol{\theta}; R) = \frac{1}{R}\sum_{r=1}^{R} g_m(\mathbf{Z}_{sr}),
\] where \(E_s\) denotes expectation over the random inputs under
scenario \(s\). The true operating characteristic
\(\Psi_m(\boldsymbol{\theta})\) is thus defined for the specified
\(\boldsymbol{\eta_s}\) and \(\boldsymbol{\xi}\), which are fixed during
calibration and omitted from its notation. The estimate is unbiased,
with variance \(\tau_m^2(\boldsymbol{\theta})/R\), where
\(\tau_m^2(\boldsymbol{\theta}) = \operatorname{Var}_s\{g_m(\mathbf{Z}_{sr})\}\)
is the variance of main-text Section 3.3. For the single-arm and
between-arm designs, \(g_m\) is the indicator of an efficacy declaration
for power (\(s = 1\)) and type I error (\(s = 0\)), and the realized
sample size \(N\) for the expected sample sizes
\(E_0[N(\boldsymbol{\theta})]\) and \(E_1[N(\boldsymbol{\theta})]\). For
the seamless designs, the trial-level outcomes also include indicators
of conversion and of a between-arm efficacy declaration (Supplementary
Appendix A.4.5). The estimated objective and constraint values are
computed from these estimates (main-text Section 3.3).

The search and candidate-selection procedures do not require this
sample-mean form, because they use only the estimates that the evaluator
returns and, when supplied, their Monte Carlo variances. The Simon
benchmark, for example, uses an evaluator that computes the operating
characteristics exactly from the binomial distribution, with simulation
used only to supply variance estimates to the GP surrogates (main-text
Section 4.3 and Supplementary Appendix D.2). The exact confidence limits
of independent verification apply to probability-valued constraints
estimated as proportions of independent simulated trials (Supplementary
Appendix C.3).

For the EVOLVE designs, the data-generating process is specified in
main-text Section 2.3 and Supplementary Appendix B.1, with
design-specific accrual and allocation in Supplementary Appendices
A.2.5, A.3.4, and A.4.4. The statistical analysis model is specified in
Supplementary Appendices A.2.2 and A.2.3 for the single-arm design and
Supplementary Appendices A.3.2 and A.3.3 for the between-arm design,
with interval placement in Supplementary Appendix A.2.5. The seamless
design applies the single-arm model in Stage 1 and the between-arm model
in Stage 2 (Supplementary Appendix A.4.1). The adaptive decision rules
are specified in Supplementary Appendices A.2.4 and A.2.5 for the
single-arm design, Supplementary Appendix A.3.4 for the between-arm
design, and Supplementary Appendices A.4.2 to A.4.4 for the seamless
design.

The trial simulator's assumptions, analysis model, and decision rules
can be modified without changing the general optimization framework. For
example, a nonproportional hazards data-generating process changes the
alternative assumptions, while a frequentist group-sequential analysis
model with its decision rules yields a different design class. The SA,
BA, and SA--BA applications illustrate this flexibility through
different evaluators and calibration problem specifications within the
same optimization framework. These component distinctions are conceptual
rather than requirements for software implementation. The evaluator must
be supplied as a callable function to BATON, but the trial simulator and
its constituent components need not be implemented as separate software
functions.

\subsubsection{Algorithm S1: BATON
Pseudocode}\label{algorithm-s1-baton-pseudocode}

Algorithm S1 describes the single-arm and between-arm calibrations.
Search and candidate selection use
\(\widehat{\Psi}(\boldsymbol{\theta}; R)\) to assess constraint
satisfaction. The seamless searches use five constraints and the
objectives of Supplementary Appendix C.2. Supplementary Appendices C.1,
C.3 and E.2 describe their observation-noise variances, candidate
selection and initialization. Section references in the algorithm are to
this supplement.

\makeatletter
\newcommand{\HState}[1]{\State\parbox[t]{\dimexpr\linewidth-\ALG@thistlm\relax}{\raggedright #1\strut}}
\newcommand{\HCond}[1]{\parbox[t]{\dimexpr\linewidth-\ALG@thistlm-1.6em\relax}{\raggedright #1\strut}}
\makeatother
\newcommand{\AlgStage}[1]{\Statex\hspace*{-\algorithmicindent}\rule{\dimexpr\linewidth+\algorithmicindent\relax}{0.3pt}\Statex\hspace*{-\algorithmicindent}\textbf{#1}}
\begin{algorithm}[H]
\algrenewcommand\algorithmicthen{}
\caption{BATON calibration workflow for the single-arm and between-arm designs}\label{alg:baton}
\begin{algorithmic}[1]
\fontsize{11}{13.6}\selectfont
\Require \HCond{Design space $\Theta$, evaluator $\widehat{\Psi}(\boldsymbol{\theta}; R)$ that calls the trial simulator, objective $L_{\text{impl}}$, constraints $\{c_j\}$ with search buffer $b$, replication counts $R_{\text{low}}, R_{\text{med}}, R_{\text{high}}$, evaluation cap, batch size $q$, certification family and its allocated noncoverage probabilities (D.5)}
\AlgStage{Search (BATON 0.4.0)}
\HState{$\mathcal{D} \gets \widehat{\Psi}(\cdot\,; R_{\text{low}})$ at $n_{\text{init}}$ Latin-hypercube designs, or previously evaluated designs (C.3)}
\HState{Fit GP surrogates to the objective and each constraint (C.1)}
\Repeat
\HState{Draw a Latin-hypercube pool $\mathcal{X}_t$ of $\max\{1000, \min(5000, 500d)\}$ points}
\If{\HCond{no design in $\mathcal{D}$ meets the tightened constraints, or designs at $R_{\text{high}}$ exist and none meets them \textbf{then}}}
\HState{Score $\mathcal{X}_t$ by the implemented pre-feasibility score (C.4)}
\Else
\HState{Score $\mathcal{X}_t$ by $\alpha_{\text{ECI}}(\boldsymbol{\theta}) = EI(\boldsymbol{\theta})\,\Pi(\boldsymbol{\theta})$ (C.2)}
\EndIf
\HState{Select up to $q$ designs with the implemented batch penalty and round integer coordinates (C.4)}
\HState{Evaluate them by $\widehat{\Psi}(\cdot\,; R_{\text{low}})$, append to $\mathcal{D}$, and refit the surrogates}
\Until{\HCond{a convergence criterion is met or the evaluation cap is reached (C.5)}}
\AlgStage{Validation gate and recovery (application workflow)}
\If{\HCond{no design in $\mathcal{D}$ meets the tightened constraints \textbf{then}}}
\HState{Continue the search at higher replication counts without the gate (not triggered in the reported calibrations). $\widehat{\boldsymbol{\theta}} \gets$ a design meeting the tightened constraints if one is found, otherwise none}
\Else
\HState{At $R_{\text{high}}$, re-evaluate up to ten leading designs meeting the tightened constraints (C.3)}
\If{\HCond{at least 30\% meet the original constraints \textbf{then}}}
\HState{$\widehat{\boldsymbol{\theta}} \gets$ the passing design with the smallest re-estimated objective (ties as in C.3)}
\Else
\HState{Recovery (not triggered in the reported calibrations): continue the search at higher replication counts unless it is judged to have converged, and select a design (C.3)}
\EndIf
\EndIf
\AlgStage{Selection across searches (single-arm and between-arm designs only)}
\HState{Acceptance check: re-evaluate each $\widehat{\boldsymbol{\theta}}$ by $\widehat{\Psi}(\cdot\,; R_{\text{high}})$ at five further seeds. It is eligible only if it meets both original constraints at every seed}
\HState{For each criterion, select one eligible design (C.3). If none is eligible, return no design}
\AlgStage{Independent statistical verification (outside BATON 0.4.0)}
\HState{If a design is selected, re-evaluate it at withheld seeds and construct one-sided Clopper--Pearson confidence limits at the level allocated by the design's certification family. Certify the design if all limits satisfy the original statistical constraints (D.5)}
\Statex\hspace*{-\algorithmicindent}\rule{\dimexpr\linewidth+\algorithmicindent\relax}{0.3pt}
\Ensure \HCond{The selected design, if any, with its verification estimates and certification status}
\end{algorithmic}
\end{algorithm}

\subsubsection{Candidate Generation (BATON
0.4.0)}\label{candidate-generation-baton-0.4.0}

BATON initializes the GP surrogates with evaluations of
\(n_{\text{init}}\) Latin-hypercube designs or with evaluations supplied
by the user (Supplementary Appendix C.3). The user specifies an
evaluation cap and a batch size \(q\). The cap was 700 evaluations in
the single-arm, between-arm and seamless calibrations and counted the
initial evaluations, so the 300 supplied evaluations left at most 400
new evaluations in each seamless search.

At iteration \(t\), BATON draws a new random Latin hypercube
\(\mathcal{X}_t\) in the scaled design space. In the reported
calibrations, the pool contained
\(|\mathcal{X}_t| = \max\{1000, \min(5000, 500d)\}\) candidates, where
\(d\) is the number of searched coordinates, which gave 4,000, 4,500 and
5,000 candidates for the single-arm, between-arm and seamless searches.
The nine between-arm coordinates include the median-scale futility
margin \(\delta\), which does not enter the between-arm decision rule.
BATON enlarges the pool by 50\% when \(t\) exceeds 70\% of the
evaluation cap divided by \(q\), which no reported calibration reached.

BATON maximizes the acquisition score over the sampled candidates
without continuous optimization or local refinement. The continuous
candidates lie inside the search bounds, and rounding can place integer
coordinates at their bounds. Exploration near a corner therefore depends
on the sampled pools. In Scenario A, the designs with low objective
values lie near such a corner (Supplementary Appendix D.6.2).

\subsubsection{Acquisition Before a Feasible Design Is Found (BATON
0.4.0)}\label{acquisition-before-a-feasible-design-is-found-baton-0.4.0}

When no evaluated design eligible to define \(L^{*}\) (Supplementary
Appendix C.5) satisfies the tightened search constraints, \(L^{*}\) in
\(EI(\boldsymbol{\theta})\) is undefined, and BATON switches to a
separate pre-feasibility score. For each candidate and constraint, BATON
computes \(\sigma_{c_j}(\boldsymbol{\theta})\,\phi(z_j)\) with
\(z_j = \{\mu_{c_j}(\boldsymbol{\theta}) + b_j\}/\sigma_{c_j}(\boldsymbol{\theta})\),
where \(\phi\) is the standard normal density, sums these quantities
across constraints, normalizes the sum by its maximum over the candidate
pool \(\mathcal{X}_t\) and scores the candidate as \[
\left(1 - \frac{\gamma(\boldsymbol{\theta})}{\max_{\boldsymbol{\theta}' \in \mathcal{X}_t} \gamma(\boldsymbol{\theta}')} + 0.3\,\sigma_L(\boldsymbol{\theta})\right)\big(0.3 + 0.7\,\Pi(\boldsymbol{\theta})\big),
\] where \(\gamma\) is the sum
\(\sum_j \sigma_{c_j}(\boldsymbol{\theta})\,\phi(z_j)\) and \(\sigma_L\)
is the posterior standard deviation of the implemented objective
\(L_{\text{impl}}\). For fixed \(\sigma\), \(\sigma\,\phi(z)\) decreases
as \(|z|\) increases, so a clearly infeasible candidate can receive a
small penalty, while a candidate near the constraint boundary, where
\(\phi(z)\) is largest, can receive a larger penalty. The complete score
may therefore favor clearly infeasible candidates, although this is not
guaranteed. The \(0.3\,\sigma_L\) term, in the units of the objective,
can also dominate the normalized term, which lies in \([0, 1]\). In
BATON 0.4.0 this branch applies until an evaluated design satisfies the
tightened search constraints, and also whenever evaluations at
\(R_{\text{high}}\) are present and none of them satisfies them.
Otherwise, the score is the \(\alpha_{\text{ECI}}\) of Supplementary
Appendix C.2 and the pre-feasibility score plays no role. It matters
most where the initial designs contain no design satisfying the search
constraints.

\subsubsection{Batch Selection}\label{batch-selection}

BATON selects up to \(q\) designs per iteration (\(q = 3\) in the
reported calibrations, and fewer only when fewer evaluations remain
under the cap). The first selection, \(\boldsymbol{\theta}_1\), is the
candidate with the largest acquisition value. Each later selection
maximizes, over the pool candidates not yet selected, the acquisition
value minus a penalty for each earlier selection,
\[\boldsymbol{\theta}_j = \arg\max_{\boldsymbol{\theta} \in \mathcal{X}_t \setminus \{\boldsymbol{\theta}_1, \ldots, \boldsymbol{\theta}_{j-1}\}} \left[\, \alpha_{\text{ECI}}(\boldsymbol{\theta}) - \sum_{k < j} \max\!\left(0,\; L_{\text{pen}}\,\lVert\boldsymbol{\theta} - \boldsymbol{\theta}_k\rVert - \alpha^{*}_k\right) \right],\]
where \(\alpha^{*}_k\) is the maximized value of the bracketed
expression for selection \(k\), so that
\(\alpha^{*}_1 = \alpha_{\text{ECI}}(\boldsymbol{\theta}_1)\). The norm
is the Euclidean distance between the continuous pool candidates in the
scaled design space, and
\(L_{\text{pen}} = 3/\min_{1 \le h \le d} \ell_h\), where \(\ell_h\) is
the estimated lengthscale of the objective surrogate for coordinate
\(h\) (Supplementary Appendix C.1). When the pre-feasibility score above
is in use, it takes the place of \(\alpha_{\text{ECI}}\) throughout.

Local penalization aims to spread the selections of a batch across the
design space (González et al. 2016). In BATON 0.4.0, the penalty is
nondecreasing in distance from previously selected candidates and can
therefore favor nearby candidates. The factor 3 in \(L_{\text{pen}}\) is
a fixed heuristic.

BATON selects the entire batch using the same fitted surrogates, rounds
the integer coordinates, and evaluates the designs one after another. In
our implementation, the simulated trials within each evaluation run in
parallel. BATON 0.4.0 does not check whether a rounded design duplicates
one in the batch or in the evaluation history, and the next surrogate
fit uses the rounded coordinates. With \(q = 1\), the surrogates are
updated after every evaluation. A larger \(q\) reduces the frequency of
refitting and delays the use of new results until the next batch. We did
not compare values of \(q\).

\subsection{C.5 Computational Convergence
Criteria}\label{c.5-computational-convergence-criteria}

A search stops when either of two computational convergence criteria is
met or the evaluation cap is reached.

\emph{Criterion 1, insufficient relative improvement.} Let \(V_t\)
denote the value recorded at iteration \(t\). If \(\mathcal{I}_t\) is
not empty, \(V_t\) is the reference value \(L^{*}\) (main-text Section
3.3), computed before batch \(\mathcal{B}_t\) is evaluated. If
\(\mathcal{I}_t\) is empty, \(V_t\) is the smallest estimated objective
value among all designs evaluated through the end of batch
\(\mathcal{B}_t\), whether or not they meet the search constraints. With
a window of \(\omega = \min\{\max(10, 4d), 30\}\) iterations, the
criterion is met when \[
\frac{V_{t-\omega} - V_t}{|V_{t-\omega}| + 10^{-8}} < 10^{-4}
\] at five consecutive iterations. The first comparison is possible at
iteration \(\omega + 1\), so a search cannot stop under this criterion
before iteration \(\omega + 5\). The window, the threshold \(10^{-4}\)
and the five iterations are settings that the calibration workflow
passed to BATON.

\emph{Criterion 2, small acquisition values.} From iteration 4 onward,
BATON checks whether the largest acquisition value in the selected batch
is below \(0.1\). That value belongs to the first selection and is the
maximum over the sampled pool. The search stops after three consecutive
iterations below the threshold, at iteration 6 at the earliest. BATON
0.4.0 fixes the threshold and the three iterations. The threshold
applies to whichever score is in use, ECI or the pre-feasibility score.
For ECI it is in the units of the implemented objective, the patient
units of the rescaled objective for the single-arm and between-arm
designs and the raw or regularized objectives of the seamless designs
(Supplementary Appendix C.2). Because BATON samples a new pool at each
iteration, the criterion can be met while larger values exist elsewhere
in the design space.

Two features of \(V_t\) affect the first criterion. When a comparison
spans the transition to \(L^{*}\), the recorded objective value can
increase because the two values are computed differently. Such an
increase counts as insufficient improvement. In addition, BATON 0.4.0
defines \(L^{*}\) only from designs evaluated at \(R_{\text{high}}\)
whenever such evaluations are present. In the four Scenario A searches
that began from three designs re-evaluated at \(R_{\text{high}}\),
\(L^{*}\) was therefore computed from those three designs throughout the
search, and the same restriction applied in the seven additional
Scenario B warm-start searches of Supplementary Table~\ref{tbl-d3-cost}.
Candidate selection and independent verification do not use \(L^{*}\) or
\(V_t\).

In the single-arm and between-arm calibrations, the searches stopped
after 75 to 249 design evaluations, well before the 700-evaluation cap.
These counts include initial Latin-hypercube evaluations and exclude
supplied warm-start evaluations and the validation gate. The validation
gate and candidate selection followed (Supplementary Appendix C.3).
Supplementary Appendix D.7 reports evaluation counts and certification
outcomes, Supplementary Appendix D.3 reports the GP initialization
assessment, and Supplementary Appendix E describes the seamless
searches.

\section{Supplementary Appendix D: Empirical Evaluation of
BATON}\label{supplementary-appendix-d-empirical-evaluation-of-baton}

\renewcommand{\arraystretch}{1.3}
\renewcommand{\topfraction}{0.9}
\renewcommand{\bottomfraction}{0.8}
\renewcommand{\textfraction}{0.07}
\renewcommand{\floatpagefraction}{0.8}
\setcounter{topnumber}{3}
\setcounter{totalnumber}{4}

\subsection{D.1 Comparative Evaluation
Procedures}\label{d.1-comparative-evaluation-procedures}

The optimizer comparisons used one candidate-selection procedure for
every method. It re-evaluates leading designs as the validation gate of
Supplementary Appendix C.3 does, with no minimum passing fraction and
with the tie rule below. For the simulation-based optimizer comparisons,
each search identified candidate designs whose estimated operating
characteristics satisfied the tightened search constraints using 3,000
simulated trials per hypothesis. Under the primary candidate-selection
procedure, up to ten designs with the smallest estimated objective
values were re-evaluated using 10,000 simulated trials per hypothesis at
separate simulation seeds. Among the re-evaluated designs whose
estimated operating characteristics satisfied the original statistical
constraints, we selected the design with the smallest re-estimated
objective value, subject to a tie rule. Designs whose re-estimated
objective values were within one Monte Carlo standard error of the
smallest were treated as tied, and the tied design with the smallest
objective value estimated during search was selected. The standard error
is that of the smallest re-estimated objective value, computed from the
per-arm sample variances of the simulated sample sizes under each
hypothesis. For a between-arm design it sums the two per-arm variances
and omits their covariance, so the rule is a heuristic and not a test of
equivalence. The same rule was applied to every method.

To assess sensitivity to candidate selection, we also considered
selection without higher-replication evaluation, which takes the design
with the smallest estimated objective value directly from the search
estimates, and re-evaluation of up to three rather than ten leading
candidates. For BATON, we additionally examined the design selected by
its validation gate (Supplementary Appendix C.3). The primary
candidate-selection procedure was specified before verification results
were available. Results under different candidate-selection procedures
are reported in Supplementary Appendix D.6.3 (Supplementary
Table~\ref{tbl-e2c-p1} and Supplementary Table~\ref{tbl-e2c-p0}) and
Supplementary Appendix D.7 (Supplementary
Table~\ref{tbl-stopping-failure}), and certification proportions are
calculated using all five searches per method. Selected designs
underwent independent statistical verification using the certification
procedures and families described in Supplementary Appendix D.5. We
report a selected design as unresolved when its pooled verification
estimates satisfy the original constraints but not all of its
simultaneous confidence limits do, and as not certified when at least
one pooled estimate does not satisfy its constraint. Neither
classification establishes that the design violates a constraint.

The settings for particle swarm optimization (PSO), a genetic algorithm
(GA) and simulated annealing (SANN) were selected before the comparative
evaluations, on calibration problems separate from them, so that the
comparison results could not influence the choice of settings. For each
method, we evaluated eight configurations at three independent seeds on
Simon benchmark scenario 5 (Supplementary
Table~\ref{tbl-simon-scenarios}), using Monte Carlo simulation of
two-stage binary trials. Each of these searches used 111 design
evaluations, the cap of the initial Scenario A comparator searches
(Supplementary Appendix D.6.1), with 3,000 simulated trials per
hypothesis for each design, as in the survival-design searches. The PSO
configurations combined three variants with swarm sizes of 8 to 64. The
GA configurations used populations of 20 to 100, and the SANN
configurations used starting temperatures of 1 to 30 with proposal
standard deviations of 0.05 to 0.20 on unit-scaled coordinates.
Configurations were ranked by the median exact expected sample size
under the null of their selected designs, assigning an infinite
objective value to designs that failed the exact statistical
constraints. Ties were resolved using a prespecified ranking favoring
simpler configurations. Each selected configuration was subsequently
evaluated on the separate between-arm \(H_0\)-Optimal calibration
problem. The same settings were used in both survival-design comparisons
without further tuning. BATON used its existing configuration
(Supplementary Appendix D.6.4). The same selection procedure, applied to
eight configurations of the R package \texttt{GenSA} (Xiang et al. 2013)
at three seeds on the same scenario, selected the simulated annealing
configuration for the Simon benchmark comparison of Section D.2.
Computational costs are reported in Section D.6.4.

\begin{table}[H]
\centering
\caption*{Optimizer settings of PSO, GA, SANN and GenSA. PSO, GA and SANN used these settings in both survival-design comparisons. PSO, GA and GenSA used them in the Simon benchmark comparison.}

\begin{tabular}{l>{\raggedright\arraybackslash}p{13cm}}
\toprule
Method & Settings\\
\midrule
PSO & \texttt{globpso} double-exponential PSO, swarm size 32, other constants at package defaults\\
GA & population 30, crossover probability 0.9, simulated binary crossover index 20, polynomial mutation index 20, mutation probability 1 per individual and $1/d$ per coordinate, tournament size 2, elitism fraction 0.05\\
SANN & \texttt{optim} SANN, starting temperature 1, 10 evaluations per temperature, proposal standard deviation 0.10 of each range\\
GenSA & \texttt{GenSA}, initial temperature 5230, visiting parameter 2.62, acceptance parameter $-5$, gradient-based local search off\\
\bottomrule
\end{tabular}
\end{table}

\subsection{D.2 Simon Two-Stage Design
Benchmarks}\label{d.2-simon-two-stage-design-benchmarks}

We evaluated BATON using Simon's two-stage design because its operating
characteristics can be calculated exactly and exhaustive enumeration
identifies the optimal design. This provides a benchmark for evaluating
optimization performance independently of Monte Carlo estimation error
in the reported operating characteristics. We considered 12 scenarios
spanning commonly used Phase II response probabilities and statistical
requirements (Simon 1989; Jung et al. 2004). The 12-scenario benchmark
and the repeated searches of Section D.3 used a BATON 0.3.0-series
build, whereas the optimizer comparisons used BATON 0.4.0 (Supplementary
Appendix F.1).

\subsubsection{Design Parameters and Decision
Model}\label{design-parameters-and-decision-model}

The BATON design and the \texttt{clinfun} comparator share a single
statistical model, the frequentist two-stage binomial design of Simon
(1989), with no prior or posterior component. For a true response rate
\(p\), stage 1 enrolls \(n_1\) patients and observes
\(X_1 \sim \text{Binomial}(n_1, p)\). The trial stops for futility if
\(X_1 \leq r_1\), and otherwise it enrolls a further
\(n_2 = N_{\max} - n_1\) patients, observes
\(X_2 \sim \text{Binomial}(n_2, p)\) independently of \(X_1\), and
declares efficacy only at the final analysis if \(X_1 + X_2 > r\) (there
is no interim efficacy stop). Type I error and power are exact binomial
functions of the design \((r_1, n_1, r, N_{\max})\): \[\begin{aligned}
\Pr(\text{efficacy}\mid p) &= \sum_{x_1 = r_1+1}^{n_1} \binom{n_1}{x_1} p^{x_1}(1-p)^{n_1-x_1}\,\Pr(X_2 > r - x_1 \mid p),\\
E[N\mid p] &= n_1 + (N_{\max}-n_1)\,\Pr(X_1 > r_1 \mid p),
\end{aligned}\] with type I error \(= \Pr(\text{efficacy}\mid p_0)\) and
power \(= \Pr(\text{efficacy}\mid p_1)\), where \(p_0\) and \(p_1\) are
the null and alternative response rates. These are evaluated exactly
with \texttt{pbinom} and \texttt{dbinom}, so the reported operating
characteristics carry no Monte Carlo error. In the 12-scenario
benchmark, Monte Carlo simulations enter only during the search, to
supply GP noise-variance estimates.

The two methods differ in how they search this common design space. The
comparator \texttt{clinfun::ph2simon} (Seshan and Whiting 2023)
enumerates the integer designs \((r_1, n_1, r, N_{\max})\) directly.
BATON optimizes a continuous reparameterization, searching the efficacy
and futility threshold levels \((\text{eff}, \text{fut})\) together with
\((n_1, N_{\max})\), where the levels map to Simon's integer boundaries
through the binomial quantiles
\(r_1 = F^{-1}_{B(n_1,p_1)}(\text{fut})-1\) and
\(r = F^{-1}_{B(N_{\max},p_0)}(\text{eff})\), where
\(F^{-1}_{B(n,p)}(u)\) is the smallest integer \(x\) with
\(\Pr\{\text{Binomial}(n, p) \leq x\} \geq u\). Because the quantile map
is many-to-one, intervals of \((\text{eff}, \text{fut})\) collapse to
the same integer boundaries, which gives a piecewise-constant objective.
The search bounds contain every Simon optimum reported here. They
exclude some feasible two-stage designs, none of which has a smaller
expected sample size under the null hypothesis than the Simon optimum in
the scenarios checked. Both methods therefore evaluate the same class of
statistical rules with the same exact operating characteristics. The
levels \((\text{eff}, \text{fut})\) are not posterior probabilities, and
they are distinct from the posterior-probability thresholds of the
EVOLVE survival application (Supplementary Appendix A).

Supplementary Table~\ref{tbl-simon-scenarios} lists the 12 scenarios.

\begin{table}[H]

\caption{\label{tbl-simon-scenarios}12 benchmark scenarios for Simon
two-stage validation.}

\centering{

\centering
\begin{tabular}{ccccc}
\toprule
Scenario & $p_0$ & $p_1$ & Type I error limit & Power requirement\\
\midrule
1 & 0.05 & 0.20 & 0.10 & 0.8\\
2 & 0.05 & 0.25 & 0.10 & 0.8\\
3 & 0.10 & 0.25 & 0.10 & 0.8\\
4 & 0.10 & 0.30 & 0.10 & 0.8\\
5 & 0.15 & 0.30 & 0.10 & 0.8\\
6 & 0.15 & 0.35 & 0.10 & 0.8\\
7 & 0.20 & 0.35 & 0.10 & 0.8\\
8 & 0.20 & 0.40 & 0.10 & 0.8\\
9 & 0.25 & 0.45 & 0.10 & 0.8\\
10 & 0.30 & 0.50 & 0.10 & 0.8\\
11 & 0.05 & 0.20 & 0.05 & 0.9\\
12 & 0.10 & 0.30 & 0.05 & 0.9\\
\bottomrule
\end{tabular}

}

\end{table}%

For each scenario, we computed the Simon optimal design by exhaustive
enumeration and ran BATON with a cap of 500 design evaluations within
fixed wide bounds (\(n_1 \in [5, 60]\), \(N_{\max} \in [15, 120]\), with
\([0.85, 0.999]\) for the efficacy threshold level and \([0.01, 0.30]\)
for the futility threshold level) that were not tailored to the Simon
optimum. Supplementary Table~\ref{tbl-simon-results} summarizes the
comparison.

\begin{table}[H]

\caption{\label{tbl-simon-results}BATON versus Simon's
minimum-expected-sample-size (\(E_0[N]\)) optimal design across 12
benchmark scenarios. The Simon-optimal design is the
\(E_0[N]\)-minimizing two-stage design obtained by exhaustive
enumeration; the reported ratio is BATON \(E_0[N]\) divided by the
Simon-optimal \(E_0[N]\). Both designs are written
\((r_1, n_1, r, N_{\max})\). The BATON integer boundaries \(r_1\) and
\(r\) follow from the threshold levels of the selected design through
the quantile map of Section D.2.}

\centering{

\begin{tabular}{cccccc>{\centering\arraybackslash}p{2.2cm}}
\toprule
Scenario & Simon design & BATON design & Simon $E_0[N]$ & BATON $E_0[N]$ & Ratio & Exact optimum recovered\\
\midrule
1 & (0, 9, 2, 24) & (0, 9, 2, 24) & 14.55 & 14.55 & 1.000 & $\checkmark$\\
2 & (0, 6, 2, 23) & (0, 6, 2, 23) & 10.50 & 10.50 & 1.000 & $\checkmark$\\
3 & (1, 13, 5, 34) & (1, 13, 5, 34) & 20.95 & 20.95 & 1.000 & $\checkmark$\\
4 & (0, 7, 3, 18) & (1, 11, 3, 18) & 12.74 & 13.12 & 1.030 & $\times$\\
5 & (3, 19, 8, 39) & (2, 16, 8, 38) & 25.32 & 25.65 & 1.013 & $\times$\\
6 & (1, 9, 5, 23) & (1, 11, 5, 22) & 14.61 & 16.59 & 1.135 & $\times$\\
7 & (2, 13, 12, 46) & (5, 23, 13, 50) & 29.45 & 31.24 & 1.061 & $\times$\\
8 & (2, 12, 7, 25) & (2, 11, 9, 32) & 17.74 & 19.03 & 1.073 & $\times$\\
9 & (4, 15, 9, 27) & (4, 15, 10, 30) & 18.76 & 19.70 & 1.050 & $\times$\\
10 & (5, 15, 12, 32) & (3, 12, 11, 28) & 19.73 & 20.12 & 1.020 & $\times$\\
11 & (1, 21, 4, 41) & (0, 14, 4, 41) & 26.66 & 27.83 & 1.044 & $\times$\\
12 & (2, 18, 6, 35) & (2, 18, 6, 35) & 22.53 & 22.53 & 1.000 & $\checkmark$\\
\textbf{Mean} & n/a & n/a & n/a & n/a & \textbf{1.036} & \textbf{4/12}\\
\bottomrule
\end{tabular}

}

\end{table}%

\begin{figure}[htb]

\centering{

\includegraphics[width=1\linewidth,height=\textheight,keepaspectratio]{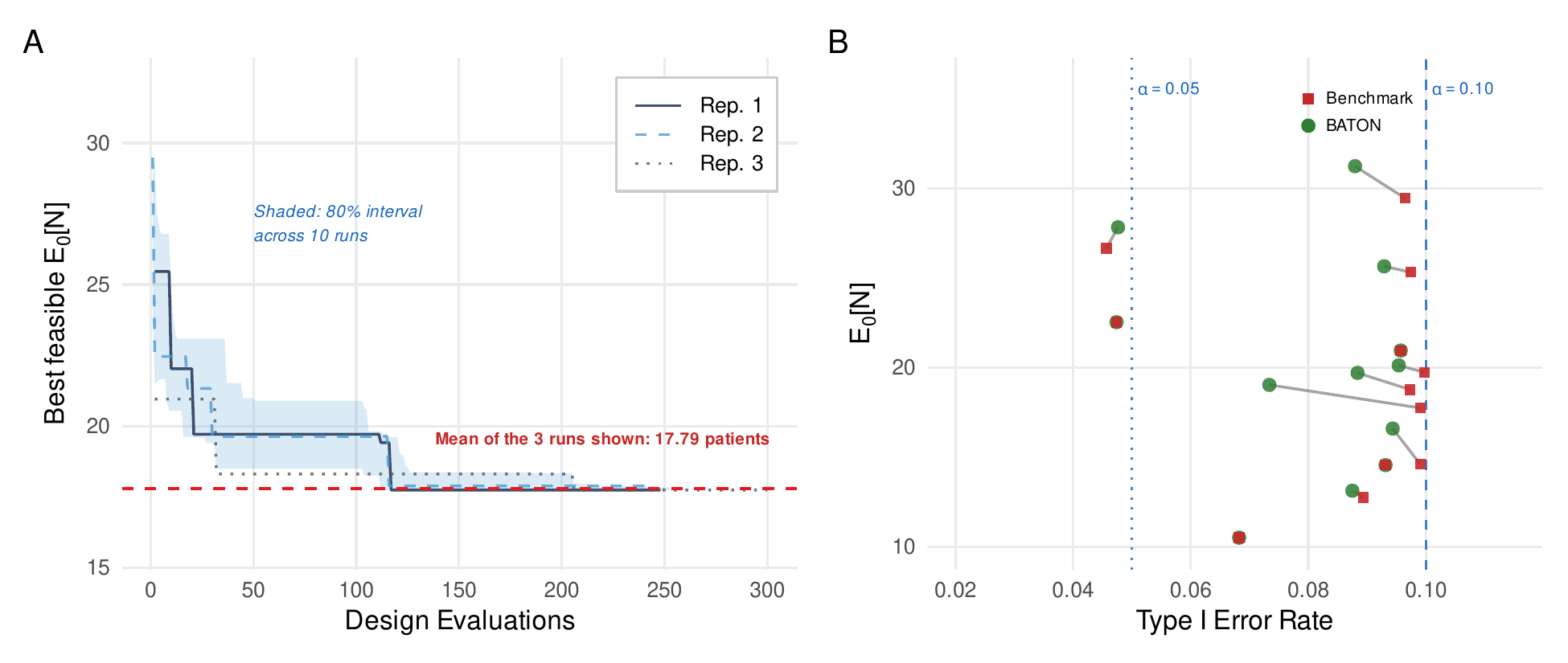}

}

\caption{\label{fig-simon-convergence-oc}Simon two-stage benchmarks. (A)
Three representative trajectories (lines) of the best \(E_0[N]\) among
designs satisfying the constraints against cumulative design
evaluations, with the shaded ribbon showing the 80\% interval across 10
independent searches, for the scenario with null response 0.20 and
alternative 0.40 within the narrow bounds of Section D.3. (B)
Simon-optimal (squares) and BATON (filled circles) designs for the 12
benchmark scenarios in (type I error rate, \(E_0[N]\)) space, with a
segment connecting the pair for each scenario. Vertical dashed and
dotted lines mark type I error rates of 0.10 and 0.05. All 12 pairs are
plotted. In the 4 scenarios where BATON returned the Simon design, the
two markers coincide and the segment has zero length. Operating
characteristics are computed exactly from the binomial distribution.}

\end{figure}

BATON satisfied both statistical constraints in all 12 scenarios and
recovered the Simon-optimal design in four (Supplementary
Table~\ref{tbl-simon-results}). The mean ratio of expected sample size
under the null to the enumerated optimum was 1.036, with a maximum of
1.135. Supplementary Figure~\ref{fig-simon-convergence-oc}(B) compares
the expected sample size under the null and type I error of the designs
obtained by BATON and exhaustive enumeration, and panel (A) shows the
repeated searches of Section D.3.

\subsubsection{Comparison with Other
Optimizers}\label{comparison-with-other-optimizers}

We compared BATON 0.4.0 with particle swarm optimization (PSO) (Kennedy
and Eberhart 1995), a genetic algorithm (GA) (Holland 1975), simulated
annealing (Kirkpatrick, Gelatt, and Vecchi 1983) and random search under
the common procedures of Supplementary Appendix D.6.1 on scenarios 3, 6,
11 of Supplementary Table~\ref{tbl-simon-scenarios}, with five seeds per
scenario, giving 15 searches per method. Simulated annealing in this
benchmark used the R package \texttt{GenSA} (Xiang et al. 2013) with the
configuration of Section D.1 and the feasibility-based scoring function
of Supplementary Appendix D.6.1. The survival-design comparisons of
Supplementary Appendix D.6 used the SANN method of the R function
\texttt{optim}. The operating characteristics are the exact binomial
values, and every method had a cap of 500 design evaluations. Every
method returned a design satisfying the exact constraints in every
search. The median ratio of \(E_0[N]\) to the enumerated minimum was
1.035 for BATON, against 1.045 (PSO), 1.067 (GA), 1.103 (GenSA), 1.164
(random search), and BATON came within 0.01 of the enumerated minimum
\(E_0[N]\) in 6 of 15 searches, against 2 (PSO), 0 (GA), 0 (GenSA), 1
(random search).

\subsection{D.3 Search Variability, GP Initialization and Covariance
Kernel}\label{d.3-search-variability-gp-initialization-and-covariance-kernel}

\subsubsection{Variability Across Independent
Searches}\label{variability-across-independent-searches}

To assess variability across independent searches, we applied BATON 10
times to the Simon scenario with null and alternative response
probabilities of 0.20 and 0.40, respectively, using identical search
settings and independent random-number seeds (2025--2034). The search
bounds were \([0.85, 0.999]\) for the efficacy threshold,
\([0.01, 0.30]\) for the futility threshold, \([8, 25]\) for \(n_1\) and
\([20, 50]\) for \(N_{\max}\). These bounds contain the Simon optimum
(\(n_1 = 12\), \(N_{\max} = 25\)) and are narrower than those of Section
D.2, and the evaluation budget of 300 design evaluations is smaller, so
these searches measure consistency across seeds rather than recovery of
an unknown optimum.

\begin{table}[H]

\caption{\label{tbl-reproducibility}Variability across 10 independent
BATON searches on the Simon scenario with null response 0.20 and
alternative 0.40 (narrow bounds). Operating characteristics are exact.
The SD row shows variability across search seeds, not Monte Carlo
error.}

\centering{

\begin{tabular}{ccccccc}
\toprule
Run & Seed & $E_0[N]$ & $N_{\max}$ & Power & Type I & Evaluations at stop\\
\midrule
1 & 2025 & 17.74 & 25 & 0.815 & 0.099 & 248\\
2 & 2026 & 17.89 & 29 & 0.813 & 0.089 & 244\\
3 & 2027 & 17.74 & 25 & 0.815 & 0.099 & 300\\
4 & 2028 & 17.89 & 29 & 0.813 & 0.089 & 252\\
5 & 2029 & 17.74 & 25 & 0.815 & 0.099 & 244\\
6 & 2030 & 17.74 & 25 & 0.815 & 0.099 & 300\\
7 & 2031 & 17.74 & 25 & 0.815 & 0.099 & 288\\
8 & 2032 & 17.74 & 25 & 0.815 & 0.099 & 300\\
9 & 2033 & 17.74 & 25 & 0.815 & 0.099 & 240\\
10 & 2034 & 17.74 & 25 & 0.815 & 0.099 & 232\\
\textbf{Mean} & n/a & \textbf{17.77} & \textbf{25.8} & \textbf{0.815} & \textbf{0.097} & \textbf{264.8}\\
\textbf{SD} & n/a & \textbf{0.06} & \textbf{1.7} & \textbf{0.001} & \textbf{0.004} & \textbf{28.4}\\
\bottomrule
\end{tabular}

}

\end{table}%

Across the 10 searches, expected sample size under the null ranged from
17.74 to 17.89 patients (SD 0.06), and all selected designs satisfied
the statistical constraints. Eight searches recovered the exact optimum,
and all 10 identified designs within 1\% of the optimum. Searches
terminated after 232--300 design evaluations (Supplementary
Table~\ref{tbl-reproducibility} and Supplementary
Figure~\ref{fig-simon-convergence-oc}(A)).

\subsubsection{Sensitivity to GP Lengthscale
Initialization}\label{sec-gp-initialization}

We assessed sensitivity to GP lengthscale initialization by comparing
the default DiceKriging initialization with initialization using
lengthscales estimated in the preceding GP fit. The reported
calibrations used the default DiceKriging initialization (Supplementary
Appendix C.1). For this assessment, previous-fit lengthscales were
supplied through the \texttt{parinit} argument of \texttt{km}.

The paired searches used identical initial designs, search bounds,
statistical constraints, evaluation budgets, Matérn-5/2 covariance
kernels and stopping criteria. Random-number streams for GP fitting were
matched between the two approaches and separated from those used for the
remaining search procedures, so the first GP fits agreed within pairs
and the later adaptive search paths could differ.

On exact Simon scenarios 3, 6, 11 of Supplementary
Table~\ref{tbl-simon-scenarios}, we ran 3 seed pairs per scenario, each
with 150 initial design evaluations, a 500-evaluation cap, batches of
four designs, one likelihood optimization start and an initial
population of 20. The mean (worst) ratios of \(E_0[N]\) to the
enumerated optimum were 1.039 (1.110) with default initialization and
1.041 (1.110) with previous-fit lengthscales. All 18 selected designs
met the exact constraints, and the integer design changed in 3 of 9
pairs (Supplementary Table~\ref{tbl-gp-initialization-binary}). The
likelihood optimizer reached its iteration limit in 286 of 2217 fits
with default initialization and 23 of 2187 fits initialized from
previous lengthscales.

\begin{table}[H]

\caption{\label{tbl-gp-initialization-binary}Paired GP
lengthscale-initialization sensitivity on exact Simon scenarios. Default
denotes the DiceKriging initialization used by BATON 0.4.0, and Previous
fit supplies the lengthscales of the preceding GP fit. Positive changes
indicate a larger expected sample size under the null.}

\centering{

\begin{tabular}{cc>{\raggedleft\arraybackslash}p{1.9cm}>{\raggedleft\arraybackslash}p{1.9cm}r>{\raggedleft\arraybackslash}p{1.9cm}>{\raggedleft\arraybackslash}p{1.9cm}}
\toprule
Scenario & Seed & Default $E_0[N]$ & Previous fit $E_0[N]$ & Change (\%) & Default $N_{\max}$ & Previous fit $N_{\max}$\\
\midrule
3 & 1001 & 21.477 & 21.477 & +0.00 & 32 & 32\\
3 & 1002 & 21.477 & 21.477 & +0.00 & 32 & 32\\
3 & 1003 & 22.230 & 22.238 & +0.04 & 42 & 33\\
6 & 1001 & 15.468 & 15.468 & +0.00 & 22 & 22\\
6 & 1002 & 16.209 & 16.209 & +0.00 & 27 & 27\\
6 & 1003 & 15.468 & 15.468 & +0.00 & 22 & 22\\
11 & 1001 & 26.944 & 26.661 & -1.05 & 42 & 41\\
11 & 1002 & 26.661 & 27.340 & +2.55 & 41 & 53\\
11 & 1003 & 26.661 & 26.661 & +0.00 & 41 & 41\\
\bottomrule
\end{tabular}

}

\end{table}%

For the EVOLVE single-arm Admissible criterion, we ran 3 paired
searches, each starting from a fresh Latin-hypercube design of 60
evaluations with the settings of Section C.3. All candidate designs and
acceptance-check outcomes were fixed before verification at 5 fresh
seeds with 50,000 simulated trials per design and hypothesis, and the
candidates form a separate certification family (Section D.5). All 6
searches returned a candidate that passed the five-seed acceptance
check. All three designs under each initialization approach were
certified (Supplementary Table~\ref{tbl-gp-initialization-evolve}). Mean
objective values were 12.08 with default initialization and 12.15 with
previous-fit lengthscales, in the patient units of Section C.2. Paired
changes in objective value, previous fit minus default, were -0.581
(0.017), +0.000 (0.000), +0.774 (0.010) in search-seed order, with Monte
Carlo standard errors in parentheses that retain the covariance of the
matched verification seeds.

Across both assessments, differences in objective value were modest.
Initialization from the preceding fit reduced the frequency with which
the likelihood optimizer reached its iteration limit, which occurred in
66 of 123 EVOLVE fits with default initialization and 15 of 117 fits
initialized from previous lengthscales. Because subsequent fits used
different adaptive training datasets, these results do not establish
improved model fit or predictive accuracy.

\begin{table}[H]

\caption{\label{tbl-gp-initialization-evolve}GP
lengthscale-initialization sensitivity for the EVOLVE single-arm
Admissible criterion. Objective value is the rescaled objective of
Section C.2. The power and type I error limits are simultaneous exact
one-sided Clopper--Pearson confidence limits (Section D.5) with
allocated noncoverage probability 0.05/12 per statement, using 50,000
trials per design and hypothesis. Default and Previous fit denote the
initialization choices. Search seeds identify the paired searches.}

\centering{

\begin{tabular}{clrr>{\raggedleft\arraybackslash}p{1.6cm}>{\raggedleft\arraybackslash}p{1.9cm}>{\raggedleft\arraybackslash}p{1.9cm}>{\raggedright\arraybackslash}p{2.1cm}}
\toprule
Seed & Initialization & $N_{\max}$ & $E_0[N]$ & Objective value & Power, lower confidence limit & Type I error, upper confidence limit & Certification status\\
\midrule
5010001 & Default & 32 & 13.069 & 12.001 & 0.8625 & 0.0406 & Certified\\
5010001 & Previous fit & 31 & 12.874 & 11.420 & 0.8552 & 0.0321 & Certified\\
5030001 & Default & 30 & 16.366 & 12.683 & 0.9721 & 0.0580 & Certified\\
5030001 & Previous fit & 30 & 16.366 & 12.683 & 0.9721 & 0.0580 & Certified\\
5050001 & Default & 31 & 13.155 & 11.561 & 0.8225 & 0.0063 & Certified\\
5050001 & Previous fit & 30 & 15.669 & 12.335 & 0.9280 & 0.0255 & Certified\\
\bottomrule
\end{tabular}

}

\end{table}%

\subsubsection{Sensitivity to the Covariance
Kernel}\label{sec-kernel-sensitivity}

We assessed sensitivity to the covariance kernel of the objective and
constraint surrogates by repeating the searches with the Matérn-3/2 and
squared-exponential kernels (DiceKriging \texttt{covtype} values
\texttt{matern3\_2} and \texttt{gauss}) in place of the reference
Matérn-5/2 kernel (Supplementary Appendix C.1). The purpose of this
assessment is to examine kernel sensitivity, not to select a kernel or
to replace the reported calibrations. Within each set of matched
searches, the three kernels shared the initial designs, GP
initialization, simulation settings, evaluation budgets, candidate
selection and stopping rules. The initial designs and their simulation
seeds are fixed by the search seed before any surrogate is fitted, so
the initial evaluations were identical across kernels.

On exact Simon scenarios 3, 6 and 11 we ran three seeds per scenario and
kernel with the settings of the GP initialization assessment above,
whose default-initialization searches form the Matérn-5/2 arm. For the
EVOLVE single-arm Admissible criterion we ran three search seeds per
kernel, again with the default-initialization searches above as the
Matérn-5/2 arm, and verified each design at the same five withheld seeds
with 50,000 simulated trials per design and hypothesis. For the
between-arm Admissible criterion we ran three search seeds per kernel
with the settings of the Scenario B Admissible searches (Supplementary
Appendix C.1), using GP random-number streams separated from those of
the remaining search procedures, so these searches are distinct from
those behind the reported designs. Each design was verified at ten
withheld seeds with 100,000 simulated trials per design and hypothesis.
For each of the two survival-design problems, the nine designs form a
separate certification family of 18 statements, each with allocated
noncoverage probability \(0.05/18\) (Section D.5).

The relative performance of the covariance kernels varied across
calibration problems and individual searches. The Matérn-3/2 kernel gave
the lowest mean objective value in all three problems, lower than the
reference kernel by 1.2\%, 4.6\% and 1.8\% for the Simon, Scenario A and
Scenario B problems. Its objective value was lower than that of the
reference kernel in all 6 paired survival-design searches, whereas on
the Simon scenarios its ratio to the optimum was lower in 5, higher in 2
and equal in 2 of 9 pairs. The squared-exponential kernel gave a higher
ratio to the optimum than the reference kernel in 8 of 9 Simon pairs,
lower objective values in all 3 Scenario A pairs, and a higher, a lower
and an identical design in the three Scenario B pairs. All 27 designs
selected in the Simon searches met the power and type I error
constraints, computed exactly, and all 18 survival designs were
certified. All Scenario A searches passed the five-seed acceptance
check, as did all Matérn-3/2 and squared-exponential Scenario B
searches, whereas two of the three Matérn-5/2 Scenario B searches did
not, although their designs were certified.

These results indicate that kernel specification can affect optimization
performance without compromising constraint satisfaction in the settings
examined. We retain the Matérn-5/2 kernel as the reference specification
rather than selecting a kernel on the basis of these comparisons, and
systematic selection of the covariance kernel remains a direction for
future work.

\begin{table}[H]
\centering
\small
\caption*{Covariance-kernel sensitivity. Simon ratio is the mean (worst) ratio of $E_0[N]$ to the enumerated optimum over nine searches. A and B objective are mean verified objective values of the Admissible criterion over three searches for Scenarios A and B, in the units of Section C.2. Certified counts designs certified within the kernel family of Section D.5, and accepted counts searches whose design passed the five-seed acceptance check.}

\begin{tabular}{lrrrrr}
\toprule
Kernel & Simon ratio & A objective & A certified & B objective & B certified (accepted)\\
\midrule
Mat\'ern-5/2 & 1.039 (1.110) & 12.08 & 3/3 & 50.09 & 3/3 (1/3)\\
Mat\'ern-3/2 & 1.026 (1.135) & 11.52 & 3/3 & 49.17 & 3/3 (3/3)\\
Squared exponential & 1.138 (1.223) & 11.59 & 3/3 & 50.57 & 3/3 (3/3)\\
\bottomrule
\end{tabular}
\end{table}

\subsection{D.4 Comparison Across Sample-Size
Criteria}\label{d.4-comparison-across-sample-size-criteria}

Throughout this appendix, a design dominates another on
\((N_{\max}, E_0[N])\) if it is no larger on either measure and strictly
smaller on at least one. Empirical comparisons use estimates of these
quantities, and Supplementary Appendix C.2 gives the formal definition
of the nondominated set and the limits of comparisons that do not
characterize a complete frontier.

\subsubsection{Representative Design
Selection}\label{representative-design-selection}

Five independent searches were conducted for each of the three primary
Scenario B criteria. Supplementary Table~\ref{tbl-t1-restarts}
summarizes the variability in maximum and expected sample size across
searches, together with the number of designs passing the acceptance
check. Representative designs were selected using the rule in
Supplementary Appendix C.3, which takes the eligible design with the
smallest standardized distance \(D_u\) from the across-search means of
\(N_{\max}\) and the gate estimate of \(E_0[N]\). We chose this rule to
characterize typical search outcomes and to reduce the influence of an
unusually favorable result from one search, and we specified it before
the reported calibration searches. Selection across searches is
specified by the user and is not part of the BATON package. For Minimax
the two designs nearest the mean failed the five-seed acceptance check,
so the next nearest eligible design was selected.

\begin{table}[H]

\caption{\label{tbl-t1-restarts}Variability across the five independent
searches for each primary Scenario B between-arm criterion. \(N_{\max}\)
is the maximum sample size and \(E_0[N]\) the validation-gate estimate
for each search's selected design (\(R = 10,000\)), summarized as mean
(standard deviation) and range. The acceptance-check column counts
searches whose design satisfied both constraints at all five
acceptance-check seeds (Supplementary Appendix C.3). The last column
gives the gate estimates of the representative design, selected among
eligible designs as the one with the smallest standardized distance
\(D_u\) (Supplementary Appendix C.3). Its verification estimates differ
slightly (Supplementary Appendix D.5) and are in main-text Table 4.}

\centering{

\begin{tabular}{lcccc>{\centering\arraybackslash}p{1.9cm}>{\centering\arraybackslash}p{2.9cm}}
\toprule
Criterion & $N_{\max}$ & $N_{\max}$ range & $E_0[N]$ & $E_0[N]$ range & Passed acceptance check & Selected design, gate estimates $(N_{\max}, E_0[N])$\\
\midrule
$H_0$-Optimal & 101.8 (9.7) & 88--115 & 59.2 (1.5) & 58.1--61.7 & 3 of 5 & 103, 58.8\\
Admissible & 88.4 (4.1) & 83--92 & 65.9 (3.1) & 63.3--69.8 & 4 of 5 & 91, 64.0\\
Minimax & 84.8 (1.6) & 82--86 & 72.9 (3.0) & 70.8--77.7 & 2 of 5 & 86, 70.8\\
\bottomrule
\end{tabular}

}

\end{table}%

The representative design did not necessarily have the smallest
estimated objective value among eligible designs. In particular, two
eligible designs from the Admissible searches had lower maximum or
expected sample size than the representative design without increasing
the other quantity. One of them, at \((N_{\max}, E_0[N]) = (85, 63.77)\)
against \((91, 63.95)\) for the representative, also had a lower
Admissible objective value (47.00 against 50.82). These comparisons are
based on validation-gate estimates, and the alternative designs were not
independently verified. The complete individual search records are
available in the reproducibility materials.

\subsubsection{Comparison of Certified
Designs}\label{comparison-of-certified-designs}

Two further between-arm weightings were calibrated with a single search
each, Admissible-N (\(w_N = 0.75\)) and a balanced-weight design
searched with the weights of the Fleming-style balanced criterion of
main-text Table 2 (\(w_N = 0\), \(w_0 = w_1 = 0.5\)) and the
\(\epsilon = 0.01\) regularizer of Supplementary Appendix C.2. Both were
certified (Section D.5). The main-text Table 4 Minimax design
(\(N_{\max} = 86\), \(E_0[N] = 70.8\)) dominates Admissible-N
(\(N_{\max} = 87\), \(E_0[N] = 74.2\), higher by 3.42 with Monte Carlo
standard error 0.06). The balanced-weight design (\(N_{\max} = 85\),
\(E_0[N] = 66.9\)) dominates both the Minimax design, with an
\(N_{\max}\) smaller by 1 and an \(E_0[N]\) lower by 3.95 (standard
error 0.07), and Admissible-N. It does not dominate the Admissible
design (\(N_{\max} = 91\), \(E_0[N] = 63.9\)), which has the lower
\(E_0[N]\). The balanced-weight design's expected sample size under the
alternative (79.6) was also lower than that of the Admissible (83.8) and
Minimax (81.5) designs.

Supplementary Table~\ref{tbl-d3-own-loss} compares objective values
across criteria. The balanced-weight design has a lower Admissible
objective value than the reported Admissible design (48.54 against
50.78, Monte Carlo standard error of the difference 0.033) and a lower
Minimax objective value than the reported Minimax design (85.35 against
86.36). It was searched under its own criterion and is reported here
rather than in main-text Table 4, which lists the three primary
criteria.

\begin{table}[H]

\caption{\label{tbl-d3-own-loss}Objective value of each reported design
(rows) under the objective of each criterion (columns), using the
implemented objectives of Supplementary Appendix C.2 at the verification
estimates. The columns are on different scales, so only comparisons
within a column are meaningful. The Scenario A Minimax search used the
higher event bound in main-text Table 1.}

\centering{

\centering\begingroup\fontsize{9}{11}\selectfont

\begin{tabular}{llrrr}
\toprule
Scenario & Reported design & $H_0$-Optimal objective & Admissible objective & Minimax objective\\
\midrule
A & $H_0$-Optimal & 11.22 & 11.08 & 32.09\\
A & Admissible & 13.24 & 11.14 & 30.12\\
A & Minimax & 21.32 & 15.22 & 30.17\\
\addlinespace
B & $H_0$-Optimal & 59.16 & 55.93 & 103.18\\
B & Admissible & 63.61 & 50.78 & 91.29\\
B & Minimax & 70.41 & 51.13 & 86.36\\
\bottomrule
\end{tabular}
\endgroup{}

}

\end{table}%

In Scenario B each of the three primary designs (\(H_0\)-Optimal,
Admissible and Minimax) has the smallest objective value in its own
column among the three primary designs. In Scenario A, the
\(H_0\)-Optimal design has a lower Admissible objective value than the
Admissible design, by 0.06 (Monte Carlo standard error 0.017), and the
Admissible design has a lower Minimax objective value than the Minimax
design, by 0.05 (standard error 0.0002, which includes the \(E_1[N]\)
term of the Minimax objective). The first reversal occurs between the
validation-gate estimates used for selection, at which the Admissible
design had the lower Admissible objective value (11.10 against 11.15),
and the independent verification estimates. The second reflects
criterion-specific search bounds, because the Admissible design's
minimum event requirement falls below the lower bound imposed during the
Minimax search (main-text Table 1). The higher requirement limits
opportunities for early futility stopping, consistent with the Minimax
design's higher \(E_0[N]\) and power.

After the five primary Scenario B Admissible searches, an additional
search initialized from designs obtained under the other criteria
produced an alternative Admissible candidate, which failed certification
at fresh verification seeds. The representative selected under the
prespecified rule was retained as the reported Admissible design after
the verification results for both candidates were available, and Section
D.5 accounts for both outcomes.

\subsection{D.5 Statistical Verification and
Certification}\label{sec-multiseed}

Main-text Section 3.4 and Supplementary Appendix C.3 describe the
general verification method, which applies exact one-sided
Clopper-Pearson limits with a Bonferroni adjustment within each
certification family at simulation seeds not used in search or candidate
selection. As defined in main-text Section 3.4, a certification family
comprises the confidence statements used to assess constraint
satisfaction for a specified collection of designs, with one one-sided
statement for each constraint of each design. The collection includes
every design whose verification results informed the reported
conclusion. Each statement has an allocated noncoverage probability, and
its confidence level is one minus that probability. The allocated
noncoverage probabilities of the statements in a family sum to at most
0.05, the familywise noncoverage probability bound, so the probability
of falsely certifying any design in the family on any constraint is at
most 0.05 under the simulation model and scenarios considered. In the
reported assessments using equal allocation, each allocated noncoverage
probability is 0.05 divided by a divisor no smaller than the number of
statements in the family. The divisor equals the number of statements
except where stated below. Adjusting separately for each design controls
the probability of false certification for that design, but not across
designs. To bound the probability of any false certification in
conclusions about several designs, such as the numbers of certified
designs in the optimizer comparisons, we adjust across the corresponding
certification family. The following table summarizes the certification
families. The simultaneous confidence statements apply separately within
the specified certification families, subject to the conditions
described below. We applied no combined familywise procedure, so we make
no joint 95\% statement across families or across all reported analyses.

\begin{table}[!htbp]
\centering
\caption*{Certification families for the designs and comparisons of Supplementary Appendices D and E.}

\begin{tabular}{>{\raggedright\arraybackslash}p{7.8cm}>{\raggedright\arraybackslash}p{8cm}}
\toprule
Analysis & Certification specification\\
\midrule
Six primary single-arm and between-arm designs & Prespecified family of 12 statements, allocated noncoverage probability $0.05/24$ each\\
Additional Scenario B Admissible candidate (Section D.4) & Two statements from fresh verification simulations, allocated noncoverage probability $0.05/24$ each, included in the primary family\\
Two additional between-arm designs (Section D.4) & Separate prespecified family of 4 statements, allocated noncoverage probability $0.05/4$ each\\
Retrospective common assessment of the eight designs & 16 statements, allocated noncoverage probability $0.05/28$ each\\
Four seamless designs (Supplementary Appendix E.2) & Separate family of 20 statements covering power, type I error, between-arm type I error and both conversion constraints\\
GP initialization comparison (Section D.3) & Separate family of 12 statements\\
Covariance-kernel comparison (Section D.3) & Separate families of 18 statements for each of Scenarios A and B\\
Scenario A optimizer comparison (Section D.6.2) & Retrospective families of 50 and 92 statements\\
Scenario B optimizer comparison (Section D.6.3) & Prespecified family of 160 statements, expanded to 190 and 196 statements to include the grid searches\\
\bottomrule
\end{tabular}
\end{table}

\textbf{Single-arm and between-arm designs.} The eight single-arm and
between-arm designs (main-text Tables 3 and 4 and the two additional
designs of Section D.4) were verified at seeds 900001 to 900005 for
Scenario A and 900001 to 900010 for Scenario B with 50,000 and 100,000
trials per design and hypothesis, pooled over these seeds. The six
primary designs form a family of 12 statements, and the two additional
designs form a separate family of 4 statements. The verification plan
fixed both families and their allocated noncoverage probabilities before
the corresponding verification simulations. Each statement of the two
additional designs has allocated noncoverage probability 0.05/4. Each
statement of the six primary designs has allocated noncoverage
probability 0.05/24, so the allocated probabilities of that family sum
to 0.025. The divisor of 24 was carried forward from an earlier
verification plan covering 24 confidence statements, including 12 for
the seamless designs, and was retained after the seamless designs were
assigned to a separate certification family. The limits reported in
Supplementary Table~\ref{tbl-t1-cert} use the retrospective common
allocated noncoverage probability 0.05/28 for all 16 power and type I
error statements, where 28 is the sum of the two prospective divisors.
This allocation is more stringent than both prospective allocations, and
certification results are unchanged under it.

\textbf{Selection of the Scenario B Admissible Design.} The Scenario B
Admissible design was adopted after the verification results for both
the representative and the additional candidate of Section D.4 were
available, so we do not claim that verification was independent of the
final design selection. The family of the six primary designs therefore
also contains the two statements of the additional candidate. That
candidate was first evaluated at the verification seeds of the other
designs. Because its identity depended on those simulation results, only
its evaluation at fresh seeds 950001--950010, with allocated noncoverage
probability 0.05/24 for each of its two statements, enters the family.
The allocated noncoverage probabilities of the 14 statements sum to
14(0.05/24) \(\le\) 0.030. The starting designs for the additional
search were specified after the first verification results were
available and before that search ran. The calculation covers the choice
to skip this search or to run it with those starting designs, and
candidates that different starting designs could have produced are
outside its scope. The additional candidate met the type I error
requirement and missed the power requirement.

\textbf{Scenario A optimizer comparison.} The Scenario A comparison was
verified under a pointwise rule fixed before its searches, a separate
one-sided 95\% normal-approximation limit on each of power and type I
error at the pooled verification counts, which makes no simultaneous
statement. Certification status for Scenario A applies retrospective
exact Clopper-Pearson limits to the same counts, simultaneous over the
two statements of each of the 25 designs selected under the primary
candidate-selection procedure, a family of 50 statements, each with
allocated noncoverage probability \(0.05/50\). This family was defined
after the pointwise results were known, and each design was selected
before its verification simulations. The comparator searches were first
run with a smaller evaluation budget (Section D.6.1), and one BATON
search produced an additional candidate under another
candidate-selection procedure. The expanded retrospective family of 92
statements covers both sets of comparator searches and this additional
candidate. It accounts for either choice of comparator searches,
provided that candidate generation in both sets did not depend on
verification outcomes, which is supported by the documented search
procedures and the common evaluation-budget requirement of Section
D.6.1. The certification conclusions for every reported candidate are
unchanged at 92 statements and under the Scenario B adjustment for 160
statements.

\textbf{Scenario B optimizer comparison.} The family specified before
the Scenario B searches allows up to 80 selected designs, with two
one-sided statements per design for power and type I error, giving 160
statements, each with allocated noncoverage probability \(0.05/160\).
This conservative adjustment is retained although fewer distinct designs
were selected. The grid searches were added after the family was
specified. The prospective family is retained for the primary
comparison, and the expanded families of 190 and 196 statements include
the grid designs. Certification results, including the certification of
each grid design, are unchanged at family sizes 160, 190, 196, so the
certification terminology for the grid designs in main-text Table 5
refers to a family that includes them.

\textbf{Certification results for the single-arm and between-arm
designs.} Every design met its constraints at its simultaneous limits
(Supplementary Table~\ref{tbl-t1-cert}). The smallest margins are those
of the between-arm \(H_0\)-Optimal design, whose power lower limit
0.8008 is 0.0008 above 0.80, and of the balanced-weight design, whose
type I upper limit 0.0976 is 0.0024 below 0.10. Among the six designs of
main-text Tables 3 and 4, the largest type I error upper limit is 0.0964
(between-arm Minimax), 0.0036 below the cap. Each design was fixed
before its verification simulations. Supplementary Appendix F.1 gives
the build and worker count, and per-seed estimates are available in the
reproducibility materials.

\setlength{\tabcolsep}{4pt}

\begin{table}[H]

\caption{\label{tbl-t1-cert}Verification and certification of the
single-arm and between-arm designs. Estimates are pooled over the
verification seeds, and limits are simultaneous exact one-sided
Clopper-Pearson limits with the retrospective common allocated
noncoverage probability 0.05/28 (Section D.5). \(E_0[N]\) is shown with
its Monte Carlo standard error.}

\centering{

\begin{tabular}{llcc>{\centering\arraybackslash}p{1.25cm}>{\centering\arraybackslash}p{1.2cm}>{\centering\arraybackslash}p{1.25cm}c}
\toprule
Design type & Criterion & $N_{\max}$ & Power & Power lower limit & Type I error & Type I upper limit & $E_0[N]$ (MCSE)\\
\midrule
Single-arm (Sc. A) & $H_0$-Optimal & 32 & 0.8214 & 0.8163 & 0.0141 & 0.0157 & 11.22 (0.021)\\
Single-arm (Sc. A) & Admissible & 30 & 0.8609 & 0.8563 & 0.0154 & 0.0171 & 13.28 (0.026)\\
Single-arm (Sc. A) & Minimax & 30 & 0.9605 & 0.9579 & 0.0123 & 0.0138 & 21.45 (0.014)\\
Between-arm (Sc. B) & $H_0$-Optimal & 103 & 0.8045 & 0.8008 & 0.0824 & 0.0849 & 59.23 (0.087)\\
Between-arm (Sc. B) & Admissible & 91 & 0.8101 & 0.8064 & 0.0863 & 0.0889 & 63.87 (0.045)\\
Between-arm (Sc. B) & Minimax & 86 & 0.8167 & 0.8131 & 0.0937 & 0.0964 & 70.80 (0.048)\\
Between-arm (Sc. B) & Admissible-N & 87 & 0.8145 & 0.8109 & 0.0935 & 0.0962 & 74.22 (0.033)\\
Between-arm (Sc. B) & Balanced-weight & 85 & 0.8117 & 0.8081 & 0.0949 & 0.0976 & 66.86 (0.049)\\
\bottomrule
\end{tabular}

}

\end{table}%

\setlength{\tabcolsep}{6pt}

Supplementary Table~\ref{tbl-headline-params} lists the parameter vector
of each single-arm and between-arm design, the vectors certified in
Supplementary Table~\ref{tbl-t1-cert}.

\begin{table}[H]

\caption{\label{tbl-headline-params}Parameter vectors of the single-arm
(main-text Table 3) and between-arm (main-text Table 4) designs and of
the two further between-arm weightings of Supplementary Appendix D.4,
read from the stored search results and rounded for display.
Verification and certification in Supplementary Table~\ref{tbl-t1-cert}
used the stored full-precision vectors, which are provided in the
reproducibility materials. Symbols as in main-text Table 1: single-arm
designs use the futility margin \(\delta\) (months) and count
\(e_{\min}\) events on the experimental arm; between-arm designs use the
hazard-ratio margin \(\delta_{HR}\), define \(N_{\max}\) as total
enrollment and count \(e_{\min}\) per arm. \(\Delta t\) is in months.
\(K\) is the number of piecewise-exponential intervals.}

\centering{

\begin{tabular}{llcccccccc}
\toprule
Design type & Criterion & $p_E$ & $p_F$ & $N_{\max}$ & $e_{\min}$ & $\delta$ or $\delta_{HR}$ & $\Delta t$ & $\psi$ & $K$\\
\midrule
Single-arm (Sc. A) & $H_0$-Optimal & 0.894 & 0.346 & 32 & 3 & 0.73 & 1.29 & 0.22 & 8\\
Single-arm (Sc. A) & Admissible & 0.893 & 0.279 & 30 & 4 & 0.66 & 2.26 & 0.36 & 8\\
Single-arm (Sc. A) & Minimax & 0.974 & 0.403 & 30 & 11 & 0.89 & 2.03 & 0.45 & 9\\
Between-arm (Sc. B) & $H_0$-Optimal & 0.950 & 0.372 & 103 & 11 & 0.034 & 1.01 & 0.31 & 15\\
Between-arm (Sc. B) & Admissible & 0.956 & 0.601 & 91 & 15 & 0.206 & 3.24 & 0.48 & 9\\
Between-arm (Sc. B) & Minimax & 0.965 & 0.376 & 86 & 18 & 0.026 & 5.72 & 0.42 & 12\\
Between-arm (Sc. B) & Admissible-N & 0.969 & 0.232 & 87 & 22 & 0.007 & 6.41 & 0.40 & 14\\
Between-arm (Sc. B) & Balanced-weight & 0.975 & 0.337 & 85 & 16 & 0.029 & 4.17 & 0.46 & 15\\
\bottomrule
\end{tabular}

}

\end{table}%

\subsection{D.6 Comparison with Other Optimizers}\label{sec-appendix-F7}

This section compares BATON 0.4.0 with particle swarm optimization
(PSO), a genetic algorithm (GA), simulated annealing (SANN) and random
search on the adaptive survival calibration problems motivated by
EVOLVE. Random search is reported for Scenario A, and grid search at two
resolutions is reported for Scenario B. An additional analysis evaluates
PSO, GA and SANN without statistical constraints (Section D.6.3).

\subsubsection{D.6.1 Optimization Settings and
Procedures}\label{d.6.1-optimization-settings-and-procedures}

Within each calibration problem, all optimization methods used the same
trial simulator, objective function, parameter bounds and statistical
constraints, and the procedures of Section D.1. Objective values were
calculated using the implemented sample-size objectives of Supplementary
Appendix C.2 in patient units, evaluated at the pooled verification
estimates. Comparator searches used fixed evaluation budgets of 123
designs for Scenario A, the largest number of design evaluations in
BATON's five Scenario A searches, and 282 designs for Scenario B. The
Scenario B budget was fixed before the comparator searches and exceeds
the 186 to 249 design evaluations of BATON's five Scenario B searches.
Each PSO, GA and SANN search used its full budget, whereas BATON used
its computational convergence criteria and evaluation cap (Supplementary
Appendix C.5). The coarse Scenario B grid completed its lattice of 256
designs within the same cap of 282 evaluations, with 2 levels on each of
the 8 parameters that enter between-arm decisions and one level on the
median-scale futility margin, which does not.

The Scenario A comparator searches were initially run with a cap of 111
design evaluations, below BATON's largest realized number of 123. We
repeated these searches with 123 design evaluations to ensure comparable
evaluation budgets. We report the repeated searches, which changed only
the evaluation cap. All 20 initial comparator searches met the pointwise
verification rule fixed before the searches. Section D.5 describes the
expanded certification family that covers both sets of searches.

\textbf{Constraint handling.} Each method uses its own
constraint-handling procedure, applied to the same constraint thresholds
and estimated operating characteristics. PSO (the R package
\texttt{globpso} (Chen and Chen 2025), the optimization engine employed
by GBOP2 (Fang et al. 2025)), GA (the R package \texttt{GA} (Scrucca
2013)) and simulated annealing (the SANN method of the R function
\texttt{optim} (R Core Team 2025; Bélisle 1992) in the survival-design
comparisons and the R package \texttt{GenSA} (Xiang et al. 2013) in the
Simon benchmark comparison) do not natively accommodate these
statistical constraints. Their implementations incorporate the
constraints using scoring functions based on the feasibility rules of
Deb (2000). The total normalized constraint violation of a design
\(\boldsymbol{\theta}\) is

\[
v(\boldsymbol{\theta}) = \frac{[(1 - \beta + b) - \widehat{\Psi}_1(\boldsymbol{\theta}; R_{\text{low}})]_+}{1 - \beta + b} + \frac{[\widehat{\Psi}_2(\boldsymbol{\theta}; R_{\text{low}}) - (\alpha - b)]_+}{\alpha - b},
\]

where \([x]_+ = \max(0, x)\), \(\widehat{\Psi}_1\) and
\(\widehat{\Psi}_2\) are the estimated power and type I error,
\(1 - \beta\) and \(\alpha\) are the original power and type I error
thresholds (main-text Section 3.1), and \(b\) is the search buffer of
Supplementary Appendix C.3. The survival-design comparisons use these
tightened thresholds. The Simon benchmark comparison uses the original
thresholds (\(b = 0\)) and the exact binomial operating characteristics.
A design with \(v(\boldsymbol{\theta}) = 0\), called feasible in this
subsection, receives its objective value (estimated in the
survival-design comparisons and exact in the Simon benchmark), whereas
an infeasible design receives the score
\(A + 1 + v(\boldsymbol{\theta})\). For PSO, SANN and GenSA,
\(A = N_{\text{hi}}\), the upper search bound of the maximum sample size
(Supplementary Appendix C.2), which bounds the feasible objective
values. For GA, \(A\) is the largest feasible objective value in the
current population, or zero if no feasible design is present. The
population-dependent anchor is that of the genetic-algorithm formulation
of Deb (2000), and the fixed anchor is our adaptation of these rules for
PSO, SANN and GenSA. These scoring functions require no tunable penalty
coefficient and rank feasible designs ahead of infeasible designs, with
infeasible designs ordered by violation.

PSO and GA use these scores only to compare designs, in the updates of
each particle's best design and the swarm's best design and in
tournament selection and elitism, respectively. SANN and GenSA
additionally use score differences in determining acceptance
probabilities. Consequently, simulated annealing may accept transitions
from feasible to infeasible designs, and the feasibility-based ranking
does not imply that the search trajectory remains within the feasible
region. Candidate selection is performed subsequently using the
statistical constraints and the accumulated design evaluations (Section
D.1). BATON models the constraints with Gaussian-process surrogates and
uses the product-form feasibility probability in its acquisition
(Supplementary Appendix C).

\subsubsection{D.6.2 Single-Arm Designs (Scenario
A)}\label{d.6.2-single-arm-designs-scenario-a}

We compared the optimization methods on the Scenario A Admissible
calibration problem (main-text Table 3) using five independent searches
per method at search seeds 1001 to 1005, with the simulator of the
reported designs (Supplementary Appendix F.1). Selected designs were
independently evaluated at verification seeds 9001 to 9005, using 50,000
simulated trials per hypothesis in total.

All 25 selected designs satisfied the pointwise verification
requirements specified before the runs. Under the simultaneous
confidence limits described in Section D.5, 24 designs were certified,
with one unresolved design selected by SANN. BATON attained the smallest
mean objective value among certified designs (11.16), followed by SANN
(13.06), PSO (14.09), random search (16.77) and GA (17.20)
(Supplementary Table~\ref{tbl-scenA-summary}). Random search produced a
certified design in every search, but its best certified objective value
(13.60) exceeded the largest certified BATON objective value (11.74).

SANN identified designs with lower objective values than BATON at four
of the five search seeds but exhibited greater variability across
searches. Its smallest objective value was 9.76, with estimated power of
0.8040 (40,199 efficacy declarations in 50,000 trials), a pointwise
lower limit of 0.8011 and a simultaneous lower limit of 0.7984, so these
simulations establish neither satisfaction nor violation of the power
constraint at the simultaneous confidence level. Including this
unresolved design, the mean objective value across its five searches was
12.40. Supplementary Table~\ref{tbl-scenA-runs} reports the individual
search results.

Designs with lower objective values for this problem lie near a corner
of the search space, at the lower bounds of \(N_{\max}\), \(e_{\min}\)
and the time between interim analyses, and exploration of this region
depends on the sampled candidate pools (Candidate Generation,
Supplementary Appendix C.4). SANN reached this corner once, in its
unresolved search. The objective includes \(N_{\max}\) and \(E_0[N]\)
only and does not reflect the operational burden of frequent interim
analyses.

\begin{table}[H]

\caption{\label{tbl-scenA-summary}Scenario A comparison by method under
the primary candidate-selection procedure, with five independent
searches per method and a cap of 123 design evaluations per comparator
search. Certified counts searches whose selected design was certified
under the simultaneous limits of Section D.5. Objective value is the
mean and range over certified designs. Simulated trials per search are
millions of simulated trials per hypothesis used for search, candidate
selection and verification.}

\centering{

\begin{tabular}{lc>{\centering\arraybackslash}p{4.6cm}>{\centering\arraybackslash}p{4.2cm}}
\toprule
Method & Certified & Objective value of certified designs, mean [range] & Simulated trials per search (millions per hypothesis)\\
\midrule
BATON & 5/5 & 11.16 [10.76, 11.74] & 0.511--0.619\\
PSO & 5/5 & 14.09 [13.56, 14.49] & 0.519\\
GA & 5/5 & 17.20 [11.36, 25.43] & 0.519\\
SANN & 4/5 & 13.06 [10.52, 19.46] & 0.519\\
Random search & 5/5 & 16.77 [13.60, 18.71] & 0.519\\
\bottomrule
\end{tabular}

}

\end{table}%

\begin{table}[H]

\caption{\label{tbl-scenA-runs}Scenario A comparison, individual
searches under the primary candidate-selection procedure. Design
coordinates of the selected design (\(N_{\max}\), \(e_{\min}\) and \(K\)
as in main-text Table 1), objective value, power and type I error pooled
over 50,000 verification trials per hypothesis, simultaneous lower limit
for power and certification status (Section D.5).}

\centering{

\begingroup\renewcommand{\arraystretch}{1.15}

\begin{tabular}{lccc>{\centering\arraybackslash}p{1.8cm}c>{\centering\arraybackslash}p{1.6cm}>{\centering\arraybackslash}p{1.8cm}>{\centering\arraybackslash}p{2.4cm}}
\toprule
Search & $N_{\max}$ & $e_{\min}$ & $K$ & Objective value & Power & Type I error & Power lower limit & Certification status\\
\midrule
BATON 1001 & 30 & 3 & 4 & 10.76 & 0.8648 & 0.0175 & 0.8600 & certified\\
BATON 1002 & 32 & 4 & 8 & 11.74 & 0.8258 & 0.0037 & 0.8205 & certified\\
BATON 1003 & 31 & 4 & 8 & 11.08 & 0.8311 & 0.0113 & 0.8259 & certified\\
BATON 1004 & 31 & 4 & 7 & 11.05 & 0.8262 & 0.0089 & 0.8209 & certified\\
BATON 1005 & 31 & 3 & 5 & 11.19 & 0.8820 & 0.0421 & 0.8775 & certified\\
PSO 1001 & 33 & 3 & 6 & 14.40 & 0.8717 & 0.0242 & 0.8671 & certified\\
PSO 1002 & 31 & 5 & 9 & 14.08 & 0.8145 & 0.0028 & 0.8091 & certified\\
PSO 1003 & 32 & 8 & 10 & 14.49 & 0.9413 & 0.0256 & 0.9380 & certified\\
PSO 1004 & 30 & 5 & 5 & 13.92 & 0.9080 & 0.0362 & 0.9039 & certified\\
PSO 1005 & 30 & 4 & 9 & 13.56 & 0.9598 & 0.0482 & 0.9570 & certified\\
GA 1001 & 30 & 9 & 8 & 16.31 & 0.8993 & 0.0177 & 0.8951 & certified\\
GA 1002 & 31 & 7 & 4 & 15.41 & 0.9899 & 0.0406 & 0.9884 & certified\\
GA 1003 & 31 & 9 & 8 & 17.49 & 0.9939 & 0.0744 & 0.9928 & certified\\
GA 1004 & 48 & 5 & 7 & 25.43 & 0.9799 & 0.0078 & 0.9779 & certified\\
GA 1005 & 32 & 3 & 4 & 11.36 & 0.8623 & 0.0111 & 0.8575 & certified\\
SANN 1001 & 30 & 3 & 3 & 9.76 & 0.8040 & 0.0040 & 0.7984 & unresolved\\
SANN 1002 & 30 & 3 & 9 & 11.25 & 0.8542 & 0.0116 & 0.8492 & certified\\
SANN 1003 & 30 & 3 & 9 & 11.01 & 0.8138 & 0.0222 & 0.8084 & certified\\
SANN 1004 & 30 & 3 & 3 & 10.52 & 0.8120 & 0.0021 & 0.8066 & certified\\
SANN 1005 & 30 & 23 & 7 & 19.46 & 0.9867 & 0.0565 & 0.9850 & certified\\
Random search 1001 & 35 & 5 & 4 & 16.95 & 0.8547 & 0.0019 & 0.8498 & certified\\
Random search 1002 & 31 & 15 & 4 & 18.71 & 0.9732 & 0.0055 & 0.9709 & certified\\
Random search 1003 & 32 & 4 & 5 & 13.60 & 0.8621 & 0.0144 & 0.8573 & certified\\
Random search 1004 & 41 & 6 & 9 & 17.70 & 0.9210 & 0.0058 & 0.9172 & certified\\
Random search 1005 & 32 & 7 & 8 & 16.86 & 0.9911 & 0.0764 & 0.9897 & certified\\
\bottomrule
\end{tabular}
\endgroup

}

\end{table}%

\subsubsection{D.6.3 Between-Arm Designs (Scenario
B)}\label{d.6.3-between-arm-designs-scenario-b}

The Scenario B comparison used the between-arm Admissible design problem
of main-text Table 4, the simulator of the reported designs
(Supplementary Appendix F.1) and search seeds 1001 to 1005. BATON
searched the eight between-arm parameters listed in Supplementary
Appendix A.3.5 and the median-scale futility margin \(\delta\), which
does not enter the between-arm decision rule, and PSO, GA and SANN
retained the same nine coordinates. The grids varied the 8 parameters
that enter between-arm decisions and held the margin fixed. Each
selected design was evaluated at ten withheld verification seeds (940001
to 940010), with 10,000 simulated trials per hypothesis at each seed.

Under the primary candidate-selection procedure, BATON, PSO and GA
produced certified designs in all five searches, whereas SANN produced
certified designs in three (Supplementary Table~\ref{tbl-e2c-p1}). When
designs were selected directly from the search estimates without
higher-replication evaluation, the corresponding numbers were four,
five, five and three (Supplementary Table~\ref{tbl-e2c-p0}).
Re-evaluating three rather than ten leading designs produced identical
selections in these comparisons, as did BATON's validation-gate
procedure for the BATON searches. One SANN search was unresolved under
both procedures. Its pooled power (0.8016) and type I error (0.0834) met
the original constraints, but one of its simultaneous confidence limits
did not. Another SANN search was not certified (pooled power 0.7995).
One BATON search was not certified without higher-replication evaluation
(pooled type I error 0.1015), whereas the design selected for it under
the primary procedure was certified.

BATON attained the smallest observed mean objective value among
certified designs under both candidate-selection procedures. Under the
primary procedure, the mean objective-value differences between PSO, GA
and SANN and BATON were 3.44, 6.07 and 1.76, respectively, with
bootstrap standard errors across search seeds of 1.17, 1.81 and 1.85.
Monte Carlo uncertainty in the verification estimates was small relative
to variability across independent searches. The differences in
certification proportions were also uncertain, with all corresponding
confidence intervals including zero. The results favor BATON in terms of
observed mean objective value, although the comparison with SANN is less
conclusive and individual objective values overlap across methods, with
the best certified SANN design (objective value 49.65) below the largest
certified BATON objective value (53.98). With five searches per method,
these results do not establish general superiority across calibration
problems.

\textbf{Grid search.} The coarse grid evaluated 256 designs per search,
of which 34 to 36 satisfied the tightened search constraints, and its
selected design was certified in 5 of 5 searches, with mean objective
value 101.25 (range 99.68 to 107.55). A finer grid attempted the full
3-level lattice of 6,561 designs, of which 18 evaluations failed to
complete and were ineligible for selection and 1,370 satisfied the
tightened search constraints. Its selection under the primary procedure
was certified with objective value 70.45 and \(N_{\max} = 125\), and
selection without higher-replication evaluation chose a different
design, certified with objective value 71.68. The finer grid improved on
the coarse grid, and the mean objective value of the certified BATON
designs was 51.28. Only the selected grid designs were independently
verified, and their certification holds under the expanded families of
Section D.5. Section D.6.4 reports the cost of the grids.

\begin{table}[H]

\caption{\label{tbl-e2c-p1}Scenario B comparison under the primary
candidate-selection procedure, with five independent searches per method
and verification at ten withheld seeds. Counts are searches out of five.
Objective value is the mean and range over the n certified designs.
Leading candidate fails reassessment counts searches whose top-ranked
search design failed the original constraints at the higher-replication
estimates. The mean objective-value difference is comparator minus BATON
over certified designs, with the bootstrap standard error across search
seeds and the Monte Carlo standard error (MCSE) of the verification
estimates, defined in the note to Supplementary Table~\ref{tbl-e2c-p0}.
The difference in certification proportions is a Newcombe hybrid score
95\% interval. Contrasts for grid search are not estimated and are shown
as dashes.}

\centering{

\begingroup\setlength{\tabcolsep}{3pt}\let\small\scriptsize

\begin{tabular}{>{\raggedright\arraybackslash}p{1.4cm}>{\centering\arraybackslash}p{1.2cm}>{\centering\arraybackslash}p{1.3cm}>{\centering\arraybackslash}p{1.3cm}>{\centering\arraybackslash}p{3.6cm}>{\centering\arraybackslash}p{1.7cm}>{\centering\arraybackslash}p{2.5cm}>{\centering\arraybackslash}p{1.9cm}}
\toprule
Method & Certified & Unresolved & Not certified & Objective value among certified designs, mean [range] (n) & Leading candidate fails reassessment & Mean objective-value difference vs BATON (seed SE; MCSE) & Difference in certification proportions, interval\\
\midrule
BATON & 5/5 & 0 & 0 & 51.28 [48.17, 53.98] (5) & 1/5 & -- & --\\
PSO & 5/5 & 0 & 0 & 54.72 [52.68, 56.14] (5) & 0/5 & 3.44 (1.17; 0.014) & {}[-0.43, 0.43]\\
GA & 5/5 & 0 & 0 & 57.35 [52.96, 63.52] (5) & 0/5 & 6.07 (1.81; 0.014) & {}[-0.43, 0.43]\\
SANN & 3/5 & 1 & 1 & 53.04 [49.65, 56.34] (3) & 0/5 & 1.76 (1.85; 0.012) & {}[-0.77, 0.12]\\
Grid search & 5/5 & 0 & 0 & 101.25 [99.68, 107.55] (5) & 0/5 & -- & --\\
\bottomrule
\end{tabular}
\endgroup

}

\end{table}%

\begin{table}[H]

\caption{\label{tbl-e2c-p0}Scenario B comparison under selection without
higher-replication evaluation, with five independent searches per method
and verification at ten withheld seeds. Columns are defined as in
Supplementary Table~\ref{tbl-e2c-p1}, and the note below defines the
Monte Carlo standard errors of both tables.}

\centering{

\begingroup\setlength{\tabcolsep}{3pt}\let\small\scriptsize

\begin{tabular}{>{\raggedright\arraybackslash}p{1.4cm}>{\centering\arraybackslash}p{1.2cm}>{\centering\arraybackslash}p{1.3cm}>{\centering\arraybackslash}p{1.3cm}>{\centering\arraybackslash}p{3.6cm}>{\centering\arraybackslash}p{1.7cm}>{\centering\arraybackslash}p{2.5cm}>{\centering\arraybackslash}p{1.9cm}}
\toprule
Method & Certified & Unresolved & Not certified & Objective value among certified designs, mean [range] (n) & Leading candidate fails reassessment & Mean objective-value difference vs BATON (seed SE; MCSE) & Difference in certification proportions, interval\\
\midrule
BATON & 4/5 & 0 & 1 & 51.17 [48.17, 53.98] (4) & 1/5 & -- & --\\
PSO & 5/5 & 0 & 0 & 54.72 [52.68, 56.14] (5) & 0/5 & 3.55 (1.42; 0.014) & {}[-0.26, 0.62]\\
GA & 5/5 & 0 & 0 & 57.41 [52.96, 63.81] (5) & 0/5 & 6.23 (1.96; 0.015) & {}[-0.26, 0.62]\\
SANN & 3/5 & 1 & 1 & 53.04 [49.65, 56.34] (3) & 0/5 & 1.86 (1.97; 0.013) & {}[-0.60, 0.31]\\
Grid search & 5/5 & 0 & 0 & 101.25 [99.68, 107.55] (5) & 0/5 & -- & --\\
\bottomrule
\end{tabular}
\endgroup

}

\end{table}%

\emph{Note to Supplementary Table~\ref{tbl-e2c-p1} and Supplementary
Table~\ref{tbl-e2c-p0}.} The Monte Carlo standard error of the mean
objective-value difference is an approximate pooled verification
standard error, which treats the verification of the two methods as
independent and omits the covariance between the two treatment arms in
expected sample size. A common-random-numbers estimate gives 0.017 to
0.027. The bootstrap standard error resamples the certified searches of
each method separately, with 2,000 resamples, and the Newcombe interval
is the hybrid score interval for two independent proportions. Search
seeds label the searches of each method, and neither calculation pairs
searches across methods.

\textbf{Optimization without statistical constraints.} As an exploratory
analysis, we evaluated PSO, GA and SANN without incorporating the
statistical constraints into their objective or candidate-selection
procedures, using the same parameter bounds, search seeds, optimizer
settings and evaluation budgets (282 design evaluations per search). The
selected design of each search was the evaluated design with the
smallest estimated objective value, and it was verified at the same
seeds and replication as above. No certification family was specified
for this exploratory analysis.

The table below summarizes the selected designs by method, with five
searches per method. Estimates for each selected design use 100,000
simulated trials per hypothesis.

\begin{table}[H]
\centering

\begin{tabular}{l>{\raggedleft\arraybackslash}p{2.6cm}>{\raggedleft\arraybackslash}p{2.6cm}>{\raggedleft\arraybackslash}p{2.6cm}>{\raggedleft\arraybackslash}p{2.6cm}}
\toprule
Method & Estimated power, range & Largest upper endpoint for power & Designs with $N_{\max} = 80$ & Estimated objective, range\\
\midrule
PSO & 0.12 to 0.24 & 0.24 & 5 of 5 & 27.0 to 27.6\\
GA & 0.21 to 0.53 & 0.54 & 3 of 5 & 28.3 to 35.4\\
SANN & 0.14 to 0.21 & 0.22 & 5 of 5 & 27.0 to 29.3\\
\bottomrule
\end{tabular}
\end{table}

None of the 15 selected designs met the power requirement of 0.80, and
all had estimated type I error below the limit of 0.10. The upper
endpoints are from pointwise two-sided 95\% exact binomial confidence
intervals, and the largest was 0.54. Thirteen designs had the smallest
permitted \(N_{\max}\) of 80. Every selected design had a lower
estimated objective value than each of the five certified designs from
the constrained BATON searches (mean 51.3). These results illustrate the
importance of incorporating statistical requirements into sample-size
optimization.

\subsubsection{D.6.4 Computational
Costs}\label{d.6.4-computational-costs}

Under the primary candidate-selection procedure, a Scenario B comparison
search, including search, higher-replication candidate selection and
independent verification, used 0.858 to 1.047 million simulated trials
per hypothesis for BATON and 1.046 million for each of PSO, GA and SANN.
Without higher-replication evaluation, the corresponding figures were
0.758 to 0.947 million and 0.946 million. Under both procedures the
BATON figures include the 100,000 simulated trials per hypothesis of its
validation gate (Supplementary Appendix C.3), which the other methods do
not run. On Scenario A, each comparator search used 519,000 simulated
trials per hypothesis and each BATON search 511,000 to 619,000
(Supplementary Table~\ref{tbl-scenA-summary}), and the initial Scenario
A comparator searches of Section D.6.1, which are excluded from these
figures, used 483,000 per search. The optimizer comparisons therefore
assess performance at comparable simulation budgets. The coarse grid of
256 designs used 0.968 million simulated trials per hypothesis per
search under the primary procedure, and the finer grid of 6,561 designs
used 19.883 million.

Job-level allocated core-hours per search (search and verification jobs,
from the cluster allocation records) had medians of 76 for BATON and 67,
70 and 64 for PSO, GA and SANN. These allocations include BATON's
surrogate fitting and depend on the hardware each job received. They
measure allocated computing resources rather than wall-clock time, and
the simulation-only core-hours summed from the simulation records are
lower. The finer grid used 3,593.9 allocated core-hours, about 47 times
the median of 76.3 allocated core-hours per BATON search on Scenario B,
and the full Scenario B grid comparison used 4,632.6 allocated
core-hours, including 1,038.7 for the five coarse-grid searches. Grid
core-hours count the allocations contributing to the assembled and
verified result, and comparator searches that were rerun count their
final attempts only.

For each of PSO, GA and SANN, the preliminary tuning total counts the
configuration-selection searches and one held-out between-arm search, 25
searches per optimizer. Configuration selection evaluated eight
configurations at three seeds on Simon benchmark scenario 5, and the
held-out search ran the selected configuration on the between-arm
calibration problem of Section D.1. The held-out search assessed whether
the selected configuration transferred to a between-arm problem. It did
not influence configuration selection, and no tuning followed it. The
totals were 24.4, 20.8 and 24.7 million simulated trials per hypothesis
for PSO, GA and SANN, respectively, of which 0.36 million per optimizer
came from the held-out between-arm search. The table below separates the
two components. These totals are for the settings used in the
survival-design comparisons. The Scenario A comparison used the same
settings, and its cost records include only the configuration-selection
component. PSO also ran one held-out search on a single-arm calibration
problem with its selected configuration. That search used 0.18 million
simulated trials per hypothesis, and the PSO total does not include it.
Simulated annealing in the Simon benchmark comparison used GenSA
(Supplementary Appendix D.2). The same procedure selected its
configuration from eight GenSA configurations at three seeds on the same
tuning scenario. This selection used 26.9 million simulated trials per
hypothesis, which the totals above do not include. The GA
configuration-selection searches were executed twice with the same seeds
and gave identical results, and the GA total counts them once. The
totals therefore describe the simulations used to select and assess the
comparator settings and do not account for every computation performed
for the comparators. BATON used its existing configuration, which was
developed in part on these calibration problem families, without tuning
specific to these comparisons. Historical development and tuning costs
for BATON were not measured. Random search and the grids required no
tuning.

\begin{table}[H]
\centering
\caption*{Preliminary tuning of the comparators in the survival-design comparisons, in simulated trials per hypothesis.}

\begin{tabular}{lrrr}
\toprule
Method & Configuration selection & Held-out between-arm search & Total\\
\midrule
PSO & 24,022,000 & 360,000 & 24,382,000\\
GA & 20,472,000 & 360,000 & 20,832,000\\
SANN & 24,382,000 & 360,000 & 24,742,000\\
\bottomrule
\end{tabular}
\end{table}

\subsection{D.7 Search Termination and Calibration
Outcomes}\label{sec-appendix-F8}

Supplementary Table~\ref{tbl-stopping-failure} summarizes search
termination and calibration outcomes across the benchmark and
survival-design problems. The alternative optimizers used fixed
evaluation budgets, the coarse Scenario B grid completed its 256 designs
and the finer grid attempted 6,561, whereas BATON terminated according
to its computational convergence criteria or evaluation cap
(Supplementary Appendix C.5). In the Scenario B comparison BATON used a
median of 243 design evaluations (range 186 to 249), and the criterion
that terminated each search was not recorded.

\begin{table}[H]

\caption{\label{tbl-stopping-failure}Search termination and calibration
outcomes by method and problem. Termination criterion is the stopping
rule of each method. Design evaluations are medians {[}ranges{]} across
searches. The last two columns count searches whose selected design was
not certified, under the primary candidate-selection procedure and under
selection without higher-replication evaluation (Section D.1). For the
Simon benchmark, whose operating characteristics are exact, the primary
selection column counts searches without a design satisfying the exact
statistical constraints. Dashes mark procedures that do not apply or
were not evaluated. The Simon benchmark used the exact binomial model,
and the survival problems used the simulator of the reported designs.
Simulated annealing used the R package GenSA in the Simon benchmark and
the SANN method of the R function optim in the survival-design
comparisons.}

\centering{

\begingroup\setlength{\tabcolsep}{3pt}\let\small\scriptsize

\begin{tabular}{>{\raggedright\arraybackslash}p{2.8cm}>{\raggedright\arraybackslash}p{2.0cm}>{\centering\arraybackslash}p{1.0cm}>{\raggedright\arraybackslash}p{3.3cm}>{\centering\arraybackslash}p{3.2cm}>{\centering\arraybackslash}p{1.3cm}>{\centering\arraybackslash}p{1.6cm}}
\toprule
Problem & Method & Searches & Termination criterion & Design evaluations & Primary selection & Selection without re-evaluation\\
\midrule
Simon benchmark & BATON & 15 & BATON termination criteria & 500 [374, 500] & 0 & --\\
 & PSO & 15 & Fixed cap & 500 & 0 & --\\
 & GA & 15 & Fixed cap & 500 & 0 & --\\
 & GenSA & 15 & Fixed cap & 500 & 0 & --\\
 & random search & 15 & Fixed cap & 500 & 0 & --\\
\addlinespace
Scenario A comparison & BATON & 5 & BATON termination criteria & 102 [87, 123] & 0 & --\\
 & PSO & 5 & Fixed cap & 123 & 0 & --\\
 & GA & 5 & Fixed cap & 123 & 0 & --\\
 & SANN & 5 & Fixed cap & 123 & 1 & --\\
 & random search & 5 & Fixed cap & 123 & 0 & --\\
\addlinespace
Scenario B comparison & BATON & 5 & BATON termination criteria & 243 [186, 249] & 0 & 1\\
 & PSO & 5 & Fixed cap & 282 & 0 & 0\\
 & GA & 5 & Fixed cap & 282 & 0 & 0\\
 & SANN & 5 & Fixed cap & 282 & 2 & 2\\
 & Grid search & 5 & Completed grid & 256 & 0 & 0\\
 & Grid, three levels & 1 & Full grid attempted & 6561 & 0 & 0\\
\addlinespace
Single-arm and between-arm calibrations (main-text Tables 3 and 4, Section D.4) & BATON & 24 & BATON termination criteria & 165 [75, 249] (cap 700) & 0 of 8 designs & --\\
\addlinespace
Seamless calibrations (Supplementary Appendix E.2) & BATON & 4 & BATON termination criteria & 73.5 [33, 90] after 300 shared initial evaluations (cap 700 including them) & 0 of 4 designs & --\\
\bottomrule
\end{tabular}
\endgroup

}

\end{table}%

All eight reported single-arm and between-arm designs and all four
seamless designs were certified. No application calibration required the
recovery search of Supplementary Appendix C.3, although six of the 15
searches for the primary Scenario B criteria were ineligible for final
selection after the five-seed acceptance check. The optimizer
comparisons include searches that did not produce certified designs
(Sections D.6.2 and D.6.3). Search termination, unsuccessful candidate
selection and unsuccessful certification do not establish that the
feasible design space is empty.

\emph{Note to Supplementary Table~\ref{tbl-stopping-failure}.} The two
application calibration rows count selected designs that were not
certified rather than searches. In the single-arm and between-arm
calibrations, every selected design passed the validation gate and six
of the 15 searches for the primary Scenario B criteria were ineligible
at the five-seed acceptance check (Supplementary Appendix C.3). All four
seamless designs were certified. The single-arm and between-arm row
counts every search behind the certified designs, including searches
that were not selected, and its design evaluations include the initial
Latin-hypercube designs and exclude the warm-start designs and the
validation gate. The seamless design evaluations follow a shared set of
initial design evaluations, and the cap includes them.

\renewcommand{\arraystretch}{1}
\renewcommand{\topfraction}{0.7}
\renewcommand{\bottomfraction}{0.3}
\renewcommand{\textfraction}{0.2}
\renewcommand{\floatpagefraction}{0.5}
\setcounter{topnumber}{2}
\setcounter{totalnumber}{3}

\section{Supplementary Appendix E: Seamless Two-Stage (SA--BA) Design
Calibration}\label{sec-appendix-H}

\renewcommand{\arraystretch}{1.3}
\AtBeginEnvironment{longtable}{\footnotesize}

We applied BATON to the seamless two-stage design described in
Supplementary Appendix A.4, jointly calibrating the parameters governing
single-arm screening, conversion to a randomized between-arm comparison,
and subsequent between-arm decision rules.

\subsection{E.1 Calibration Parameter
Space}\label{e.1-calibration-parameter-space}

The seamless design has 13 design parameters. Supplementary
Table~\ref{tbl-seamless-space-supp} gives their search bounds, and
Supplementary Appendices A.4.3 to A.4.5 give the decision rules.

\needspace{0.45\textheight}

\begin{longtable}[]{@{}
  >{\raggedright\arraybackslash}p{(\linewidth - 4\tabcolsep) * \real{0.1600}}
  >{\raggedright\arraybackslash}p{(\linewidth - 4\tabcolsep) * \real{0.6600}}
  >{\centering\arraybackslash}p{(\linewidth - 4\tabcolsep) * \real{0.1800}}@{}}
\caption{Calibration parameter space of the seamless
design.}\label{tbl-seamless-space-supp}\tabularnewline
\toprule\noalign{}
\begin{minipage}[b]{\linewidth}\raggedright
Symbol
\end{minipage} & \begin{minipage}[b]{\linewidth}\raggedright
Description
\end{minipage} & \begin{minipage}[b]{\linewidth}\centering
Bounds
\end{minipage} \\
\midrule\noalign{}
\endfirsthead
\toprule\noalign{}
\begin{minipage}[b]{\linewidth}\raggedright
Symbol
\end{minipage} & \begin{minipage}[b]{\linewidth}\raggedright
Description
\end{minipage} & \begin{minipage}[b]{\linewidth}\centering
Bounds
\end{minipage} \\
\midrule\noalign{}
\endhead
\bottomrule\noalign{}
\endlastfoot
\(p_E^{\text{SA}}\) & SA posterior efficacy threshold & {[}0.75,
0.95{]} \\
\(p_F^{\text{SA}}\) & SA posterior futility threshold & {[}0.15,
0.40{]} \\
\(N_{\max}^{\text{SA}}\) & Stage 1 enrollment cap per arm & {[}30,
50{]} \\
\(e_{\min}^{\text{SA}}\) & Minimum events for an SA decision & {[}15,
30{]} \\
\(p_E^{\text{BA}}\) & BA posterior efficacy threshold & {[}0.80,
0.99{]} \\
\(p_F^{\text{BA}}\) & BA posterior futility threshold & {[}0.01,
0.10{]} \\
\(n_{\text{add}}^{\text{BA}}\) & Increment in the per-arm enrollment cap
& {[}5, 40{]} \\
\(e_{\min}^{\text{BA}}\) & Event parameter for a BA decision, which
requires \(2\,e_{\min}^{\text{BA}}\) pooled events (Section A.4.4) &
{[}15, 50{]} \\
\(p_{\text{go}}\) & Predictive probability threshold for conversion &
{[}0.55, 0.85{]} \\
\(p_{\text{nogo}}\) & Predictive probability threshold distinguishing
no-go from ambiguous outcomes & {[}0.15, 0.35{]} \\
\(\delta_{\text{HR}}\) & Futility margin on the hazard ratio scale &
{[}0.00, 0.25{]} \\
\(\psi\) & Gamma prior concentration & {[}0.20, 0.80{]} \\
\(K\) & Number of piecewise exponential intervals & {[}3, 10{]} \\
\end{longtable}

\emph{Note:} BA decisions require at least \(2e_{\min}^{\text{BA}}\)
events pooled across arms. The SA comparator
\(c_{\text{HR}}^{\text{SA}}\) is fixed at 1.0 and is not calibrated.

\textbf{Futility-threshold convention.} The seamless SA design stops for
futility when the posterior probability of benefit falls below its
futility threshold, whereas the standalone SA design stops when the
posterior probability of failure meets or exceeds its futility
threshold. These probability orientations are complementary, but the
decision rules are not identical because the standalone design also
permits a nonzero futility margin (Supplementary Appendices A.2.4 and
A.4.3).

\textbf{Additional between-arm sample size.} The additional between-arm
sample-size parameter was searched as a continuous coordinate, while the
simulator used its integer part to determine the enrollment cap.
Consequently, changes in this coordinate within the same integer
interval do not alter the implemented trial design, although the GP
surrogate treats the coordinate as continuous. The total maximum sample
size is \[
N_{\max} = 2\left(N_{\max}^{\text{SA}} + \lfloor n_{\text{add}}^{\text{BA}} \rfloor\right).
\] The reported operating characteristics were evaluated using the
integer-valued enrollment cap. Supplementary
Table~\ref{tbl-recal-params} reports the selected continuous coordinate
to preserve the original calibration result. This handling differs from
the ordinary rounding of coordinates declared integer-valued (Section
3.3 of the main text).

\subsection{E.2 Seamless Design
Calibration}\label{e.2-seamless-design-calibration}

We calibrated the seamless design under four sample-size criteria,
namely \(H_0\)-Optimal, Minimax, Fleming-style balanced, and
\(H_1\)-Optimal, using the Scenario B simulation assumptions in
Supplementary Appendix B and the objective functions in Supplementary
Appendix C.2. All designs used bidirectional Stage 1 stopping. No
Admissible design was calibrated.

The searches were initialized using a shared set of 300 evaluated
designs, including designs satisfying all five tightened search
constraints. Each search required 33--90 additional design evaluations,
followed by higher-replication evaluation of the ten leading candidates.
Including the shared initial evaluations, each search used 333 to 390 of
the 700 permitted evaluations. All four searches passed the validation
gate, which checked all five statistical constraints at their original
thresholds, without requiring recovery searches. As described in
Supplementary Appendix C.3, the seamless designs proceeded directly from
the validation gate to independent statistical verification without a
five-seed acceptance check. The searches completed in 13 to 30 minutes
on 19 workers, excluding the computational cost of evaluating the shared
initial set.

Supplementary Table~\ref{tbl-recal-results} reports the operating
characteristics and simultaneous confidence limits, and Supplementary
Table~\ref{tbl-recal-params} provides the calibrated design parameters.
The four designs constitute a certification family of 20 confidence
statements, one for each of the five statistical constraints of each
design (Supplementary Appendix D.5). The seamless application was not
included in the comparison with other optimizers (Supplementary Appendix
D.6).

\begin{longtable}[]{@{}
  >{\raggedright\arraybackslash}p{(\linewidth - 16\tabcolsep) * \real{0.1900}}
  >{\centering\arraybackslash}p{(\linewidth - 16\tabcolsep) * \real{0.0600}}
  >{\centering\arraybackslash}p{(\linewidth - 16\tabcolsep) * \real{0.0700}}
  >{\centering\arraybackslash}p{(\linewidth - 16\tabcolsep) * \real{0.0700}}
  >{\centering\arraybackslash}p{(\linewidth - 16\tabcolsep) * \real{0.1100}}
  >{\centering\arraybackslash}p{(\linewidth - 16\tabcolsep) * \real{0.1200}}
  >{\centering\arraybackslash}p{(\linewidth - 16\tabcolsep) * \real{0.1200}}
  >{\centering\arraybackslash}p{(\linewidth - 16\tabcolsep) * \real{0.1300}}
  >{\centering\arraybackslash}p{(\linewidth - 16\tabcolsep) * \real{0.1300}}@{}}

\caption{\label{tbl-recal-results}Operating characteristics of the
calibrated seamless designs under Scenario B, with null and alternative
median PFS values of 6 and 9 months, respectively, and Weibull shape
parameter 1.3. \(N_{\max}\) denotes the design-specified maximum total
sample size across both arms (Supplementary Appendix C.2). Estimates are
based on 50,000 simulated trials per hypothesis, pooled across five
withheld verification seeds. Brackets contain simultaneous exact
one-sided Clopper--Pearson confidence limits with allocated noncoverage
probability \(0.05/20\) per statement. Lower limits are reported for
power and conversion under the alternative, and upper limits for the
remaining probability-valued constraints. Expected sample sizes are
totals across both arms, with Monte Carlo standard errors no greater
than 0.05 patients. The additional between-arm type I error scenario is
defined in Supplementary Appendix A.4.5.}

\tabularnewline

\toprule\noalign{}
\begin{minipage}[b]{\linewidth}\raggedright
Criterion
\end{minipage} & \begin{minipage}[b]{\linewidth}\centering
\(N_{\max}\)
\end{minipage} & \begin{minipage}[b]{\linewidth}\centering
\(E_0[N]\)
\end{minipage} & \begin{minipage}[b]{\linewidth}\centering
\(E_1[N]\)
\end{minipage} & \begin{minipage}[b]{\linewidth}\centering
Power
\end{minipage} & \begin{minipage}[b]{\linewidth}\centering
Type I error
\end{minipage} & \begin{minipage}[b]{\linewidth}\centering
BA type I error
\end{minipage} & \begin{minipage}[b]{\linewidth}\centering
\(\Pr(\text{convert}\mid H_0)\)
\end{minipage} & \begin{minipage}[b]{\linewidth}\centering
\(\Pr(\text{convert}\mid H_1)\)
\end{minipage} \\
\midrule\noalign{}
\endhead
\bottomrule\noalign{}
\endlastfoot
Minimax & 76 & 57.3 & 65.5 & 0.845 {[}0.840{]} & 0.078 {[}0.082{]} &
0.067 {[}0.070{]} & 0.031 {[}0.033{]} & 0.587 {[}0.581{]} \\
\(H_0\)-Optimal & 98 & 54.1 & 67.1 & 0.846 {[}0.841{]} & 0.065
{[}0.068{]} & 0.051 {[}0.054{]} & 0.022 {[}0.024{]} & 0.566
{[}0.560{]} \\
Fleming-style balanced & 132 & 51.8 & 65.0 & 0.822 {[}0.817{]} & 0.086
{[}0.090{]} & 0.075 {[}0.078{]} & 0.040 {[}0.042{]} & 0.637
{[}0.631{]} \\
\(H_1\)-Optimal & 132 & 57.3 & 65.6 & 0.821 {[}0.817{]} & 0.079
{[}0.082{]} & 0.060 {[}0.063{]} & 0.034 {[}0.036{]} & 0.602
{[}0.596{]} \\

\end{longtable}

\begin{longtable}[]{@{}
  >{\raggedright\arraybackslash}p{(\linewidth - 8\tabcolsep) * \real{0.3152}}
  >{\centering\arraybackslash}p{(\linewidth - 8\tabcolsep) * \real{0.0978}}
  >{\centering\arraybackslash}p{(\linewidth - 8\tabcolsep) * \real{0.1630}}
  >{\centering\arraybackslash}p{(\linewidth - 8\tabcolsep) * \real{0.2609}}
  >{\centering\arraybackslash}p{(\linewidth - 8\tabcolsep) * \real{0.1630}}@{}}

\caption{\label{tbl-recal-params}Design parameters of the Scenario B
seamless designs, rounded for display. Verification used the stored
full-precision vectors, which are provided in the reproducibility
materials. Symbols as in Supplementary Appendix E.1. The additional
between-arm sample-size parameter is shown on the optimizer's continuous
scale, and the simulator uses its integer part to determine total
maximum sample size, as described in Supplementary Appendix E.1.}

\tabularnewline

\toprule\noalign{}
\begin{minipage}[b]{\linewidth}\raggedright
Parameter
\end{minipage} & \begin{minipage}[b]{\linewidth}\centering
Minimax
\end{minipage} & \begin{minipage}[b]{\linewidth}\centering
\(H_0\)-Optimal
\end{minipage} & \begin{minipage}[b]{\linewidth}\centering
Fleming-style balanced
\end{minipage} & \begin{minipage}[b]{\linewidth}\centering
\(H_1\)-Optimal
\end{minipage} \\
\midrule\noalign{}
\endhead
\bottomrule\noalign{}
\endlastfoot
\(p_E^{\text{SA}}\) & 0.809 & 0.818 & 0.813 & 0.796 \\
\(p_F^{\text{SA}}\) & 0.192 & 0.368 & 0.398 & 0.187 \\
\(N_{\max}^{\text{SA}}\) & 33 & 34 & 32 & 33 \\
\(e_{\min}^{\text{SA}}\) & 15 & 16 & 15 & 15 \\
\(p_E^{\text{BA}}\) & 0.839 & 0.878 & 0.884 & 0.887 \\
\(p_F^{\text{BA}}\) & 0.036 & 0.058 & 0.023 & 0.063 \\
\(n_{\text{add}}^{\text{BA}}\) & 5.53 & 15.72 & 34.62 & 33.52 \\
\(e_{\min}^{\text{BA}}\) & 15 & 19 & 22 & 19 \\
\(p_{\text{go}}\) & 0.811 & 0.784 & 0.717 & 0.714 \\
\(p_{\text{nogo}}\) & 0.344 & 0.238 & 0.203 & 0.234 \\
\(\delta_{\text{HR}}\) & 0.237 & 0.189 & 0.239 & 0.176 \\
\(\psi\) & 0.640 & 0.778 & 0.576 & 0.691 \\
\(K\) & 5 & 5 & 7 & 4 \\

\end{longtable}

Across the four calibrated designs, maximum sample size ranged from 76
to 132 patients, and expected sample size under the null ranged from
51.8 to 57.3. The Minimax design had the smallest maximum sample size,
whereas the Fleming-style balanced design had the smallest estimated
expected sample size under both the null and alternative hypotheses.

Based on maximum sample size and estimated expected sample size under
the null, the Minimax, \(H_0\)-Optimal and Fleming-style balanced
designs were nondominated among the four reported designs. The
\(H_1\)-Optimal design was dominated by the Fleming-style balanced
design. As in the standalone calibrations, a search under a particular
sample-size criterion need not identify the design with the smallest
value of that criterion across all searches.

All four designs were certified. Power is the probability of an efficacy
declaration through either route of Supplementary Appendix A.4.5. It is
not the probability of efficacy in the randomized comparison, which
cannot exceed the conversion probability under the alternative. The
smallest simultaneous lower confidence limits for power and conversion
under the alternative were 0.817 and 0.560, respectively. The largest
simultaneous upper confidence limits for overall type I error,
between-arm type I error, and conversion under the null were 0.090,
0.078, and 0.042, respectively.

\subsection{E.3 Between-Arm Stopping Rules}\label{sec-appendix-H8}

As shown in Supplementary Appendix A.4.4, the first eligible between-arm
decision analysis is terminal whenever the sum of the between-arm
efficacy and futility thresholds is at most one. All four reported
designs satisfy this condition (Supplementary
Table~\ref{tbl-ba-stopping}). Consequently, the between-arm futility
threshold and futility margin do not affect trial decisions, and at most
11 of the 13 design parameters affect decisions in the reported designs.

\begin{longtable}[]{@{}
  >{\raggedright\arraybackslash}p{(\linewidth - 6\tabcolsep) * \real{0.3400}}
  >{\centering\arraybackslash}p{(\linewidth - 6\tabcolsep) * \real{0.2200}}
  >{\centering\arraybackslash}p{(\linewidth - 6\tabcolsep) * \real{0.2200}}
  >{\centering\arraybackslash}p{(\linewidth - 6\tabcolsep) * \real{0.2200}}@{}}

\caption{\label{tbl-ba-stopping}Between-arm efficacy and futility
thresholds for the four calibrated seamless designs. For all four
designs, the sum of these thresholds is at most one, so the first
eligible between-arm decision analysis is terminal.}

\tabularnewline

\toprule\noalign{}
\begin{minipage}[b]{\linewidth}\raggedright
Design
\end{minipage} & \begin{minipage}[b]{\linewidth}\centering
\(p_E^{\text{BA}}\)
\end{minipage} & \begin{minipage}[b]{\linewidth}\centering
\(p_F^{\text{BA}}\)
\end{minipage} & \begin{minipage}[b]{\linewidth}\centering
\(p_E^{\text{BA}} + p_F^{\text{BA}}\)
\end{minipage} \\
\midrule\noalign{}
\endhead
\bottomrule\noalign{}
\endlastfoot
Minimax & 0.839 & 0.036 & 0.875 \\
\(H_0\)-Optimal & 0.878 & 0.058 & 0.936 \\
Fleming-style balanced & 0.884 & 0.023 & 0.907 \\
\(H_1\)-Optimal & 0.887 & 0.063 & 0.949 \\

\end{longtable}

The reported calibrations therefore concern the transition to the
randomized comparison and the subsequent between-arm decision rather
than repeated between-arm decisions. Although the search space permits
threshold combinations with a sum greater than one, all four reported
designs satisfy the sufficient condition for a terminal first eligible
between-arm decision. A sum greater than one is necessary for a
between-arm decision analysis to continue, and with a positive futility
margin it is not sufficient. If repeated between-arm monitoring is a
design requirement, additional restrictions on the decision thresholds
and futility margin could be incorporated into the calibration problem.

\section{Supplementary Appendix F: Reproducibility and
Software}\label{supplementary-appendix-f-reproducibility-and-software}

\subsection{F.1 Software Versions}\label{f.1-software-versions}

The software environment for the primary calibrations and optimizer
comparisons is summarized below. Analysis-specific software versions are
subsequently identified.

\begin{longtable}[]{@{}
  >{\raggedright\arraybackslash}p{(\linewidth - 4\tabcolsep) * \real{0.2105}}
  >{\raggedright\arraybackslash}p{(\linewidth - 4\tabcolsep) * \real{0.1579}}
  >{\raggedright\arraybackslash}p{(\linewidth - 4\tabcolsep) * \real{0.6316}}@{}}
\toprule\noalign{}
\begin{minipage}[b]{\linewidth}\raggedright
Component
\end{minipage} & \begin{minipage}[b]{\linewidth}\raggedright
Version
\end{minipage} & \begin{minipage}[b]{\linewidth}\raggedright
Purpose
\end{minipage} \\
\midrule\noalign{}
\endhead
\bottomrule\noalign{}
\endlastfoot
R & 4.5.0 & Statistical computing environment \\
BATON & 0.4.0 & Constrained Bayesian optimization \\
DiceKriging & 1.6.1 & Gaussian process modeling \\
hetGP & 1.1.8 & Installed dependency, not used in the reported
calibrations \\
evolveTrial & 0.0.0.9001 & Adaptive trial simulation \\
globpso & 1.3.1 & Particle swarm optimization \\
GA & 3.2.5 & Genetic algorithm optimization \\
GenSA & 1.1.15 & Generalized simulated annealing (Simon benchmark) \\
tidyverse & 2.0.0 & Data manipulation and visualization \\
\end{longtable}

Exact package versions are recorded using \texttt{sessionInfo()} in the
reproducibility materials.

The table below identifies the software used for each analysis, with
evolveTrial builds identified by repository commit and patch. The
evaluator and wrappers of this paper's repository are frozen at commit
1863cecb for the BATON 0.4.0 searches of the single-arm and between-arm
designs, the seamless designs and the optimizer comparisons. The GP
lengthscale-initialization assessment used a modified GP fitter. The
archived records identify the simulator build but do not establish the
exact evaluator commit for this assessment.

\begin{longtable}[]{@{}
  >{\raggedright\arraybackslash}p{(\linewidth - 6\tabcolsep) * \real{0.2500}}
  >{\raggedright\arraybackslash}p{(\linewidth - 6\tabcolsep) * \real{0.2500}}
  >{\raggedright\arraybackslash}p{(\linewidth - 6\tabcolsep) * \real{0.3088}}
  >{\raggedright\arraybackslash}p{(\linewidth - 6\tabcolsep) * \real{0.1912}}@{}}
\toprule\noalign{}
\begin{minipage}[b]{\linewidth}\raggedright
Analysis
\end{minipage} & \begin{minipage}[b]{\linewidth}\raggedright
Optimization software
\end{minipage} & \begin{minipage}[b]{\linewidth}\raggedright
Trial simulator or evaluator
\end{minipage} & \begin{minipage}[b]{\linewidth}\raggedright
Implementation reference
\end{minipage} \\
\midrule\noalign{}
\endhead
\bottomrule\noalign{}
\endlastfoot
Single-arm and between-arm designs (main-text Tables 3 and 4,
Supplementary Appendices D.4 and D.5) & BATON 0.4.0 & evolveTrial commit
7565a17, patch md5 83de2c8b & Standalone analysis timing (Supplementary
Appendix A.2.4) \\
Seamless designs (Supplementary Appendix E.2) & BATON 0.4.0 &
evolveTrial version 0.0.0.9001.1, patch md5 d12a0e20, built from commit
422eb40 with the Weibull timing patch (tag jasa-engine-seamless-weibull)
& Seamless analysis timing (Supplementary Appendix A.4.4) \\
Scenario B optimizer comparison (Supplementary Appendices D.6.3, D.6.4
and D.7) & BATON 0.4.0, PSO, GA, SANN, grid search & As for the
single-arm and between-arm designs & Supplementary Appendix A.2.4 \\
Scenario A optimizer comparison (Supplementary Appendices D.6.2 and D.7)
& BATON 0.4.0, PSO, GA, SANN, random search & As for the single-arm and
between-arm designs, labeled 58a4850 in the run records & Supplementary
Appendix A.2.4 \\
Simon benchmark (Supplementary Appendices D.2 and D.3) & BATON
0.3.0-series build for the 12-scenario benchmark and the 10 repeated
searches, and BATON 0.4.0, PSO, GA, GenSA and random search for the
optimizer comparison & Exact binomial evaluator & Supplementary Appendix
D.2 \\
GP initialization assessment (Supplementary Appendix D.3) & BATON 0.4.0
fitter with isolated GP random-number streams and, for previous-fit
initialization, a changed initializer argument & Exact binomial
evaluator (Simon cases) and evolveTrial commit 7565a17, patch md5
83de2c8b (single-arm Admissible case) & Supplementary Appendices A.2.4
and D.2 \\
\end{longtable}

An independent implementation of the between-arm simulator was not used
to cross-check the reported operating characteristics.

Exact numerical reproduction requires the original number of parallel
workers because the simulation random-number streams depend on the
worker count. Independent verification of the single-arm and between-arm
designs used 19 workers, verification in the Scenario A optimizer
comparison used 19, and verification in the GP initialization assessment
used 16. Analysis-specific worker counts are provided in the
reproducibility materials.

\subsection{F.2 Random Seeds and Reproducibility
Protocol}\label{f.2-random-seeds-and-reproducibility-protocol}

All scripts use version-controlled random seeds. For calibration
searches, the base seed is combined with the evaluation index to
generate reproducible simulation streams for candidate design
evaluations. Separate simulation seeds are used for higher-replication
candidate selection, acceptance checks where applicable, and independent
statistical verification. Certification families and confidence levels
for each verification are given in Supplementary Appendix D.5.

\begin{longtable}[]{@{}
  >{\raggedright\arraybackslash}p{(\linewidth - 4\tabcolsep) * \real{0.4112}}
  >{\raggedright\arraybackslash}p{(\linewidth - 4\tabcolsep) * \real{0.2430}}
  >{\raggedright\arraybackslash}p{(\linewidth - 4\tabcolsep) * \real{0.3458}}@{}}
\toprule\noalign{}
\begin{minipage}[b]{\linewidth}\raggedright
Analysis
\end{minipage} & \begin{minipage}[b]{\linewidth}\raggedright
Seeds
\end{minipage} & \begin{minipage}[b]{\linewidth}\raggedright
Purpose
\end{minipage} \\
\midrule\noalign{}
\endhead
\bottomrule\noalign{}
\endlastfoot
Repeated Simon benchmark searches & 2025--2034 & Independent
optimization searches \\
Single-arm and between-arm searches & 1000001--1460001 & Base seeds for
calibration searches \\
Five-seed acceptance check & 1480001--1480075 & Candidate selection \\
Single-arm and between-arm verification & 900001--900010 & Independent
statistical verification \\
Additional Scenario B Admissible candidate & 950001--950010 &
Independent statistical verification \\
Seamless searches & 50001--53001 & Base seeds for calibration
searches \\
Seamless verification & 48001--48005 & Independent statistical
verification \\
Optimizer comparison searches & 1001--1005 & Search seeds shared by all
methods \\
Scenario B comparison verification & 940001--940010 & Independent
statistical verification \\
Scenario A comparison verification & 9001--9005 & Independent
statistical verification \\
Scenario B coarse grid searches & 1001--1005 & Grid search runs \\
Scenario B finer grid search & 1001 & Grid search run \\
Scenario B grid verification & 940001--940010 & Independent statistical
verification \\
GP initialization searches, Simon cases & 1001, 1002, 1003 & Paired
searches \\
GP initialization searches, EVOLVE case & 5010001, 5030001, 5050001 &
Paired searches \\
GP initialization verification, EVOLVE case & 8100001--8100005 &
Independent statistical verification \\
\end{longtable}

Analysis-specific configurations, evaluation counts, random-number
seeds, and worker counts are recorded in the archived configuration
files (\texttt{globals.yml} and the scenario CSV files in
\texttt{scenarios/}) and execution records, together with the frozen
manifests and paired outputs of the GP initialization assessment.

\subsection{F.3 Code Availability}\label{f.3-code-availability}

The \texttt{BATON} R package implementing the BATON framework, and the
\texttt{evolveTrial} simulation package it calls, are available at:

\begin{itemize}
\tightlist
\item
  \textbf{BATON} (R package version 0.4.0):
  \texttt{https://github.com/rashidlab/BATON}
\item
  \textbf{evolveTrial} (analysis-specific versions and builds of
  Supplementary Appendix F.1):
  \texttt{https://github.com/rashidlab/evolveTrial}
\end{itemize}

Simulation code and analysis scripts are available at:

\begin{itemize}
\tightlist
\item
  \textbf{GitHub Repository}:
  \texttt{https://github.com/rashidlab/baton-jasa-repro}
\end{itemize}

The reproducibility materials, packaged as
\texttt{reproducibility\_materials.zip} following the JASA template,
include analysis scripts, configuration files, archived numerical
results, and an Author Contributions Checklist identifying the scripts
associated with each figure and table.

Two reproducibility workflows are provided. The first regenerates
reported numerical summaries, figures, and manuscript outputs from
archived simulation results without requiring a computing cluster.
Running \texttt{make} reproduces the results underlying main-text Tables
3 and 4 and the seamless design summaries in Supplementary Appendix E
from the per-seed verification results, verifies every regenerated
pooled count, Clopper--Pearson limit and \(E_0[N]\) against the archived
verification results, redraws Figure 1, renders the manuscript, and
compares each file with the reference outputs. Running
\texttt{make\ comparators} regenerates the Scenario B optimizer
comparisons, including the analysis without statistical constraints,
from archived simulation results.

The second workflow reruns the underlying calibration,
candidate-selection, and independent verification analyses using the
specified software environment. These analyses require a computing
cluster with substantial computational resources and the complete
simulation and evaluation software of the public release, so the blinded
reproducibility materials do not support rerunning every analysis from
scratch. Archived results and corresponding analysis scripts are
provided for the remaining supplementary analyses. The README provides
instructions, software requirements, and computational requirements for
both workflows.

\phantomsection\label{refs}